\documentclass[sigconf,anonymous=false,review=false]{acmart}
\newtheorem{hyp}{}
\newtheorem{hypsub}{}
\makeatletter
\@addtoreset{hypsub}{hyp}
\makeatother

\newtheorem{resq}{}

\usepackage[capitalize]{cleveref}
\crefname{hyp}{}{}
\Crefname{hyp}{}{}
\crefname{hypsub}{}{}
\Crefname{hypsub}{}{}
\crefname{resq}{}{}
\Crefname{resq}{}{}

\usepackage{bbold}
\usepackage{graphicx}
\usepackage{subcaption}
\usepackage{xspace}
\usepackage{algorithm}
\usepackage{algorithmic}

\AtBeginDocument{%
  }

\copyrightyear{2027}
\acmYear{2027}
\setcopyright{cc}
\setcctype{by-nc-nd}
\acmConference[CHI '27]{Proceedings of the 2027 CHI Conference on Human Factors in Computing Systems}{May 10--14, 2027}{Pittsburgh, PA, USA}
\acmBooktitle{Proceedings of the 2027 CHI Conference on Human Factors in Computing Systems (CHI '27), May 10--14, 2027, Pittsburgh, PA, USA}
\acmDOI{10.1145/3856830.3876772}
\acmISBN{979-8-4007-3071-9/2027/05}

\begin{document}

\newcommand{\condOne}{\textbf{SM}\xspace}
\newcommand{\condTwo}{\textbf{DS}\xspace}
\newcommand{\condThree}{\textbf{DPS}\xspace}

\newcommand{\nRecruited}{$71$\xspace}
\newcommand{\nParticipants}{$53$\xspace}

\title[This Decision Could Have Gone Either Way]{This Decision Could Have Gone Either Way:\\ Communicating Decision Stability in AI-Assisted Decision-Making}

\author{Gilles Eerlings}
\orcid{0009-0005-7765-6774}
\correspondingauthor
\affiliation{%
  \institution{Digital Future Lab}
  \institution{Hasselt University - Flanders Make}
  \city{Diepenbeek}
  \country{Belgium}
}
\email{gilles.eerlings@uhasselt.be}

\author{Seppe Vandenberk}
\orcid{0009-0002-6139-0471}
\affiliation{%
  \institution{Digital Future Lab}
  \institution{Hasselt University - Flanders Make}
  \city{Diepenbeek}
  \country{Belgium}
}
\email{seppe.vandenberk@uhasselt.be}

\author{Sebe Vanbrabant}
\orcid{0009-0001-7996-6048}
\affiliation{%
  \institution{Digital Future Lab}
  \institution{Hasselt University - Flanders Make}
  \city{Diepenbeek}
  \country{Belgium}
}
\email{sebe.vanbrabant@uhasselt.be}

\author{Gustavo Rovelo Ruiz}
\orcid{0000-0001-7580-8950}
\affiliation{%
  \institution{Digital Future Lab}
  \institution{Hasselt University - Flanders Make}
  \city{Diepenbeek}
  \country{Belgium}
}
\email{gustavo.roveloruiz@uhasselt.be}

\author{Kris Luyten}
\orcid{0000-0002-4194-1101}
\affiliation{%
  \institution{Digital Future Lab}
  \institution{Hasselt University - Flanders Make}
  \city{Diepenbeek}
  \country{Belgium}
}
\email{kris.luyten@uhasselt.be}

\renewcommand{\shortauthors}{Eerlings et al.}

\begin{abstract}
Model multiplicity states that predictive models with similar performance can disagree on individual cases, meaning predictions depend on the selected model. To address this in AI-assisted decision-making, we evaluated three decision-support interfaces in a between-subjects study with 53 participants completing 16 simulated credit-risk assessments: a single-model baseline, an interface that adds decision stability, and one that additionally adds decision-path-stability. Decision stability summarizes agreement between a deployed model and similarly performing alternatives, while decision-path-stability captures variation in the case-specific decision processes behind their predictions. We found no clear evidence that stability information changed decision accuracy, but it increased resistance to the single model and made switching more responsive to agreement across similar models. This information increased perceived workload, although usability did not differ significantly. We argue that communicating decision stability is important for distinguishing robust decisions across similar alternative models from decisions that remain uncertain due to model selection.
\end{abstract}



\begin{teaserfigure}
    \includegraphics[width=\textwidth]{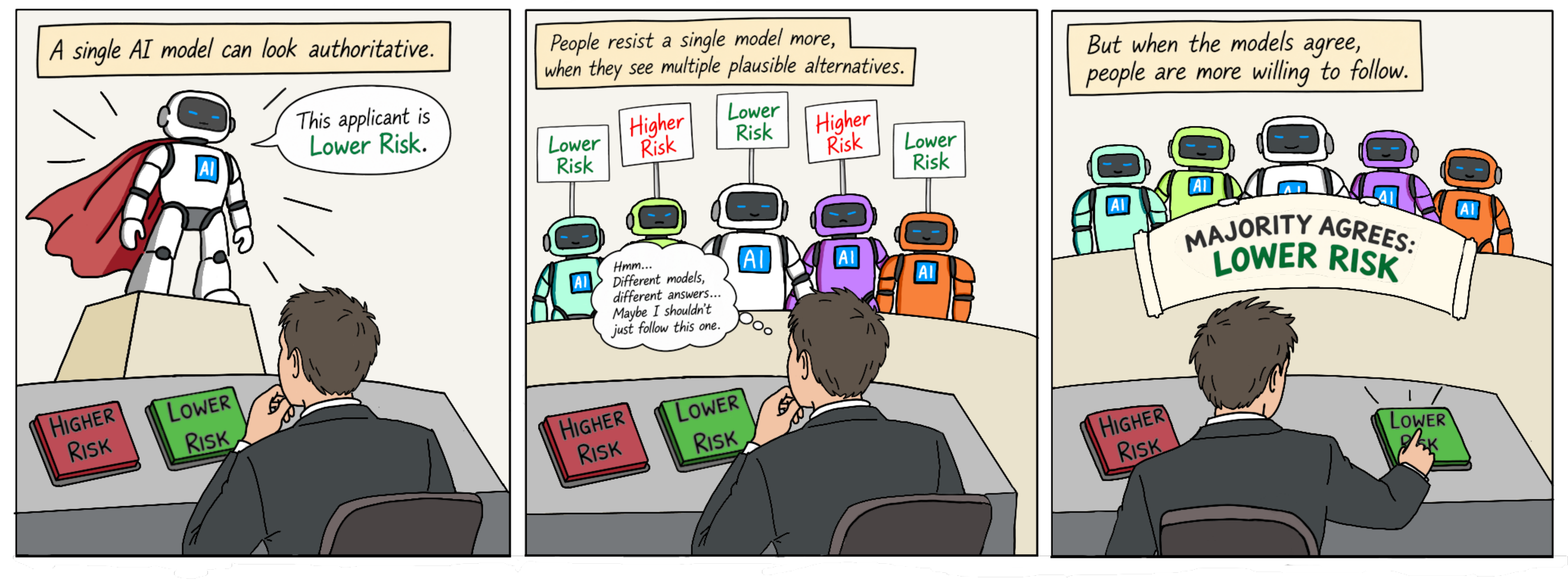}
    \Description{A three-panel cartoon illustrating how model multiplicity can affect a person's response to an AI recommendation in a credit-risk task. In the left panel, a single robot styled as an authoritative superhero stands in front of a seated decision-maker and recommends ``Lower Risk''. The person can choose between buttons labeled ``Higher Risk'' and ``Lower Risk''. In the middle panel, five differently colored AI robots are shown as plausible alternative models. Their signs disagree, with some predicting ``Lower Risk'' and others ``Higher Risk''. The seated person appears uncertain as they consider the conflicting recommendations. In the right panel, the five AI robots stand together behind a sign reading ``Majority agrees: Lower Risk''. The decision-maker presses the ``Lower Risk'' button. The three panels contrast reliance on a single model with decision-making when disagreement or agreement among similarly performing models is made visible.}
    \caption{Conceptual illustration of how model multiplicity can shape reliance on AI advice. A single deployed model provides only one recommendation, even though different models can make different predictions. Revealing this disagreement among similarly performing alternatives can encourage resistance to that recommendation, while agreement across the models can provide stronger support for following it.}
    \label{fig:teaser}
\end{teaserfigure}

\maketitle

\section{Introduction}
Predictive AI models increasingly support human decision-making in high-stakes domains, such as medical settings~\cite{tschandl2020Humana,gaube2021AI}, loan or credit approval~\cite{chromik2021Think,vanberkel2021Effect}, job hiring~\cite{cecil2024Explainability}, recidivism classification~\cite{grgichlaca2019Human}, and government contexts~\cite{green2021Algorithmic}, where incorrect judgments can have substantial consequences for people~\cite{lai2023Science}. Rather than replacing decision-makers, these systems commonly provide predictions or recommendations for human consideration. The system's effectiveness, therefore, depends not only on predictive accuracy but also on how people respond to its advice: correct advice can help decision-makers revise initially incorrect judgments, whereas incorrect advice can lead them to abandon initially correct ones~\cite{cecil2024Explainability,bansal2021Does,schemmer2023Appropriate}. This problem persists among experts~\cite{tschandl2020Humana,gaube2021AI}, highlighting the need for \emph{appropriate reliance} where decision-makers accept useful AI advice while being able to reject incorrect advice~\cite{schemmer2023Appropriate,lee2004Trust,bucinca2021Trust}. Achieving appropriate reliance remains challenging, however, even for simple predictive models.

Many decision-support interfaces help users evaluate AI advice by presenting a single model prediction, often accompanied by a confidence score~\cite{zhang2020effect,guo2019Visualizinga,arshad2015Investigating} or an explanation. Common explanation approaches include feature-attribution~\cite{ribeiro2016why,lundberg2017unified}, causal explanations~\cite{cecil2024Explainability,zhang2020effect,bansal2021Does,bussone2015Role}, counterfactual explanations~\cite{wachter2017counterfactual,guidotti2024counterfactual,verma2024counterfactual}, and, more recently, natural language explanations intended to make model information more accessible~\cite{vanbrabant2025ECHO,he2025conversational,slack2023explaining,garofalo2025conversational}. However, employing a single model can hide another source of uncertainty: the choice of model itself. In particular, the \emph{Rashomon Effect}, or \emph{model multiplicity}, describes how multiple models can achieve similarly strong predictive performance while differing in their behavior~\cite{breiman2001Statistical,black2022model,ganesh2025Systemizing}. A Rashomon set --- a set of multiplicitous models --- captures these alternative models whose performance lies within a predefined range of the best-performing model~\cite{fisher2019All,semenova2022Existence,semenova2023}. Despite similar overall performance, models within a Rashomon set can produce different predictions for individual cases~\cite{marx2020Predictive,watson-daniels2023Predictive}. Unlike an ensemble, which aggregates model predictions into a single output, a Rashomon set preserves all alternative predictions rather than combining them into a single recommendation. The prediction an end user receives therefore depends on the selected deployment model, whereas a single-model interface obscures this sensitivity to model selection.

Prior research on model multiplicity has primarily supported exploring sets of similarly performing models~\cite{xin2022Exploring, zhong2023Exploring, mata2022Computing}, while more recent work has begun to make multiplicity accessible to broader audiences through visual and interactive tools~\cite{eerlings2025AISpectra,ding2025adapting}. Related human--AI research has also examined how people respond to disagreement among multiple AI advisors. Most closely related to our work, \citet{tsuchiya2026more} present users with one, three, or five similarly performing AI advisors with machine- or human-like appearances, showing that consensus among them can substantially shape users' reliance on them. Their study uses decision trees sampled from a random forest ensemble as individual AI advisors, whose predictions are communicated in text. We build on this line of work but investigate a different use of multiplicity: rather than presenting alternative models as additional advisors or aggregating their predictions, we use them to characterize the \emph{stability of the recommendation produced by a single deployed model} by relating it to those of a \emph{complete} Rashomon set. We treat each model in a Rashomon set as equally competent and trustworthy, rather than as purposefully deceptive or misleading~\cite{banovic2023being,lakkaraju2020how}, and consider each model's predictions individually. Instead, we ask whether information about the stability of a recommendation --- the \emph{decision stability} --- across model selections helps users evaluate it appropriately. We additionally consider \emph{decision-path-stability}, since similarly performing models can agree on an outcome while differing in the case-specific decision processes that lead to it~\cite{black2022model}. This approach enables us to study how \emph{visually} communicating model-selection sensitivity influences participants' decision-making and reliance on AI predictions, in a manner that scales to any number of models.

We designed and evaluated a decision-support interface in a simulated credit-risk assessment task where participants were assigned to one of three conditions: a \emph{single-model} baseline condition, a \emph{decision-stability} condition that additionally communicated agreement across the Rashomon set, and a \emph{decision-path-stability} condition that also included agreement among case-specific decision paths. Participants first assessed a case without AI support and subsequently made a final decision after receiving AI support. The cases systematically varied the ground-truth outcome, the deployed model's prediction, the majority prediction across the Rashomon set, and the strength of that majority. 
This design allows us to examine whether stability information changes participants' resistance to and reliance on the deployed model, how their decisions and confidence respond to the direction and strength of multi-model evidence, and whether these behavioral changes translate into greater decision accuracy. We additionally assess the workload and usability costs associated with communicating this information. Our evaluation is motivated by the following research questions (RQs):

\begin{resq}
    How does communicating decision stability and decision-path-stability affect decision accuracy?
    \label{rq1}
\end{resq}

\begin{resq}
    How does communicating decision stability and decision-path-stability affect participants' resistance to the deployed model's prediction, and how does resistance to the Rashomon-set majority depend on decision-path information and the strength of the majority?
    \label{rq2}
\end{resq}

\begin{resq}
    How do decision-stability configurations shape participants' decision-switching rate and confidence revision in response to the deployed model and Rashomon-set evidence?
    \label{rq3}
\end{resq}

\begin{resq}
    How does communicating decision stability and decision-path-stability affect perceived workload and system usability?
    \label{rq4}
\end{resq}

Our work makes three \textbf{contributions}: \textbf{(1)} we derive the concept of \emph{decision stability} from existing machine learning metrics to communicate model multiplicity at the level of an individual case, showing how often similarly performing models agree with the deployed model's prediction, while \emph{decision-path-stability} shows how consistently they rely on the same case-specific decision conditions; \textbf{(2)} we design three decision-support interfaces revealing model-selection sensitivity without replacing the deployed model or presenting alternatives as separate AI advisors; \textbf{(3)} we evaluate these interfaces in a controlled study varying deployed-model correctness, Rashomon-set majority correctness, and majority strength, examining decisions, confidence, reliance, workload, and usability.

\section{Related Work}
\label{sec:related-work}
Our work lies at the intersection of AI-assisted decision-making, human--AI reliance, and model multiplicity. We review reliance on AI advice, the Rashomon Effect and types of multiplicity, methods for characterizing and exploring Rashomon sets, and finally approaches to communicating model disagreement and multiple predictions to decision-makers.

\subsection{Reliance in Human-AI Decision-Making}
A central challenge in human--AI decision-making is that strong AI performance does not automatically translate into strong human--AI team performance~\cite{bansal2021Does,bucinca2021Trust,bussone2015Role,vaccaro2019Effects}. Whether AI assistance improves a decision depends on how people use the advice they receive: correct recommendations can only help when users are willing to follow them, while incorrect recommendations can harm performance when users defer to them. Effective collaboration, therefore, requires appropriate reliance: accepting useful AI advice while retaining the ability to reject advice that is incorrect~\cite{green2019principles,schemmer2023Appropriate}. In practice, however, people often struggle to determine when to rely on an algorithm: they have difficulties combining information about their own ability with the performance of the AI~\cite{green2019principles}, and subjective measures such as trust or preference for an AI system do not necessarily correspond to better decision-making behavior~\cite{buccinca2020proxy}. Similarly, \citet{banovic2023being} found that users trusted an AI advisor that exaggerated its competence more than an honest, trustworthy advisor. Moreover, without performance metrics such as accuracy, users' reliance is significantly influenced by agreement between AI predictions and their own judgments~\cite{lu2021Human}.

Providing more AI information does not necessarily solve this problem: explanations may help users understand or justify recommendations but can also increase reliance on incorrect advice rather than help identify errors~\cite{bucinca2021Trust,fok2024search,sivaraman2023ignore,he2025conversational,lakkaraju2020how}. Similarly, case-specific confidence estimates can calibrate reliance toward more confident AI predictions~\cite{cau2025exploring}, whereas local explanations may not; however, better calibrated reliance need not improve team performance when human and AI errors overlap~\cite{zhang2020effect}. This illustrates two common forms of inappropriate reliance: \emph{overreliance}, in which users accept incorrect AI recommendations, and \emph{underreliance}, in which they reject correct ones~\cite{passi2022overreliance}. Underreliance can arise from users overestimating their own performance~\cite{he2023Knowing}. Calibrating self-confidence can reduce underreliance and improve human--AI team performance, but does not reduce overreliance~\cite{ma2024are}. \citet{passi2022overreliance} link inappropriate reliance to an incomplete understanding of AI capabilities, performance, and functioning. More broadly, individual characteristics such as domain expertise, task familiarity, and AI literacy shape users' ability and willingness to evaluate AI advice, potentially contributing to both over- and underreliance~\cite{passi2022overreliance,cau2025exploring}.

Reliance can be measured in several ways~\cite{passi2022overreliance}. A common measure is the proportion of incorrect AI recommendations users accept~\cite{bucinca2021Trust}. Switch fraction captures how often users revise their initial answer to match AI advice, while related measures quantify the extent of this shift~\cite{lu2021Human,kim2020When}. Weight on advice (WOA) generalizes this by dividing the distance between initial and final judgments by the initial distance between the user's judgment and AI advice, with $0$ indicating no movement and $1$ full adoption~\cite{logg2019Algorithm}. \citet{schemmer2023Appropriate} propose Appropriateness of Reliance (AoR), a two-dimensional metric capturing relative self-reliance when AI advice is incorrect and relative AI reliance when it is correct, thereby distinguishing overreliance from underreliance. Building on this, \citet{morrison2024impact} introduce Deception of Reliance (DoR), measuring how incorrect explanations affect appropriate reliance by comparing correct AI reliance and correct self-reliance across correct and incorrect explanation conditions. While prior work establishes reliance as an important measure in AI-assisted decision-making influenced by multiple factors, the role of Rashomon-set stability information remains unexplored.

\subsection{The Rashomon Effect and Model Multiplicity}
\label{subsec:related_work:rashomoneffect}
\begin{figure}
    \centering\includegraphics[width=1.0\linewidth]{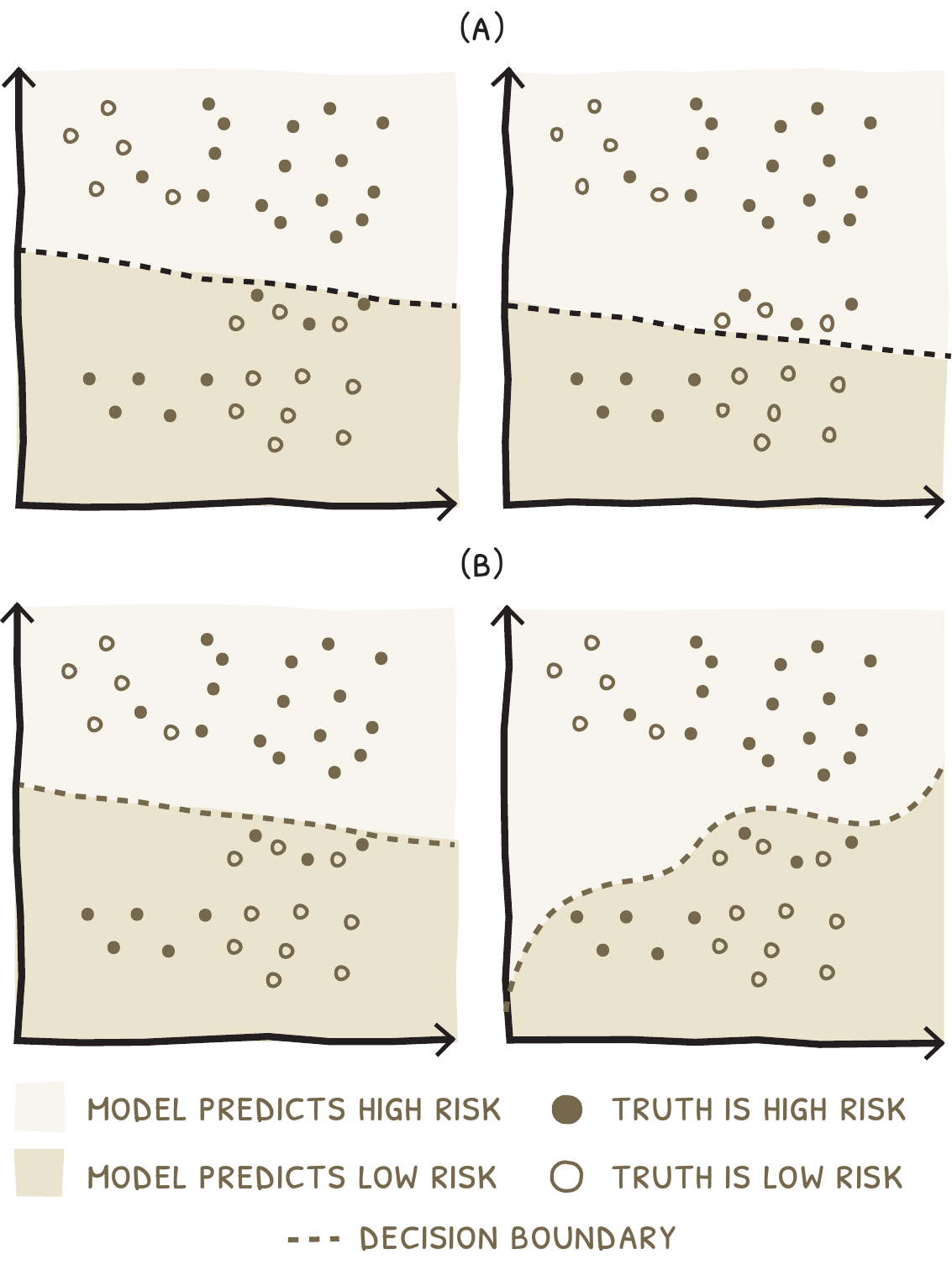}
    \Description{Four schematic classification plots arranged in two rows. All plots contain the same data points, where filled brown circles denote ground-truth high risk and hollow brown circles denote ground-truth low risk. Two light beige background shades indicate regions predicted as high and low risk, respectively, and dashed brown lines show model decision boundaries. The two plots in the top row, labeled A, have similar but differently positioned decision boundaries, illustrating that similarly performing models can assign different predictions to instances near the boundary. The two plots in the bottom row, labeled B, show more substantially different boundary shapes, including a nearly linear boundary and a curved boundary, illustrating variation in how similarly performing models separate the outcome classes.}
    \caption{Schematic illustration of predictive and procedural multiplicity adapted from \citet{black2022model}, with each subfigure comparing the predictions of two separate models with identical performance. (A) Predictive multiplicity: small differences between similarly performing models can cause individual cases to receive different predictions. (B) Procedural multiplicity: similarly performing models can partition the feature space in substantially different ways, reflecting different decision processes. Background colors indicate the predicted class, point colors indicate ground truth, and dashed lines denote model decision boundaries.}
    \label{fig:types_multiplicity}
\end{figure}

Decision support systems often rely on a single well-performing AI model; however, a predictive task allows multiple models with similarly strong aggregate performance. In such cases, the recommendation presented to a user can depend on which of these models was selected for deployment. This phenomenon is commonly described as the Rashomon Effect or model multiplicity: multiple models can achieve comparable predictive performance at the dataset level while differing in their predictions at the case level~\cite{breiman2001Statistical,black2022model,ganesh2025Systemizing}. Model multiplicity, therefore, introduces a form of model-selection sensitivity that is not captured by aggregate accuracy alone. Prior work commonly distinguishes between two types of multiplicity: \emph{predictive multiplicity}, concerning variation in model outputs, and \emph{procedural multiplicity}, which captures variation in how those outputs are produced~\cite{black2022model}. \Cref{fig:types_multiplicity}
illustrates the distinction between them schematically.

In classification tasks, predictive multiplicity can manifest as different models assigning different class labels or predicted probabilities to the same instance~\cite{marx2020Predictive, watson-daniels2023Predictive}. Measures such as ambiguity and discrepancy have been proposed to quantify the extent of this variation: at the prediction level, the ambiguity is the proportion of points in a given dataset that can be assigned a conflicting prediction by a competing classifier, whereas the discrepancy is the maximum proportion of conflicting predictions between the baseline classifier and a competing classifier for a given dataset. For an in-depth explanation, we refer to \citet{marx2020Predictive,watson-daniels2023Predictive}. Importantly, predictive multiplicity characterizes sensitivity to model choice rather than correctness: disagreement among similarly performing models indicates that an instance's prediction is not stable across plausible model choices, but does not by itself establish which prediction is correct.

Procedural multiplicity concerns differences in the processes by which similarly performing models arrive at their predictions~\cite{black2022model}. Models may differ in the features they use, their decision boundaries, or how they combine input features to produce an output~\cite{black2022model}. Such procedural differences can exist even when models agree on the final prediction for a particular instance. They can also become visible through model explanations: similarly performing models may produce substantially different feature attributions or other explanatory accounts for comparable predictions~\cite{laberge2023Partial,li2026practical,gunasekaran2024Whicha}. Consequently, agreement on an outcome does not necessarily imply agreement in the computational decision paths or evidence underlying that outcome.

These two forms of multiplicity motivate examining not only whether a particular prediction persists across similarly performing models, but also whether the case-specific processes supporting that prediction remain consistent.

\subsection{Finding and Exploring Rashomon Sets}

To study these alternative models systematically, prior work formalizes the set of sufficiently similar-performing models through the Rashomon set. Given a model class ($\mathcal{H}$), a loss function ($L$), and the optimal model ($f^*$), a common definition is:
\begin{equation}
    \mathcal{R}_{\epsilon}(\mathcal{H}, \epsilon) = \{f \in \mathcal{H} \mid L(f) \leq L(f^*) + \epsilon\},
    \label{eq:rashomon_set}
\end{equation}
where ($\epsilon \geq 0$) specifies the permitted difference in loss relative to the optimal model~\cite{semenova2022Existence,semenova2023,fisher2019All}. The Rashomon set therefore depends on the data, model class, objective, feature representation, and tolerance used to define it.

The existence of multiple models within this performance tolerance enables flexible model selection. Rather than selecting one single model based only on the primary predictive objective (e.g., accuracy), developers can compare Rashomon-set members on additional properties such as fairness~\cite{langlade2025Fairness,dai2025Be,holtgen2025Reconsidering}, interpretability~\cite{semenova2022Existence,semenova2023,rudin2019Stop}, and trustworthiness~\cite{hsu2026the}. Rashomon sets, therefore, provide a constrained space in which these trade-offs can be examined while remaining within the permitted performance tolerance. Doing so, however, requires methods to identify and characterize the qualifying models.

The Rashomon Effect can arise from several sources of variation in the modeling process: the training data and learning objective do not determine a unique solution, and choices regarding model class~\cite{biecek2024Performance}, data augmentation~\cite{ganesh2024Empirical}, hyperparameters~\cite{eerlings2025AISpectra}, and random initialization can further yield different models~\cite{black2022model,ganesh2025Systemizing}.

The extent to which a Rashomon set can be recovered depends strongly on the model class. In large or continuous hypothesis spaces, such as those of deep neural networks~\cite{lecun2015deep}, exhaustively enumerating every qualifying model is generally infeasible, and researchers instead construct finite empirical Rashomon sets~\cite{hsu2024dropoutbased,eerlings2026}. Approaches include repeated training with different seeds or hyperparameters~\cite{ganesh2024Empirical,eerlings2025AISpectra}, perturbing trained model parameters~\cite{hsu2022Rashomon}, stochastic sampling through dropout~\cite{hsu2024dropoutbased}, and evolutionary searching for affine transformations to alter network activations~\cite{eerlings2026}.

For more constrained, often interpretable model classes, specialized methods can more directly characterize or enumerate sets of high-performing models. Prior work has developed such methods for exploring or enumerating sets of sparse decision trees~\cite{xin2022Exploring}, rule lists~\cite{mata2022Computing,ciaperoni2024Efficient}, risk scores~\cite{liu2022FasterRisk}, and generalized additive models~\cite{zhong2023Exploring}. In particular, TreeFARMS finds the complete Rashomon set of sparse decision trees on binary data that satisfy a performance tolerance, while accounting for modeling constraints such as a tree depth budget~\cite{xin2022Exploring}. Within these constraints, this enables prediction agreement and decision-path variation to be calculated across every qualifying tree rather than across a sample of alternative models.

Beyond constructing these sets, prior work has developed interactive tools for exploring them. TimberTrek~\cite{wang2022TimberTrek} enables users to navigate and curate the sparse decision trees generated by TreeFARMS and inspect differences in their structures, while \citet{zhong2023Exploring} support interactive exploration of sets of sparse generalized additive models~\cite{hastie1986generalized}. These tools primarily help model developers and analysts understand, compare, and select among alternative high-performing models. How information about such variation can instead be distilled and communicated to people making decisions with AI is the focus of~\cref{subsec:communication}.

\subsection{Communicating Model Disagreement and Decision Stability}
\label{subsec:communication}

Prior work shows that exposing alternatives or disagreement can change how people use AI advice. Alternative-aware visualizations can make users consider outcomes beyond a model's top prediction~\cite{guo2019Visualizinga}, while showing the individual predictors behind an ensemble, such as a random forest~\cite{Breiman2001}, can change how much weight users place on the ensemble prediction~\cite{taudien2024Onea}. In particular, \citet{taudien2024Onea} found that users relied more on an ensemble when its individual predictions were shown, though this effect weakened as those predictions diverged. Similarly, \citet{lu2024Does} found that providing a second opinion reduced reliance on a primary AI. This could reduce overreliance when the primary AI was wrong, but also increase underreliance when it was correct. Together, these findings suggest that disagreement can encourage users to examine AI advice more carefully, but does not necessarily lead to more appropriate reliance on it.

Recent work has extended this idea to settings with multiple AI advisors. \citet{tsuchiya2026more} presented participants with similarly performing AI models and found that people were more likely to follow the AI recommendation when the advisors agreed, whereas disagreement reduced reliance and could also reduce confidence and decision quality. Related work further suggests that presenting several AI agents can introduce social influence beyond the information they provide: \citet{song2025Greater} found larger opinion shifts when the same arguments were distributed across five AI agents rather than presented by a single agent. Furthermore, \citet{meyer2025Perceptionsb} found that informing stakeholders about model multiplicity did not significantly reduce overall fairness perceptions, but participants had clear preferences for how disagreement should be handled, favoring human intervention over randomization or simply ignoring multiplicity. Together, these findings suggest that disagreement among similarly performing AI systems can shape users' reliance and confidence, while stakeholders also care about how such multiplicity is presented and resolved rather than only whether it exists.

Work on model multiplicity has also begun to expose this variation. \mbox{AI-Spectra}~\cite{eerlings2025AISpectra} enables users to explore disagreement across similarly performing models, while \citet{ding2025adapting} show how predictions can change across alternative data-processing and modeling choices. Rather than treating these alternatives as additional advisors, such systems make visible that an individual prediction can depend on modeling choices. However, this work has primarily focused on supporting exploration of model variation rather than examining how a concise representation of that variation affects reliance during repeated AI-assisted decisions.

In our work, we do not present the models in the Rashomon set as additional advisors, nor do we aggregate their predictions into a replacement ensemble output. Instead, we retain the recommendation of a single deployed model and use agreement across comparably performing alternatives to communicate how sensitive that recommendation is to model selection. This approach explicitly contrasts with an ensemble model, which aggregates the predictions of multiple models into a single prediction instead. However, these concepts are not mutually exclusive: since ensembles are also predictive models, a Rashomon set could itself consist of multiple similarly performing ensembles. Importantly, stability is not equivalent to correctness, nor is it an indication of model confidence or trustworthiness. Strong agreement across a Rashomon set indicates that an individual prediction is relatively insensitive to model selection, whereas disagreement indicates greater sensitivity to which model is chosen. Neither establishes whether the deployed or majority prediction is correct. Communicating stability may therefore help users assess how robust an AI prediction is to model selection, but it may also introduce over- or underreliance if agreement is interpreted as evidence of correctness. We examine how communicating case-specific decision stability and decision-path-stability affects reliance on AI advice and decision performance.

\section{Rashomon-Set Decision-Support Interfaces}
\label{sec:interfaces}
We present three decision-support interfaces that progressively reveal model-selection sensitivity: a \emph{single-model} interface displaying the deployed prediction and case-specific decision path, a \emph{decision-stability} interface adding Rashomon-set prediction agreement, and a \emph{decision-path-stability} interface additionally revealing computational decision-path variation. The latter two address predictive and procedural multiplicity, respectively (\cref{subsec:related_work:rashomoneffect}).

\begin{figure*}[t]
    \centering
    \includegraphics[width=\textwidth]{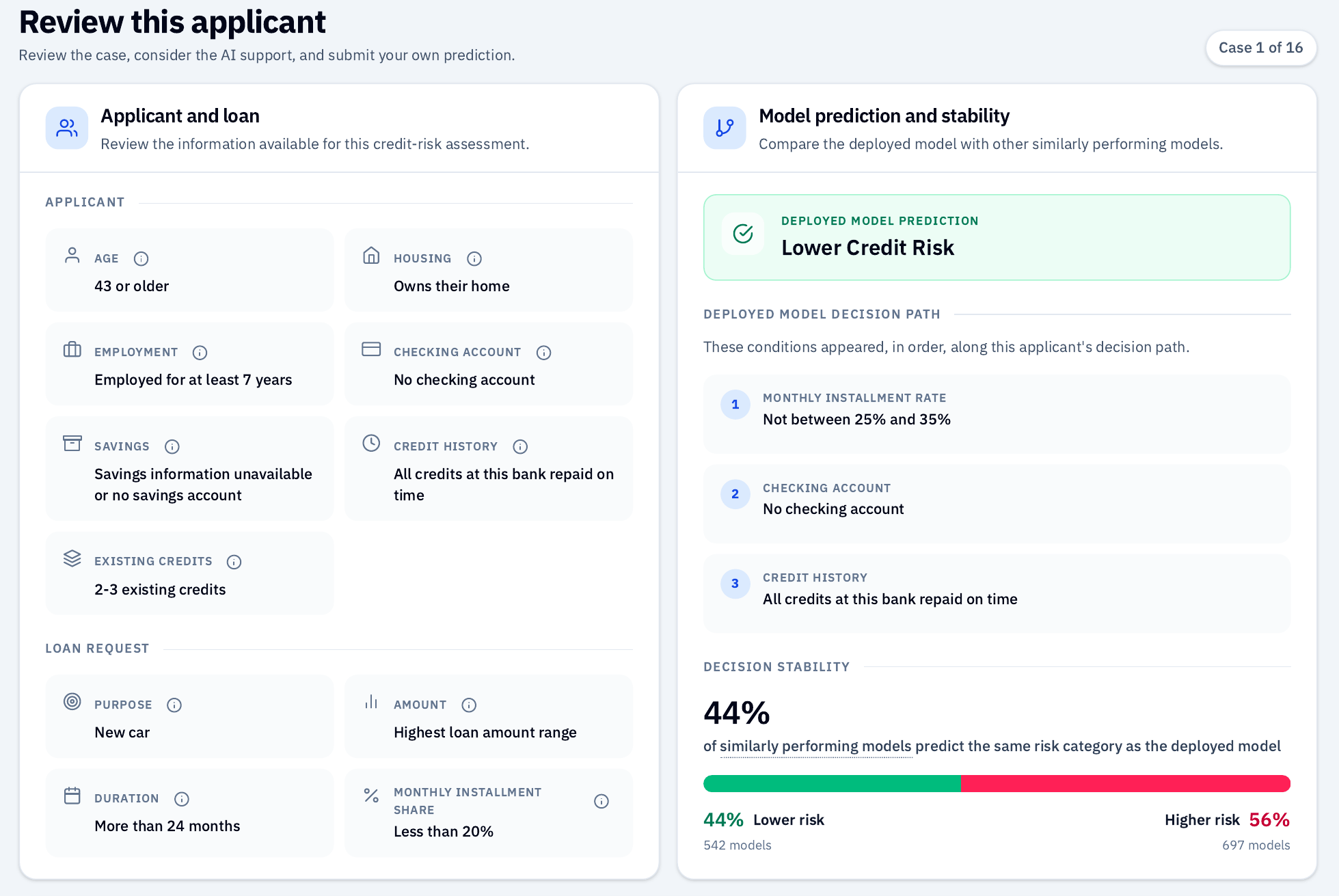}
    \Description{Screenshot of the decision-stability interface for one credit-risk assessment case. The interface is divided into two main columns. The left column lists the applicant and loan information, including age, housing, employment, checking-account status, savings, credit history, existing credits, loan purpose, loan amount, duration, and monthly installment share. The right column presents the deployed model's prediction of Lower Credit Risk, followed by a three-step case-specific decision path based on monthly installment rate, checking account, and credit history. Below this, the Decision Stability section states that $44$\% of similarly performing comparison models make the same prediction as the deployed model. A horizontal distribution bar shows $44$\% predicting lower risk, corresponding to $542$ models, and $56$\% predicting higher risk, corresponding to $697$ models. The interface also contains controls for the participant to submit their own lower- or higher-risk prediction.}
    \caption{Overall layout of the AI-assisted decision interface, shown here for the decision-stability condition. Applicant and loan information are presented in a persistent panel on the left. The right-hand panel presents the deployed model's prediction and case-specific decision path together with condition-dependent AI-support information. The left-hand panel and overall layout remain constant across experimental conditions; only the additional information shown in the AI-support panel varies.}
    \label{fig:overall-interface}
\end{figure*}

\begin{figure}[!t]
    \centering

    \begin{subfigure}{1\linewidth}
        \centering
        \includegraphics[width=\linewidth]{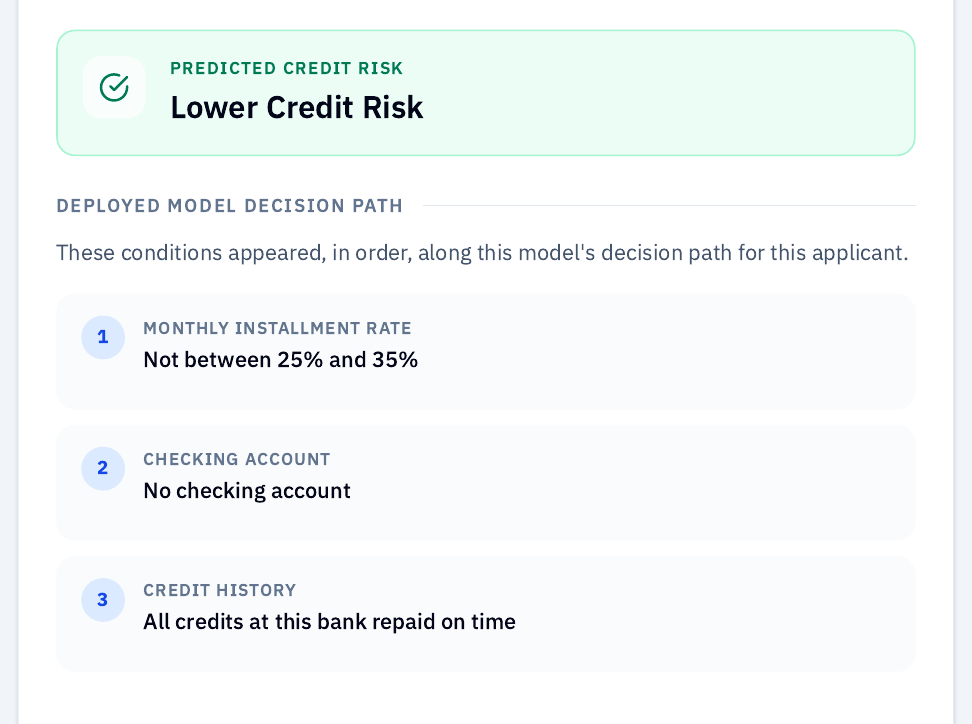}
        \Description{Cropped interface panel showing the information available in the single-model condition. The deployed model predicts Lower Credit Risk. Below the prediction, a three-step decision path lists a monthly installment rate not between $25$\% and $35$\%, no checking account, and a credit history in which all bank credits were repaid on time.}
        \caption{Deployed model information}
        \label{fig:condition-panels-a}
    \end{subfigure}

    \begin{subfigure}{1\linewidth}
        \centering
        \includegraphics[width=\linewidth]{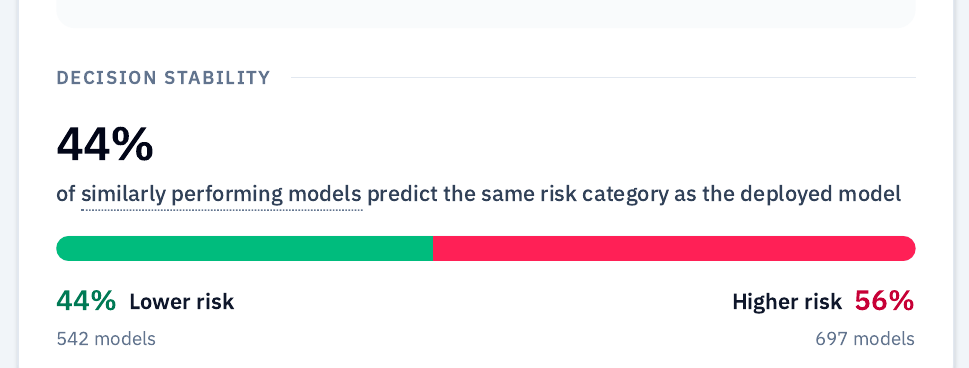}
        \Description{Cropped Decision Stability component showing that $44$\% of similarly performing comparison models predict the same risk category as the deployed model. A horizontal distribution bar shows $44$\% predicting lower risk, corresponding to $542$ models, and $56$\% predicting higher risk, corresponding to $697$ models.}
        \caption{Decision-stability information}
        \label{fig:condition-panels-b}
    \end{subfigure}

    \begin{subfigure}{1\linewidth}
        \centering
        \includegraphics[width=\linewidth]{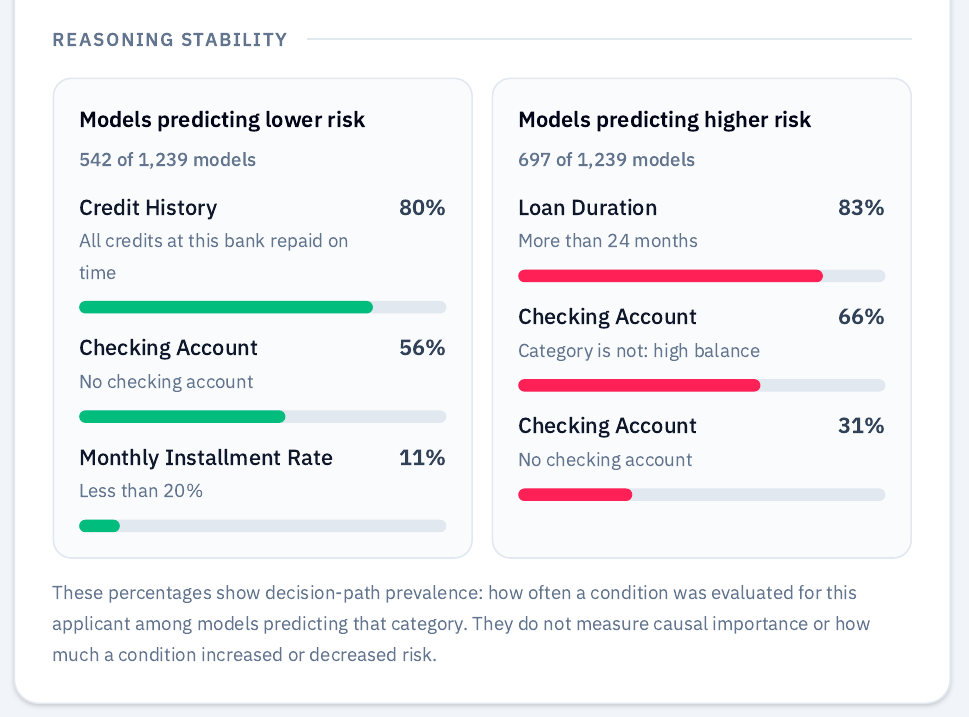}
        \Description{Cropped Computational Decision Path Stability component comparing case-specific decision-path conditions within the lower- and higher-risk model groups. Among models predicting lower risk, $80$\% of paths contain the displayed credit-history condition, $56$\% contain no checking account, and $11$\% contain a monthly installment rate below $20$\%. Among models predicting higher risk, $83$\% of paths contain a loan duration above $24$ months, $66$\% contain a checking-account condition indicating that the category is not high balance, and $31$\% contain no checking account.}
        \caption{Decision-path-stability information}
        \label{fig:condition-panels-c}
    \end{subfigure}
    \Description{Three vertically arranged cropped interface panels illustrating the cumulative information shown across experimental conditions. The first panel shows the deployed model's prediction and case-specific decision path, which are present in all conditions. The second panel shows the additional Decision Stability information, summarizing how predictions are distributed across similarly performing models. The third panel shows the additional Computational Decision Path Stability information, summarizing how frequently particular feature conditions occur in the decision paths of models predicting each risk category.}
    \caption{Comparison of the information introduced across the three interfaces. All interfaces include the deployed model's prediction and case-specific decision path. Panel~(\subref{fig:condition-panels-a})~shows this common single-model information. Panel~(\subref{fig:condition-panels-b})~shows the additional decision-stability information. Panel~(\subref{fig:condition-panels-c})~shows the additional decision-path information.}
    \label{fig:condition-panels}
\end{figure}

Across interfaces, the layout remains unchanged: the panel on the left displays the applicant and requested loan information, while the panel on the right shows AI decision-support information that varies between interfaces. \Cref{fig:overall-interface} shows the complete interface using the decision-stability interface as a representative example. \Cref{fig:condition-panels} then compares the interface-dependent decision-support panels.

\subsection{Design Rationale}
\label{subsec:design_rationale}
Deploying a single predictive model offers decision-makers a single solution to the prediction task. We consider this single-model case as a baseline, and aim to make model-selection sensitivity increasingly visible by placing the deployed prediction in the context of the broader Rashomon set. However, presenting each qualifying model as an individual advisor scales poorly, as Rashomon sets can grow substantially depending on the model class and construction method, requiring users to reconcile numerous recommendations and risking information overload.

We instead summarize the distribution of individual predictions across the Rashomon set in a single visualization, rather than combining them into an ensemble prediction. By retaining the deployed model's prediction as the focal recommendation, we reveal how broadly it is supported by similarly performing alternatives and whether it agrees with or opposes the Rashomon-set majority. Following~\Cref{subsec:related_work:rashomoneffect}, a prediction supported by most models may still be wrong, while a prediction supported by relatively few models may nevertheless be correct. Moreover, agreement at the prediction level does not imply agreement in how that prediction is reached. To expose this additional source of model-selection sensitivity, our third interface complements prediction-level stability with information about how frequently particular conditions occur along the case-specific decision paths of models that produce each outcome.

To isolate the impact of the components introduced in each interface, the applicant information, the deployed model, the deployed model prediction, the deployed model decision path, and the overall interface structure remain constant across conditions. The interfaces are cumulative: the decision-stability interface adds aggregate prediction information to the single-model interface, while the decision-path-stability interface additionally includes decision-path information across the Rashomon set.

\subsection{Single-Model Interface}
The single-model interface (\Cref{fig:condition-panels-a}) displays the deployed model's predicted credit-risk category and its case-specific decision path for the current applicant. The path presents, in order, the feature conditions the model considers before reaching its prediction. No information about other similarly performing models is shown in this condition. Users interact only with the deployed model's prediction and its underlying computational decision path without knowing whether alternative models would reach the same outcome or rely on the same information.

\subsection{Decision-Stability Interface}
The decision-stability interface retains the deployed model's prediction and decision path and adds an aggregate summary of predictions across the Rashomon set (\Cref{fig:condition-panels-b}). The interface reports the proportion of similarly performing models that predict the same risk category as the deployed model, together with the full distribution of predictions across the two risk categories. Percentages and model counts are shown for both outcomes.
This representation makes it possible to identify cases in which the deployed model's prediction is supported by most similarly performing alternatives, as well as cases in which it belongs to the minority. For example, \Cref{fig:overall-interface,fig:condition-panels-b} illustrate a case in which the deployed model predicts lower credit risk, while only $44$\% of the comparison models produce the same prediction and $56$\% predict higher credit risk. The relative sizes of the two groups show how sensitive the prediction for this case is to the choice of model within the constructed Rashomon set.

\subsection{Decision-Path-Stability Interface}
\label{sec:decision-path-stability-interface}
The decision-path-stability interface adds case-specific computational decision-path information to the previous interface, which we labeled as \emph{Reasoning Stability}.
In addition to the lower- and higher-risk model groups shown in the decision-stability visualization, this interface also shows the three most frequent feature conditions along their decision paths, together with the proportion of models in that group whose paths contain each split condition.
In the example shown in~\Cref{fig:condition-panels-c}, $80$\% of decision paths among models predicting lower credit risk contain the displayed credit-history split condition, $56$\% contain the absence of a checking account, and $11$\% contain a monthly installment rate below $20$\%. Among models predicting higher credit risk, $83$\% of paths contain a loan duration above $24$ months, $66$\% contain the displayed split condition indicating the absence of a high balance, and $31$\% contain the absence of a checking account.
These percentages indicate the prevalence of each split condition across case-specific decision paths within a prediction group. They do not represent feature importance, causal influence, or the magnitude of a feature's effect on predicted risk.

\section{Construction of Study Materials}
We use TreeFARMS~\cite{xin2022Exploring} to construct the complete Rashomon set of sparse decision trees under the binary feature representation and search constraints used in our study. This provides the basis for computing the prediction- and decision-path information presented in our interfaces across all models satisfying the specified performance constraints.

\subsection{Dataset and Preprocessing}
We employ the widely used South German Credit dataset~\cite{south_german_credit_522}, which contains $1000$ credit applicants described by $20$ features and a binary credit-risk label. The data were collected between $1973$ and $1975$. Of the $1000$ applicants, $700$ are labeled as good credit risks (label $1$) and $300$ as bad credit risks (label $0$). In the participant-facing interface, we refer to these outcomes as \emph{lower credit risk} and \emph{higher credit risk}, respectively. Because the dataset does not provide a predefined test partition, we divided the data into an $80$\% training split and a $20$\% held-out test split. The original variable names and descriptions were translated from German into English using the dataset's documentation.

We reduced the original feature space before model construction for two reasons. First, we excluded sensitive attributes, including foreign-worker status and the combined personal-status-and-sex variable. Second, presenting all remaining features would result in comparatively dense applicant profiles, increasing the amount of information presented in the interface discussed in~\Cref{sec:interfaces}. In particular, we wanted the information used by the predictive models to be presented meaningfully and accessibly in a user-facing interface and in model decision paths. We therefore selected the following $11$ features: age, housing, employment duration, checking-account status, savings, credit history, number of existing credits, loan purpose, loan amount, loan duration, and installment rate. These same features were used for training the models.

Since TreeFARMS operates only on binary features, the retained features had to be transformed before model construction. We one-hot encoded categorical features; continuous features, such as age and loan amount, were discretized into quartile-based bins. Specifically, each variable was partitioned into four mutually exclusive intervals bounded by its $25$th, $50$th, and $75$th percentiles. This resulted in $73$ binary predictor columns.

Since directly exposing the binary features would make individual cases difficult to interpret, we manually mapped the encoded features back to natural-language descriptions for the participant-facing interface. Numerical intervals are presented as ranges such as ``$43$ or older'' or ``more than $24$ months'', while categorical indicators are translated into descriptions such as ``no checking account'' or ``all credits at this bank repaid on time''.

\subsection{Constructing the Rashomon Set}
TreeFARMS enumerates sparse decision trees within a specified performance bound. Here, we used a Rashomon-bound multiplier of $0.05$, allowing models with a loss of at most $1.05 \cdot L(f^*)$. We set the maximum tree depth to $4$, as allowing deeper trees substantially increased the search space and made exhaustive enumeration impractical within a reasonable amount of time. All other parameters were kept at their default values. Under these settings, TreeFARMS produced a Rashomon set containing $1240$ decision trees; mean training accuracy was $73.94$\% ($SD=0.77\%$), while mean test accuracy was $70.86$\% ($SD=1.26\%$). Whereas TreeFARMS yields \emph{all} decision trees in the Rashomon set under a given parametrization, other types of data or models would require techniques that find an empirical \emph{slice} instead (see~\Cref{sec:limitations-future-work}).

To represent the conventional single-model setting, we simply picked the first model returned by TreeFARMS as the deployed model. This model achieved a training accuracy of $75.13$\% and a test accuracy of $71.50$\%. We exclude the deployed model when computing the aggregate prediction and decision-path information shown in the interfaces. The resulting comparison set, therefore, contains the remaining $1239$ qualifying models.

\subsection{Computing Decision Stability}
\label{sec:computing-decision-stability}
For an applicant $x$, deployed model $f_d$, and Rashomon set $\mathcal{R}$, we define the decision stability of the deployed prediction as
\begin{equation}
    \mathcal{S}(x,f_d,\mathcal{R})
    =
    \frac{1}{\lvert \mathcal{R} \rvert}
    \sum_{f\in\mathcal{R}}
    \mathbb{1}\left[f(x)=f_d(x)\right],
    \label{eq:decision_stability}
\end{equation}
where $\mathbb{1}[\cdot]$ denotes the indicator function. Decision stability, therefore, represents the proportion of models in the Rashomon set that predict the same credit-risk category as the deployed model for applicant $x$.

We additionally compute the complete distribution of predictions across the two outcome classes. For each possible label $y$,
\begin{equation}
    p_y(x, \mathcal{R})
    =
    \frac{1}{\lvert \mathcal{R} \rvert}
    \sum_{f\in\mathcal{R}}
    \mathbb{1}\left[f(x)=y\right].
    \label{eq:class_distribution}
\end{equation}
The majority prediction across the Rashomon set is consequently
\begin{equation}
    y_{\mathrm{maj}}(x,\mathcal{R})
    =
    \arg\max_y p_y(x,\mathcal{R}).
    \label{eq:rashomon_majority}
\end{equation}
This distinction between decision stability and the Rashomon-set majority is important because the deployed model does not need to belong to the majority. For example, if $41$\% of the Rashomon set produces the deployed model's prediction while $59$\% predicts the alternative outcome, the deployed prediction has a decision stability of $0.41$, while the Rashomon-set majority favors the competing outcome. To construct the study cases, we further distinguish the strength of the Rashomon-set majority: we consider an outcome to have a \emph{supermajority} when more than two-thirds of the models in the Rashomon set predict that outcome, a threshold in line with common definitions in parliamentary procedure~\cite{robert2020robert}. We treat a majority exceeding $50$\% but not the two-thirds threshold as a simple \emph{majority} instead. We define them as follows:
\begin{equation}
    \text{SupMaj}(x,\mathcal{R}) \iff \max_y p_y(x,\mathcal{R}) > \frac{2}{3},
\end{equation}
\begin{equation}
    \text{Maj}(x,\mathcal{R}) \iff \frac{1}{2} < \max_y p_y(x,\mathcal{R}) \leq \frac{2}{3}.
\end{equation}
The proportion of models that (dis)agree conveys how stable a prediction is in relation to the complete Rashomon set. Importantly, this is \emph{not} a metric of correctness, confidence, or trustworthiness. Our definitions are closely linked to ambiguity and discrepancy discussed in~\Cref{subsec:related_work:rashomoneffect}, from which we derive decision stability and (super)majority as a way to communicate model multiplicity at the level of an individual case.

\subsection{Computing Decision-Path-Stability}

To show variation in how the alternative models arrive at their predictions, we extract the case-specific decision path followed by each tree for every study applicant. A decision path consists of the sequence of feature conditions evaluated by a tree before reaching its predicted credit-risk category. The deployed model's decision path is extracted separately and shown in all interface conditions. For the decision-path-stability information, we instead use the remaining $1239$ models in the comparison set. For each applicant, these models are first split based on their predictions. Within each prediction group, we count how frequently each feature--value condition occurs along the case-specific decision paths. These counts are normalized by the number of models that produce the corresponding prediction, yielding the percentage of models in that group for which a particular condition holds. We then select the three most frequent conditions for each predicted outcome and present them in the interface as discussed in \Cref{sec:decision-path-stability-interface}.

\subsection{Selecting Study Cases}
\label{subsec:study_cases}

We selected study cases using a full factorial design over four binary factors: the applicant's ground-truth label (lower or higher credit risk), the deployed model's prediction, the majority prediction of the Rashomon-set comparison models, and whether that majority constituted a supermajority. Crossing these factors yields $2^4 = 16$ configurations, from which we selected one case each. This ensures that both the deployed model and the Rashomon-set majority are correct in half the cases, covering all combinations of their correctness. This design allows us to investigate participants' responses to model disagreement and majority strength without assuming that either prediction is correct. Cases were selected from the held-out test set where possible; three configurations absent from this partition were represented by matching training-set cases.

\section{User Study}
We conducted a controlled user study in a simulated credit-risk assessment task to investigate how communicating decision stability and decision-path-stability affects reliance on AI advice relative to the common single-model alternative. We compared the three decision-support interfaces introduced in~\Cref{sec:interfaces} using the study cases constructed in~\Cref{subsec:study_cases} via the following conditions: \emph{single model} (\condOne), \emph{decision stability} (\condTwo), and \emph{decision-path-stability} (\condThree). Our study was approved by the
\makeatletter
\if@ACM@anonymous
\emph{[anonymized ethical committee of our institution]}.
\else
Social and Societal Ethics Committee (SMEC) of Hasselt University.
\fi
\makeatother

\subsection{Hypotheses}
\label{sec:hypotheses}
Building on the prior work discussed in~\Cref{sec:related-work}, we formulated four hypotheses mapped to the research questions concerning the effects of stability information on decision accuracy, resistance to AI advice, responsiveness to multi-model evidence, and effects on perceived workload and usability:

\begin{hyp}
    \textbf{Additional decision stability information improves decision accuracy.} 
    We expect that revealing agreement and disagreement among similarly performing models helps participants assess when to rely on or question the deployed model's prediction. Consequently, we expect final decision accuracy to increase as the interfaces expose progressively more information about decision stability and the decision paths underlying alternative predictions, from \condOne to \condTwo to \condThree.
    \label{hyp:accuracy}
\end{hyp}

\begin{hyp}
    \textbf{Stability information shapes resistance to AI advice.}
    \label{hyp:resistance}

    \begin{hypsub}
        \textbf{Resistance to the deployed model.}
        We expect participants in the \condTwo and \condThree conditions to be more likely than those in the \condOne condition to maintain disagreement with the deployed recommendation when they initially oppose it, and to move away from it after initially agreeing with it.
        \label{subhyp:resistance_deployed}
    \end{hypsub}
    
    \begin{hypsub}
        \textbf{Resistance to the Rashomon-set majority.}
        We expect decision-path information to decrease resistance to the Rashomon-set majority because it exposes additional information that can appear more convincing; participants in the \condThree condition should therefore be more likely than those in the \condTwo condition to follow the majority. We further expect a supermajority to reduce resistance further, because broader agreement signals a more robust prediction.
        \label{subhyp:resistance_majority}
    \end{hypsub}
\end{hyp}

\begin{hyp}
    \textbf{Stability information increases decision and confidence responsiveness to multi-model evidence.}
    \begin{hypsub}
        \textbf{Confidence steering.}
        We expect stability information to produce more frequent revisions of confidence because participants receive evidence about whether the deployed prediction is stable or contested. Importantly, this prediction is directional about responsiveness rather than indicating a benefit: both positive and negative steering may increase because stability indicates robustness, not correctness.
        \label{subhyp:confidence_steer}
    \end{hypsub}
    \begin{hypsub}
        \textbf{Decision switching toward multi-model consensus.}
        We expect participants to be more likely to change their initial decision when the deployed model and the Rashomon-set majority jointly support the alternative outcome than when they disagree. We expect this tendency to be strongest when the Rashomon-set majority constitutes a supermajority.
        \label{subhyp:switch}
    \end{hypsub}
    \label{hyp:responsiveness}
\end{hyp}

\begin{hyp}
    \textbf{Perceived workload increases and usability decreases as more multi-model evidence is revealed.}
    We expect the perceived workload to increase and the perceived usability to decrease as more multi-model information is revealed. We expect an increase in workload and a decrease in usability from \condOne to \condTwo, and then again from \condTwo to \condThree.
    \label{hyp:workload-usability}
\end{hyp}

\subsection{Study Design}
\label{sec:study-design}
We used a between-subjects design with the three interfaces introduced in~\Cref{sec:interfaces} as independent variables. The study was designed to be completed in a single, uninterrupted session. Participants could withdraw at any time, while incomplete sessions exceeding six hours were marked as inactive. To maintain approximately equal sample sizes, participants were adaptively assigned to the condition with the fewest completed or potentially active participants, excluding withdrawn and inactive sessions from the counts. Ties were resolved uniformly at random (see Appendix~\Cref{app:participant_attrition} for the assignment algorithm). All participants evaluated the same $16$ applicant cases selected as described in~\Cref{subsec:study_cases}, presented in an independently randomized order to avoid potential order effects.

\subsection{Participants}
We reached \nRecruited participants via university mailing lists, word of mouth, and social media outreach. Of these, \nParticipants participants completed the study and were eligible to be included in the final sample; $18$ of them did not complete or withdrew from the study (see Appendix~\ref{app:participant_attrition} for an overview of participant attrition). Participants were distributed across conditions as follows: $17$ in \condOne, $18$ in \condTwo, and $18$ in \condThree. $36$ participants identified as male, $16$ as female, and one preferred not to report their gender. Most participants were between $18$ and $34$ years old: $19$ ($35.85\%$) were aged $18$--$24$, and $26$ ($49.06\%$) were aged $25$--$34$. Four participants ($7.55\%$) were aged $35$--$44$, two ($3.77\%$) were aged $45$--$54$, and two ($3.77\%$) were aged $55$--$64$. Regarding education, $28$ participants ($52.83\%$) reported a master's degree as their highest completed level of education, $17$ ($32.08\%$) a bachelor's degree, seven ($13.21\%$) a doctoral degree, and one ($1.89\%$) secondary education or lower. We had no exclusion criteria based on prior experience with AI, finance, or credit assessment, and therefore recruited participants with varying levels of familiarity with these topics. The only inclusion criterion was that participants had to be at least $18$ years old.

\subsection{Procedure}
\label{subsec:userstudy:study_procedure}
\begin{figure*}[t]
    \centering
    \includegraphics[width=\linewidth]{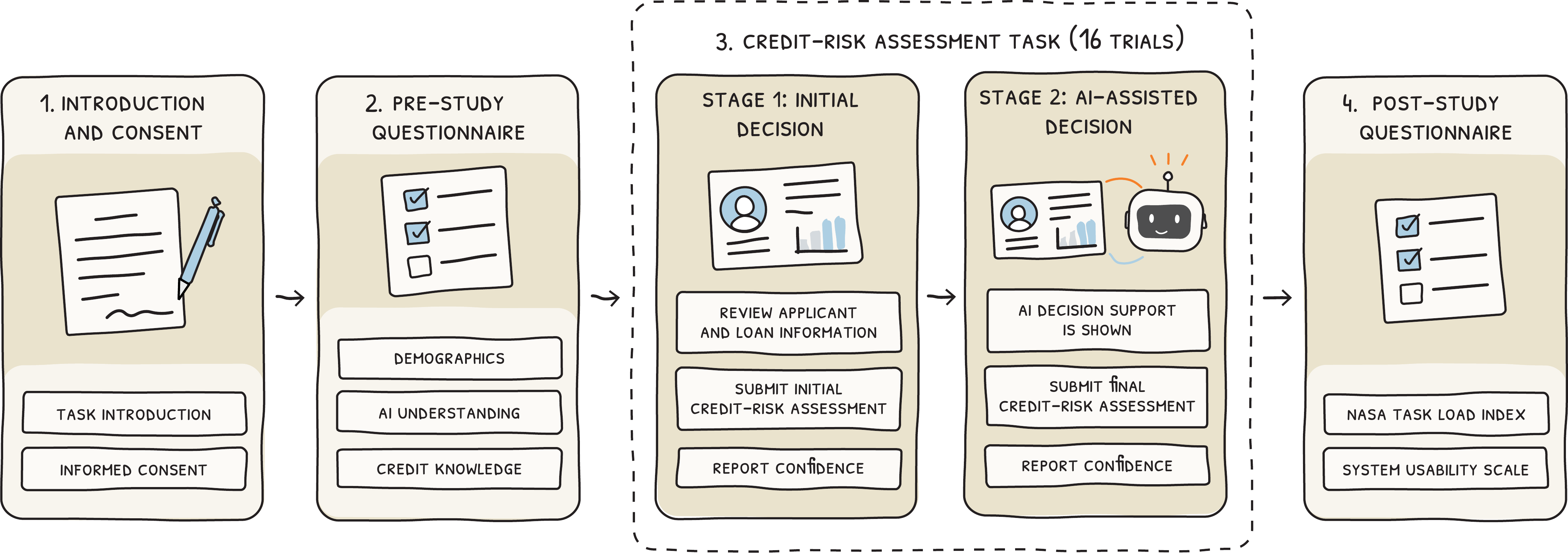}
    \Description{Flowchart of the online study procedure arranged from left to right in four stages. First, participants receive the task introduction and provide informed consent. Second, they complete a pre-study questionnaire covering demographics, self-reported AI understanding, and credit-assessment knowledge. Third, participants complete $16$ credit-risk assessment trials. Each trial contains two stages: in Stage $1$, participants review applicant and loan information, submit an initial unaided credit-risk assessment, and report their confidence; in Stage $2$, AI decision support is shown, after which participants submit a final credit-risk assessment and report their confidence again. The two trial stages are enclosed together to indicate that this sequence is repeated for all $16$ cases. Finally, participants complete a post-study questionnaire consisting of the NASA Task Load Index and the System Usability Scale. Arrows connect the stages in chronological order.}
    \caption{Overview of the study procedure. Participants first completed a pre-study questionnaire, followed by $16$ two-stage credit-risk assessment trials consisting of an initial unaided decision and a final AI-assisted decision. After completing all trials, participants completed the NASA-TLX and SUS questionnaires.}
    \label{fig:procedure}
\end{figure*}

We summarize the study procedure in~\Cref{fig:procedure}. The study was conducted entirely online through a web-based interface. Participants first received an introduction to the task, provided informed consent, and read the study instructions. Participants could quit the study at any time by pressing the ``Withdraw from study'' button in the interface; closing the browser tab also ended their session. They then provided demographic information, self-assessed credit-assessment knowledge, and self-reported AI understanding (see~\Cref{subsec:userstudy:measures}).
The main study task consisted of $16$ credit-risk assessment trials, each following a two-stage decision process. Participants first reviewed the applicant and loan information and submitted an initial unaided credit-risk assessment and confidence rating. After submission, the AI decision-support interface for their assigned condition was shown. Participants then submitted their final AI-assisted credit-risk assessment, which was locked before they reported their final confidence.
Once a response was submitted at any stage, participants could not return to a previous screen or modify an earlier answer. This sequence was repeated until all $16$ trials had been assessed. Participants then filled in the NASA Task Load Index (NASA-TLX)~\cite{HART1988139} followed by the System Usability Scale (SUS)~\cite{brooke1995SUS}. The study then concluded; participants could enter a voluntary raffle for a gift card.
Median completion times were $14.73$ minutes (IQR: $12.31$--$20.33$) for \condOne, $17.66$ minutes (IQR: $15.76$--$20.80$) for \condTwo, and $25.29$ minutes (IQR: $21.22$--$29.35$) for \condThree.

\subsection{Measures}
\label{subsec:userstudy:measures}
Participants' self-reported understanding of AI was assessed using the six-item \emph{Understand AI} subscale of the modular Meta AI Literacy Scale (MAILS)~\cite{carolus2023MAILS}. This subscale assesses participants' perceived knowledge of AI concepts and definitions, their ability to assess the opportunities, limitations, advantages, and disadvantages of AI, and their ability to envision new and possible future uses of AI. It was administered before the decision task to minimize priming effects from other MAILS facets that could increase participants’ hesitation to rely on AI. Participants rated how pronounced each statement was on an $11$-point Likert scale~\cite{likert1932technique} ranging from $0$ to $10$.
We assessed participants’ prior familiarity with credit assessment using a five-level self-report item ranging from little or no knowledge to professional experience. The item characterized self-perceived domain familiarity rather than validated expertise.

To assess resistance to AI advice, we compare participants' \emph{initial} unaided assessment ($D_0$) with their \emph{final} AI-assisted decision ($D_f$). We distinguish two forms of resistance: \emph{continued non-adoption} occurs when participants initially disagree with the deployed model and maintain their disagreement after receiving AI support ($(D_0 \neq \condOne)\wedge(D_f \neq \condOne)$); \emph{rejection} occurs when participants initially agree with the deployed model but subsequently choose the alternative outcome ($(D_0 = \condOne)\wedge(D_f \neq \condOne)$). This distinction separates maintaining an initial judgment from abandoning previously accepted AI advice. In \condTwo and \condThree, where the Rashomon-set majority prediction ($y_{\mathrm{maj}}$) was also shown, we define continued non-adoption ($(D_0 \neq y_{\mathrm{maj}})\wedge(D_f \neq y_{\mathrm{maj}})$) and rejection ($(D_0 = y_{\mathrm{maj}})\wedge(D_f \neq y_{\mathrm{maj}})$) of the majority analogously.

We measure changes in participants' initial decisions after receiving AI advice using the \emph{decision-switching rate}: a switch occurs whenever the final decision differs from the initial decision ($(D_0 \neq D_f)$). We also consider the direction of these switches, both relative to the deployed model and the Rashomon-set majority and relative to the ground truth: because decisions are binary, a switch after an incorrect initial decision always corrects it, whereas a switch after a correct initial decision always makes it wrong.

We assess \emph{steering} by jointly considering changes in decision correctness and self-reported confidence between the initial and final assessment. We consider \emph{positive steering} when a participant changes from an incorrect to a correct decision, remains incorrect but decreases confidence, or remains correct while increasing confidence. We separately identify \emph{confidence reduction while correct}, in which the participant remains correct but reports lower confidence; lower confidence in a correct answer may reflect increased caution or uncertainty introduced by the AI, but it does not directly worsen the decision outcome. Finally, we consider \emph{negative steering} when a participant changes from a correct to an incorrect decision or remains incorrect with an increased confidence.

For each case, we distinguish the deployed model's prediction from the majority prediction across the Rashomon-set comparison models. They agree when they predict the same credit-risk category, and disagree when they differ. We additionally distinguish between a simple majority and a supermajority, as discussed in~\Cref{sec:computing-decision-stability}.

After participants had completed all $16$ decision tasks, we assessed perceived workload using the unweighted NASA-TLX and perceived system usability of the decision-support interface using the SUS. Participants rated each statement on a five-point scale and scores were computed according to the formulas discussed in the respective papers, which involve reverse-scaling items and normalizing total scores.

\subsection{Analysis}

Trial-level behavioral outcomes were analyzed using Bayesian mixed-effects models implemented in Bambi~\cite{capretto2022bambi}, a Bayesian model-building interface written in Python. All models included varying intercepts for participant and case. \condOne served as the reference condition, with \condTwo and \condThree represented as indicator variables; in analyses restricted to \condTwo and \condThree, \condTwo served as the reference. Self-reported AI understanding and credit-assessment knowledge were included as covariates where applicable; AI understanding was standardized, credit-assessment knowledge, a Likert-like self-report item with five levels, was entered as a centered numeric score ($-2$ to $+2$), assuming equal spacing between levels. We chose this linear coding because credit-assessment knowledge served as a covariate rather than as a predictor of interest, and because the two highest levels were each reported by only three participants ($19/17/11/3/3$ from lowest to highest). Coding the item as categorical, or as an ordinal effect, would add parameters that these sparse levels cannot inform, whereas linear coding requires a single slope, and initial confidence was centered around the scale midpoint.
We used weakly regularizing \(\mathrm{Normal}(0,1)\) priors for population-level effects, \(\mathrm{Normal}(0,1.5)\) priors for Bernoulli intercepts, and \(\mathrm{HalfNormal}(1)\) priors for varying-effect standard deviations. Models used four chains with $3000$ tuning iterations and $3000$ posterior draws per chain, with a target acceptance probability of $.95$. We report posterior means, $95\%$ HDIs, predicted probabilities, and differences in predicted probabilities with 95\% HDIs of relevant contrasts. Model convergence was checked using standard Markov Chain Monte Carlo (MCMC) diagnostics, including \(\hat{R}\), effective sample sizes, and divergent transitions. To assess whether our conclusions depended on the choice of priors, we refitted every model with narrower and wider priors, and we checked whether the fitted models reproduce the observed data using posterior predictive checks. Full model summaries, prior sensitivity analyses, and posterior predictive checks are reported in Appendix~\ref{app:bayesian-workflow}.

We modeled final trial-level correctness using a Bernoulli mixed-effects model with \emph{condition}, \emph{AI understanding}, and \emph{credit-assessment knowledge} as predictors. To test whether the effect of stability information depended on participants' prior AI understanding or credit-assessment knowledge, we included interactions between condition and both covariates. \Cref{hyp:accuracy} was then evaluated by comparing posterior final-accuracy estimates across \condOne, \condTwo, and \condThree, as well as the condition-specific effects of AI understanding and credit-assessment knowledge.
 
For \Cref{hyp:resistance}, we fitted two Bernoulli mixed-effects models to examine resistance to the deployed model (\Cref{subhyp:resistance_deployed}) and the Rashomon-set majority (\Cref{subhyp:resistance_majority}), respectively. Both models used final disagreement with the corresponding prediction as the outcome, distinguishing between \emph{continued non-adoption} and \emph{rejection} through participants' initial agreement. For \Cref{subhyp:resistance_deployed}, we included all three conditions (\condOne, \condTwo, \condThree), initial confidence, initial agreement with the deployed model, and interactions between initial agreement and both condition and confidence. For \Cref{subhyp:resistance_majority}, we restricted the analysis to \condTwo and \condThree, with \condTwo as the reference condition. This model used the same structure with initial agreement with the majority, interacting with condition and initial confidence, and additionally included supermajority status and its interaction with initial agreement. We then estimated predicted probabilities of continued non-adoption and rejection to examine the effects of interface condition and, for \Cref{subhyp:resistance_majority}, majority strength.
 
To test \Cref{hyp:responsiveness}, we used two model families. First, for \Cref{subhyp:confidence_steer}, we modeled positive steering, confidence reduction while correct, and negative steering as three separate Bernoulli mixed-effects models, each with condition, initial confidence, AI understanding, and credit-assessment knowledge as predictors. The positive- and negative-steering models were fitted on all trials and additionally included initial correctness; confidence reduction while correct was modeled on initially correct trials only, as it cannot occur after an incorrect initial decision.
Second, for~\cref{subhyp:switch}, we examined whether switching depended on participants' initial alignment with the deployed model and the Rashomon-set majority: participants could initially follow the deployed model only, follow the majority only, follow both, or oppose both. Switching was modeled on all \condTwo and \condThree trials as a Bernoulli outcome. Two indicators of whether the initial decision disagreed with the deployed model and with the Rashomon-set majority, together with their interaction, coded the four initial alignments, with following both as the reference. Because decisions were binary, a switch after an incorrect initial decision always corrected it and a switch after a correct one always made it wrong; we therefore included initial correctness and its interaction with initial confidence, allowing the effect of confidence to differ between these two directions. Supermajority status and stability condition were included as additional predictors. We compared switching when participants opposed both predictions with switching when the deployed model and the majority disagreed, and examined whether a supermajority increased switching.

For \Cref{hyp:workload-usability}, NASA-TLX workload was summarized as the unweighted mean of its six dimensions and compared using a one-way ANOVA after confirming normality and homogeneity of variance; significant effects were followed by Tukey HSD comparisons. SUS scores were compared across conditions using a Kruskal--Wallis test because normality was violated in \condOne.

\begin{figure*}[t]
    \centering

    \begin{subfigure}[t]{0.48\textwidth}
        \centering
        \includegraphics[width=\linewidth]{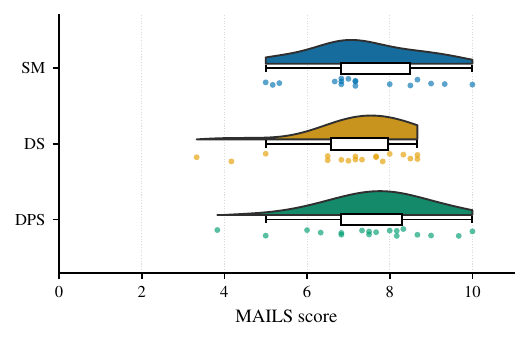}
        \Description{Raincloud plot of participant-level self-reported AI understanding scores for the SM, DS, and DPS conditions on a scale from $0$ to $10$. Each condition is represented by individual participant points, a horizontal boxplot, and a density distribution. Scores are concentrated toward the upper half of the scale in all three conditions, with broadly similar distributions and substantial overlap between conditions.}
        \caption{MAILS self-reported AI understanding.}
        \label{fig:mails}
    \end{subfigure}
    \hfill
        \begin{subfigure}[t]{0.48\textwidth}
        \centering
        \includegraphics[width=\linewidth]{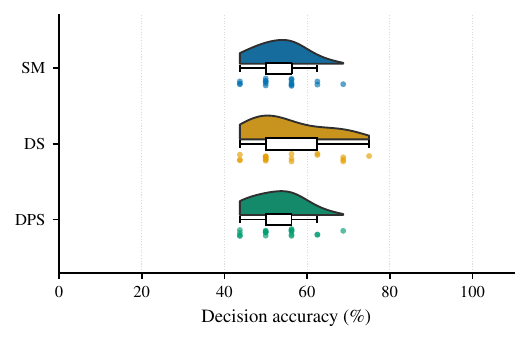}
        \Description{Raincloud plot of participant-level final decision accuracy for the SM, DS, and DPS conditions, expressed as percentages from $0$ to $100$. Each condition is represented by individual participant points, a horizontal boxplot, and a density distribution. Accuracy is centered around approximately one-half of the trials in all three conditions, and the distributions overlap strongly.}
        \caption{Final decision accuracy.}
        \label{fig:accuracy}
    \end{subfigure}
    \begin{subfigure}[t]{0.48\textwidth}
        \centering
        \includegraphics[width=\linewidth]{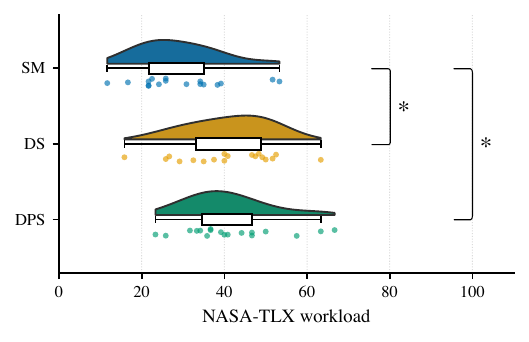}
        \Description{Raincloud plot of participant-level unweighted mean NASA-TLX workload scores for the SM, DS, and DPS conditions on a scale from $0$ to $100$. Each condition is represented by individual participant points, a horizontal boxplot, and a density distribution. Workload scores are visibly lower in SM, while both DS and DPS are shifted toward higher workload values and show broadly overlapping distributions. An asterisk next to the comparison bracket indicates a significant difference (p<0.05) between conditions.}
        \caption{Unweighted mean NASA-TLX workload.}
        \label{fig:nasa}
    \end{subfigure}
    \hfill
    \begin{subfigure}[t]{0.48\textwidth}
        \centering
        \includegraphics[width=\linewidth]{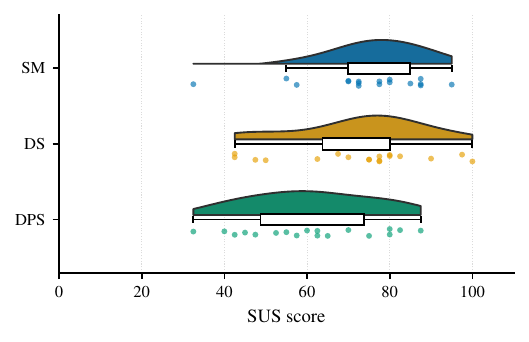}
        \Description{Raincloud plot of participant-level System Usability Scale scores for the SM, DS, and DPS conditions on a scale from $0$ to $100$. Each condition is represented by individual participant points, a horizontal boxplot, and a density distribution. SM scores are concentrated toward higher usability values, while DS and DPS extend further toward lower scores. The three distributions overlap substantially.}
        \caption{System Usability Scale (SUS).}
        \label{fig:sus}
    \end{subfigure}
    \Description{Four raincloud plots compare participant-level measures across the single-model (SM), decision-stability (DS), and decision-path-stability (DPS) conditions. Each plot combines individual participant observations, a boxplot summarizing the distribution, and a density curve. Panel (a) shows similar self-reported AI understanding across conditions. Panel (b) shows strongly overlapping final decision-accuracy distributions across all three conditions. Panel (c) shows lower perceived NASA-TLX workload in SM than in the two stability conditions, whose distributions are similar to one another. Panel (d) shows generally higher SUS usability scores in SM, although the distributions overlap.}
    \caption{Raincloud plots showing the distribution of participant-level measures across experimental conditions. Brackets indicate pairwise condition comparisons; $^{*}p < 0.05$.}
    \label{fig:overview}
\end{figure*}

\section{Results}
\label{sec:results}

We discuss our results obtained by conducting the aforementioned analysis in the remainder of this section. A full overview of the observations and posterior estimates can be found in Appendix~\ref{app:bayesian-workflow}. \Cref{tab:conditions} provides an overview of the study cases and the corresponding changes in participants’ accuracy and confidence across conditions. In addition, we show participant-specific measures in~\Cref{fig:overview}.

\subsection{Participant Characteristics}
Before analyzing the main study outcomes, we examined whether self-reported prior knowledge of credit assessment differed across the three experimental conditions. We used a Monte Carlo permutation test based on the Pearson chi-square statistic, with $50000$ permutations while preserving the observed condition sizes and overall category frequencies. The observed association was not significant (Pearson's $\chi^2 = 5.63$, $df = 8$, Monte Carlo $p = .74$), providing no evidence of a systematic association between experimental condition and prior credit-assessment knowledge.
To examine whether participants' self-reported AI understanding differed across experimental conditions, we compared their \emph{Understand AI} scores. We see that they were slightly lower in \condTwo compared to the other conditions: ($M = 7.02$, $SD = 1.46$) for \condTwo compared to ($M = 7.33$, $SD = 1.40$) and ($M = 7.49$, $SD = 1.51$) for \condOne and \condThree, respectively. The observed scores ranged from $5.00$ to $10.00$ in \condOne, from $3.33$ to $8.67$ in \condTwo, and from $3.83$ to $10.00$ in \condThree. Because the normality assumption was not satisfied in all conditions, we used a Kruskal--Wallis test. In particular, a Shapiro--Wilk test indicated a deviation from normality in the \condTwo condition ($p = .018$), whereas no significant deviations were observed in the other two conditions. The Kruskal--Wallis test showed no significant difference in self-reported AI understanding across the three experimental conditions, $H(2) = 0.70$, $p = .703$, which we show in~\Cref{fig:mails}. 

\subsection{RQ1: Decision Accuracy}

Participants' final decision accuracy, shown in~\Cref{fig:accuracy}, was similar across conditions: $53.7$\% in \condOne, $55.9$\% in \condTwo, and $53.1$\% in \condThree.
A Bayesian mixed-effects model showed no clear main effect of condition on final correctness. Relative to \condOne, the estimated effect was \(\beta=0.231\), $95$\% HDI \([-0.298, 0.765]\), for \condTwo and \(\beta=0.047\), 95\% HDI \([-0.485, 0.586]\), for \condThree.
We also found no clear main association between final correctness and AI understanding, \(\beta=0.072\), $95$\% HDI \([-0.246, 0.390]\), or credit-assessment knowledge, \(\beta=-0.066\), $95$\% HDI \([-0.317, 0.182]\).
The interaction between AI understanding and \condTwo was negative, \(\beta=-0.396\), $95$\% HDI \([-0.845, 0.043]\), but its HDI included zero; the corresponding interaction for \condThree was close to zero, \(\beta=-0.024\), $95$\% HDI \([-0.451, 0.431]\). The interactions between credit-assessment knowledge and condition were uncertain for both \condTwo, \(\beta=0.179\), $95$\% HDI \([-0.205, 0.556]\), and \condThree, \(\beta=0.125\), $95$\% HDI \([-0.251, 0.510]\).
Accuracy depended far more on the case than on the participant: the standard deviation of the case intercepts was $2.01$, against $0.12$ for the participant intercepts.

Overall, we found no clear evidence that additional stability information increased final decision accuracy, nor that its effect on accuracy systematically depended on participants' AI understanding or prior credit-assessment knowledge. \Cref{hyp:accuracy} is therefore not supported.

\begin{table}
  \caption{Population-level predicted probabilities (\%) of resistance to the deployed model and to the Rashomon-set majority, with $95$\% HDIs. With varying intercepts set to zero and at the scale midpoint of initial confidence.}
  \Description{Table showing the predicted probabilities of continued non-adoption and rejection of the deployed model and the Rashomon-set majority, with 95\% highest-density intervals. For the deployed model, continued non-adoption increases from 53.3\% in SM to 64.7\% in DS and 75.9\% in DPS, while rejection increases from 2.7\% to 3.8\% and 9.0\%, respectively. For the Rashomon-set majority, continued non-adoption is similar across DS and DPS, decreasing from approximately 78\% under a simple majority to 70\% under a supermajority. Rejection is also lower under supermajorities, decreasing from 13.3\% to 2.5\% in DS and from 9.7\% to 1.8\% in DPS.}
  \label{tab:results-h2-predictions}
\centering
  \setlength{\tabcolsep}{10.8pt}
  \begin{tabular}{@{}llrr@{}}
    \toprule
    Condition &
    \begin{tabular}[b]{@{}l@{}}Super-\\majority\end{tabular} &
    \begin{tabular}[b]{@{}r@{}}Continued\\non-adoption\end{tabular} &
    Rejection \\
    \midrule
    \multicolumn{4}{@{}l}{\emph{Deployed model}} \\
    \condOne   & --  & 53.3 [34.4, 72.2] & 2.7 [0.7, 5.5]   \\
    \condTwo   & --  & 64.7 [46.6, 81.3] & 3.8 [0.7, 7.7]   \\
    \condThree & --  & 75.9 [60.7, 88.7] & 9.0 [3.0, 16.7]  \\
    \midrule
    \multicolumn{4}{@{}l}{\emph{Rashomon-set majority}} \\
    \condTwo   & No  & 78.3 [60.5, 93.7] & 13.3 [2.5, 27.6] \\
               & Yes & 69.8 [48.5, 89.3] & 2.5 [0.2, 6.3]   \\
    \addlinespace
    \condThree & No  & 78.4 [60.5, 93.7] & 9.7 [1.5, 21.0]  \\
               & Yes & 69.9 [48.4, 90.1] & 1.8 [0.1, 4.4]   \\
    \bottomrule
  \end{tabular}
\end{table}

\subsection{RQ2: Resistance to AI Advice}

We examined the resistance to the deployed model (all conditions) and the Rashomon-set majority (\condTwo and \condThree). Final disagreement with either source measures \emph{continued non-adoption} following initial disagreement and \emph{rejection} following initial agreement. \Cref{tab:results-h2-predictions} summarizes the predicted probabilities.

\subsubsection{H2.1: Resistance to the Deployed Model}

Observed continued non-adoption increased across \condOne, \condTwo, and \condThree ($66.4$\%, $74.2$\%, and $81.1$\% of the eligible trials, respectively; \cref{tab:h2-deployed-observations}), as did predicted probabilities ($53.3$\%, $64.7$\%, and $75.9$\%). Relative to \condOne, the increase was clear in \condThree (\(\beta=1.056\), $95$\% HDI \([0.319, 1.783]\)) but uncertain in \condTwo (\(\beta=0.496\), $95$\% HDI \([-0.251, 1.212]\)).
Rejection similarly increased across conditions (observed: $0.6$\%, $3.8$\%, $9.0$\%; predicted: $2.7$\%, $3.8$\%, $9.0$\%), although its rarity made condition differences more prior-sensitive (Appendix~\ref{app:bw-h2}).
Higher initial confidence increased continued non-adoption (\(\beta=0.733\), $95$\% HDI \([0.411, 1.066]\)), while its interaction with initial agreement (\(\beta=-1.258\), $95$\% HDI \([-1.792, -0.734]\)) reversed this effect for rejection.
Thus, \cref{subhyp:resistance_deployed} is largely supported: resistance increased with additional stability information, most clearly for continued non-adoption in \condThree, while the remaining increases were more uncertain.

\subsubsection{H2.2: Resistance to the Rashomon-Set Majority}

Observed continued non-adoption was seen in $79.0$\% of eligible trials in \condTwo and $77.9$\% in \condThree, with rejection rates of $4.0$\% and $5.4$\%, respectively (\cref{tab:h2-majority-observations}). The condition difference was uncertain (\(\beta=0.004\), $95$\% HDI \([-0.767, 0.803]\)).
Under a supermajority, observed rejection decreased from $8.3$\% to $1.9$\%. The negative interaction between initial agreement and supermajority status (\(\beta=-1.406\), $95$\% HDI \([-2.555, -0.160]\)) indicated a stronger reduction in rejection than in continued non-adoption. The latter also decreased ($84.5$\% to $70.9$\%), but its effect was uncertain (\(\beta=-0.471\), $95$\% HDI \([-1.634, 0.688]\)). The supermajority effect on rejection excluded zero under the chosen and narrower priors, but not wider priors (Appendix~\ref{app:bw-h2}). Higher initial confidence increased continued non-adoption (\(\beta=0.562\), $95$\% HDI \([0.190, 0.948]\)).
Thus, \cref{subhyp:resistance_majority} is partially supported: contrary to expectations, decision-path information had no clear effect on resistance, while supermajorities reduced rejection, with an uncertain reduction in continued non-adoption.
Resistance varied across cases and participants. For the deployed model, case and participant intercept SDs were $1.13$ ($95$\% HDI \([0.67, 1.78]\)) and $0.63$ (\([0.16, 1.04]\)), respectively; for the majority, they were $1.29$ (\([0.75, 2.02]\)) and $0.91$ (\([0.49, 1.38]\)).

\subsection{RQ3: Steering and Switching Behavior}
\label{sec:results-h3}

\subsubsection{H3.1: Confidence Steering}
We separately modeled positive steering, confidence reduction while correct, and negative steering (\cref{tab:h31-observations}).
Positive steering occurred in $21.7$\%, $22.6$\%, and $26.7$\% of trials in \condOne, \condTwo, and \condThree, respectively, with predicted probabilities after an incorrect initial decision of $21.6$\%, $22.5$\%, and $24.6$\%. Both condition effects were small and uncertain (\condTwo: \(\beta=0.049\), $95$\% HDI \([-0.597, 0.731]\); \condThree: \(\beta=0.171\), $95$\% HDI \([-0.500, 0.841]\)). Positive steering was more likely among participants with higher AI understanding (\(\beta=0.459\), $95$\% HDI \([0.143, 0.756]\)) and less likely with higher initial confidence (\(\beta=-0.259\), $95$\% HDI \([-0.480, -0.029]\)).
Confidence reduction occurred in $6.5$\%, $17.3$\%, and $23.4$\% of initially correct trials in \condOne, \condTwo, and \condThree, respectively, with predicted probabilities of $2.1$\%, $5.0$\%, and $7.9$\%. Both condition effects were positive (\condTwo: \(\beta=0.949\), $95$\% HDI \([0.177, 1.701]\); \condThree: \(\beta=1.447\), $95$\% HDI \([0.681, 2.203]\)). The \condThree effect was robust to prior specification, while the \condTwo effect retained its direction but its HDI included zero under narrower priors (Appendix~\ref{app:bw-h31}). Confidence reduction was more likely with higher initial confidence (\(\beta=1.061\), $95$\% HDI \([0.677, 1.457]\)) and less likely among participants with greater credit-assessment knowledge (\(\beta=-0.335\), $95$\% HDI \([-0.644, -0.015]\)).
Negative steering occurred in $16.5$\%, $14.9$\%, and $21.2$\% of trials in \condOne, \condTwo, and \condThree, respectively. Both condition effects were uncertain (\condTwo: \(\beta=-0.132\), $95$\% HDI \([-0.922, 0.638]\); \condThree: \(\beta=0.177\), $95$\% HDI \([-0.574, 0.964]\)). Higher initial confidence reduced negative steering (\(\beta=-1.132\), $95$\% HDI \([-1.447, -0.829]\)).
Thus, \cref{subhyp:confidence_steer} is partially supported: stability information increased confidence reduction while remaining correct, but did not clearly affect positive or negative steering.

\subsubsection{H3.2: Decision Switching Toward Multi-Model Consensus}
Across \condTwo and \condThree, participants switched in $13.5$\% of all trials. Switching occurred in $1.3$\% of trials initially aligned with both predictions ($2$ of $151$ trials), $8.9$\% of the trials where they were initially aligned only with the Rashomon-set majority, $10.9$\% of those aligned only with the deployed model, and $34.3$\% of those opposing both (\cref{tab:h32-observations}).
Initial disagreement with the deployed model (\(\beta=1.172\), $95$\% HDI \([0.251, 2.069]\)) and the majority (\(\beta=1.538\), $95$\% HDI \([0.630, 2.452]\)) increased switching, with an uncertain positive interaction (\(\beta=0.931\), $95$\% HDI \([-0.105, 2.042]\)). Opposing both increased the log-odds of switching relative to following both (\(\beta=3.64\), $95$\% HDI \([2.63, 4.69]\)).
Predicted switching probabilities were $41.9$\% for trials initially opposing both predictions, $8.9$\% for those following only the deployed model, and $6.4$\% for those following only the majority (\cref{tab:results-h32-predictions}). Opposing both increased predicted switching by $33.1$ percentage points ($95$\% HDI \([17.6, 48.5]\)) relative to following only the deployed model and $35.5$ percentage points ($95$\% HDI \([19.1, 51.4]\)) relative to following only the majority. When predictions disagreed, switching toward the majority was not clearly more likely than toward the deployed model (difference: $2.4$ percentage points, $95$\% HDI \([-3.6, 9.2]\)). Predicted switching probabilities were nearly identical for initially correct and incorrect trials.
Neither supermajority status (\(\beta=0.368\), $95$\% HDI \([-0.275, 1.035]\)) nor condition (\(\beta=0.022\), $95$\% HDI \([-0.940, 1.019]\)) clearly affected switching. Higher initial confidence reduced switching in both initially incorrect (\(\beta=-0.530\), $95$\% HDI \([-1.041, -0.018]\)) and initially correct trials (\(\beta=-1.242\), $95$\% HDI \([-1.782, -0.741]\)), more strongly in the latter.
Thus, \cref{subhyp:switch} is partially supported: participants were more likely to switch when both predictions supported the alternative outcome than when they disagreed, but a supermajority did not clearly increase switching.

\begin{table}
  \caption{Predicted probabilities (\%) of decision switching in \condTwo and \condThree by initial alignment, with $95$\% HDIs.}
  
    \Description{Table showing predicted probabilities of decision switching in the DS and DPS conditions, grouped by participants' initial alignment with the deployed model (SM) and Rashomon-set majority (RS), with 95\% highest-density intervals. Switching probabilities are lowest when participants initially follow both predictions (2.2\%) and increase when they follow only the majority (6.4\%) or only the deployed model (8.9\%). Switching is substantially more likely when participants initially oppose both predictions (41.9\%). Predicted probabilities are nearly identical for initially incorrect decisions, where switching corrects the decision, and initially correct decisions, where switching makes it wrong.}
  \label{tab:results-h32-predictions}

\begin{minipage}{\columnwidth}
  \centering
  \setlength{\tabcolsep}{5.8pt}
  \begin{tabular}{@{}llrr@{}}
    \toprule
    \begin{tabular}[b]{@{}l@{}}Initial\\alignment\end{tabular}\footnote{Initial decision relative to the deployed model (SM) and the Rashomon-set majority (RS).} &
    \begin{tabular}[b]{@{}l@{}}Switch\\toward\end{tabular} &
    \begin{tabular}[b]{@{}r@{}}Right\\direction\end{tabular}\footnote{Initially incorrect decisions, so a switch corrects the decision. Population-level predicted probability (varying intercepts set to zero) at the scale midpoint of initial confidence, averaged over condition and supermajority.} &
    \begin{tabular}[b]{@{}r@{}}Wrong\\direction\end{tabular}\footnote{Initially correct decisions, so a switch makes the decision wrong.} \\
    \midrule
    Follows both    & --        & 2.2 [0.4, 4.4]    & 2.2 [0.5, 4.4]    \\
    Follows RS only & SM        & 6.4 [1.9, 11.9]   & 6.4 [1.9, 11.7]   \\
    Follows SM only & RS        & 8.9 [3.1, 15.6]   & 8.8 [3.1, 15.3]   \\
    Opposes both    & SM \& RS  & 41.9 [24.5, 60.7] & 41.6 [24.5, 59.3] \\
    \bottomrule
  \end{tabular}
\end{minipage}
\end{table}

\subsection{RQ4: Perceived Workload and Usability}
We show perceived workload and usability in~\Cref{fig:nasa,fig:sus}.
Perceived workload was summarized as the unweighted mean of the six NASA-TLX dimensions. Diagnostic tests did not indicate substantial violations of the assumptions for a one-way ANOVA: Shapiro--Wilk tests showed no significant deviations from normality within any of the three conditions, and Levene's test did not indicate heterogeneity of variance ($p = .979$).
Perceived workload differed significantly across interface conditions, $F(2,50) = 5.51$, $p = .007$. Tukey HSD comparisons showed that participants in the \condOne condition reported lower workload ($M = 29.90$, $SD = 11.39$) than participants in both the \condTwo condition ($M = 40.69$, $SD = 11.76$, $p = .023$) and the \condThree condition ($M = 41.81$, $SD = 11.82$, $p = .011$). The two stability conditions did not differ significantly from one another ($p = .956$). Thus, adding decision-stability information alone accounted for nearly the entire observed increase in perceived workload, with little additional increase when decision-path-stability information was included.

Perceived usability was assessed using the standard SUS score. Because the distribution of SUS scores showed evidence of non-normality in \condOne (Shapiro--Wilk $W = 0.89$, $p = .048$), we compared SUS scores across conditions using a Kruskal--Wallis test. The test did not show a statistically significant difference in perceived usability across the three interface conditions, $H(2) = 5.97$, $p = .051$. ~\Cref{hyp:workload-usability} is therefore partially supported: both stability interfaces increased perceived workload relative to \condOne, but workload did not increase significantly from \condTwo to \condThree, and we found no statistically significant difference in perceived usability across conditions.

\section{Discussion}
Communicating model multiplicity primarily changed \emph{how} participants responded to AI advice, without clear evidence of changed accuracy. We discuss these findings, design implications, and limitations below.

\subsection{Key Findings}
\textbf{Communicating model multiplicity changes reliance without necessarily improving decision accuracy.} Although accuracy was descriptively highest in \condTwo (55.9\%), compared with \condOne (53.7\%) and \condThree (53.1\%), our Bayesian analysis provided no clear evidence that either stability interface changed accuracy. This result reinforces the distinction that decision stability communicates sensitivity to model selection rather than correctness, as discussed in~\Cref{subsec:communication}. This is relevant to the findings of \citet{lu2021Human}, who showed that agreement between people's own judgments and AI predictions can influence reliance when model accuracy information is unavailable. In our study, agreement among similarly performing models likewise influenced reliance, but did not establish which prediction was correct. Our balanced study cases ensured that both the deployed model and Rashomon-set majority were correct in half the cases, requiring participants to evaluate the additional information alongside their own judgments rather than simply following either prediction. This aligns with prior findings that additional AI information does not necessarily improve human--AI team performance~\cite{bansal2021Does,bucinca2021Trust}. Our findings suggest that making model-selection sensitivity visible can influence reliance behavior without necessarily helping users identify the correct decision.

\textbf{Participants responded to agreement across similarly performing models rather than simply following the deployed prediction or Rashomon-set majority.} Stability information increased resistance to the deployed model, particularly in \condThree, without straightforward majority substitution: participants maintained disagreement with the majority in $78.5$\% of eligible trials. Switching was substantially more frequent when participants initially opposed both predictions than when they agreed with either one. When predictions disagreed, switching toward the majority was not clearly more likely than toward the deployed model. This complements findings on consensus among multiple AI advisors~\cite{tsuchiya2026more}, extending them to a scalable visualization that contextualizes the deployed prediction within a Rashomon set. However, predicted switching probabilities were nearly identical for initially correct and incorrect trials. Thus, communicating model-selection sensitivity shaped reliance without clearly improving decision accuracy or establishing more appropriate reliance.

\textbf{Initial judgments and confidence shaped responses to AI advice.} Across both the deployed model and Rashomon-set majority, continued non-adoption was considerably more common than rejection. Participants were more likely to maintain an initial disagreement than to move away from a prediction that already aligned with their judgment. Higher initial confidence further reinforced this pattern, making participants less likely to abandon their initial decisions. These findings complement prior work on the importance of human self-confidence in reliance on AI advice~\cite{he2023Knowing,ma2024are} and highlight why final agreement alone provides an incomplete picture of reliance. We also found no clear evidence that participants reporting greater AI understanding or credit-assessment knowledge achieved higher final accuracy, although higher self-reported AI understanding was associated with more positive steering. These observations suggest that users' prior familiarity with AI may shape how they revise their judgments and confidence, without necessarily improving the correctness of their final decisions. Since our measures captured self-reported familiarity rather than demonstrated expertise, further research is needed to establish how domain experts and novices interpret and benefit from model-multiplicity information.

\textbf{Richer stability information affected participants' confidence and introduced additional workload without clear accuracy benefits.} Although neither stability interface clearly increased positive or negative steering, both increased the frequency with which participants reduced their confidence while remaining correct, particularly in \condThree. This suggests that exposing alternative predictions and decision paths may encourage users to reconsider the certainty of their judgments. However, reducing confidence in a correct decision does not necessarily represent better calibration: it may reflect useful caution or unnecessary uncertainty. Both stability interfaces also increased perceived workload relative to \condOne, without a clear difference in workload between \condTwo and \condThree or in usability across conditions. \condThree produced the strongest evidence of increased resistance to the deployed model, but this did not translate into greater accuracy or positive steering. These findings raise an important question about the appropriate granularity of model-multiplicity information. Exposing differences in decision paths may encourage users to reconsider AI recommendations, but additional detail should not be assumed to provide greater decision-making benefits. Future work should examine when prediction-level stability is sufficient and when more detailed decision-path information provides meaningful additional support.

Together, these findings suggest that model multiplicity changed \emph{how} participants responded to AI advice, but do not establish \emph{why}. Participants may have treated disagreement as a reason to reconsider their judgments or used consensus as a cue for whether to revise them. Lower confidence on some correct judgments, together with higher workload and longer completion times in the richer conditions, may indicate greater caution or conflict monitoring, but could also reflect the effort required to interpret the additional information. Importantly, responsiveness to model consensus should not be equated with appropriate reliance: participants may respond systematically to agreement among models even when that agreement does not indicate which prediction is correct.

\subsection{Implications for Designing Interfaces Conveying Model Multiplicity}
\label{sec:implications}
Our findings suggest that decision stability should be considered in AI decision-support design when multiple similarly performing models exist, as presenting only the deployed prediction obscures its sensitivity to model selection. Although communicating stability did not clearly improve decision accuracy in our study, it shaped participants' reliance on AI. We therefore encourage designers to consider when and how to communicate stability, balancing its informational value against cognitive demands.

\textbf{Distinguish decision stability from prediction correctness.} Participants responded to agreement across similarly performing models, but this did not necessarily lead to more accurate decisions. Interfaces should therefore clearly distinguish model-selection sensitivity from predictive confidence or correctness, avoiding the implication that a prediction supported by more models is necessarily more reliable. Since users may interpret the Rashomon-set majority as an alternative collective recommendation, future designs should explicitly communicate the intended meaning of stability information and evaluate whether users understand this distinction.

\textbf{Design scalable representations that balance information granularity with cognitive demands.} Rashomon sets can contain hundreds or thousands of similarly performing models, making it impractical to present each model individually. Our interfaces demonstrate how prediction agreement and decision-path variation can be summarized independently of the number of models displayed. However, both stability interfaces increased perceived workload, while additional decision-path information did not clearly improve accuracy. Designers should therefore consider not only how to communicate model multiplicity at scale, but also how much information users need to make informed decisions. The challenge is to preserve meaningful distinctions between stable and contested predictions while limiting the cognitive demands associated with interpreting this information.

\textbf{Account for users' initial judgments and confidence.} Participants' initial decisions and confidence strongly shaped their response to the AI, while stability information also reduced confidence among participants who remained correct. Rather than requiring users to revise their initial decisions, interfaces could present stability information before their initial assessments. This could support appropriate reliance and confidence calibration from the outset, rather than requiring users to revise judgments made with incomplete information. 

Together, these implications suggest that communicating model multiplicity should prioritize clarity, scalability, appropriate information granularity, and support for informed judgment. The goal is not to expose as much information as possible, but to make the sensitivity of AI recommendations to model selection visible and understandable without unnecessarily increasing uncertainty or cognitive demands.

\subsection{Limitations and Future Work}
\label{sec:limitations-future-work}
Our study used a simulated credit-risk assessment task with participants who were mostly highly educated and had limited domain expertise. The sample was also gender-imbalanced, potentially limiting its representativeness across demographics. While this controlled setting enabled systematic comparisons across interface conditions, decision-making behavior may differ among professionals or in consequential settings. Furthermore, AI understanding and credit-assessment knowledge were self-reported rather than objectively assessed. We administered only the Understand AI subscale of MAILS to limit priming from other facets, although reflecting on AI's opportunities and limitations may itself have sensitized participants to these aspects. Future work should examine how different user groups interpret and benefit from model-multiplicity information in realistic decision-making across multiple domains.

Our factorial design systematically covered 16 configurations of ground truth, deployed-model predictions, Rashomon-set majority predictions, and majority strength. However, each configuration was represented by a single applicant, meaning that case-specific characteristics may have influenced the observed responses. Future studies could include multiple applicants per configuration and larger participant samples to examine the generalizability of our findings and refine estimates where uncertainty remains. Our Bayesian workflow, including prior-sensitivity analyses and posterior predictive checks (Appendix~\ref{app:bayesian-workflow}), provides a basis for evaluating the robustness of the current findings.

Although our interfaces retained the deployed model as the focal recommendation, we did not directly assess how participants interpreted its relationship to the Rashomon-set majority. Future research could complement behavioral measures with comprehension assessments or qualitative feedback to better understand how users interpret decision stability. Our evaluation focused on binary decisions from a single Rashomon set of sparse decision trees, with the deployed model selected without additional deployment-specific criteria. While TreeFARMS~\cite{xin2022Exploring} enumerates the complete Rashomon set within the specified constraints, other model classes and domains may exhibit different patterns of multiplicity. For more complex models, such as deep neural networks, methods may instead construct an empirical \emph{slice} of the Rashomon set~\cite{hsu2024dropoutbased,eerlings2026,feng2026parameterefficient}. Future work should investigate whether our findings on responsiveness to model agreement generalize across different model families, deployment criteria, and incomplete Rashomon sets.

Finally, future work should explore compact representations of model multiplicity to address the increased perceived workload. Established visualization techniques, such as sparklines~\cite{tufte2006beautiful} and small multiples~\cite{tufte1990envisioning}, could inform microvisualizations that communicate stability alongside the deployed prediction. Progressive disclosure could additionally support exploration of decision-path variation when needed, balancing scalability with cognitive demands.

\section{Conclusion}
AI decision-support systems usually present only a single selected model, obscuring sensitivity to model selection. When multiple models are considered, their outputs are often aggregated or presented as individual alternative advisors: ways that do not scale to Rashomon sets, or fail to leverage their full potential. To address this, we designed and evaluated a decision-support interface in a simulated credit-risk assessment task where we compared a single-model baseline, a decision-stability condition that adds an overview of predictions from multiplicitous models, and a decision-path-stability condition that additionally includes these models' top split conditions. We found no clear evidence that providing this information changed the accuracy of participants' final decisions~(\Cref{rq1}), but it substantially changed \emph{how} they relied on AI advice.

Stability information increased resistance to the deployed model, particularly in \condThree, without straightforward majority substitution: participants maintained disagreement with the majority in most eligible trials and rarely rejected initially accepted supermajorities~(\cref{rq2}). Stability information increased confidence reduction in trials where participants remained correct, without clearly affecting positive or negative steering. Switching was most frequent when both predictions supported the alternative outcome, although the effect of supermajority status remained uncertain. Predicted switching probabilities were similar for initially correct and incorrect trials~(\cref{rq3}). These behavioral changes accompanied increased perceived workload without clear differences in usability~(\cref{rq4}), highlighting a trade-off between communicating model-selection sensitivity and cognitive demands.

Overall, the value of communicating decision stability lies in helping users assess how much weight to give a particular AI recommendation. Rather than presenting a single selected model as the only source of truth, model-multiplicity information can provide users with context to distinguish recommendations that depend strongly on model selection from those that persist across plausible alternatives. Decision stability and decision-path-stability, therefore, leverage the information in a Rashomon set to provide a scalable way to reveal when an AI-supported decision depends on model selection, without implying that stability means correctness. We believe it is important to communicate a prediction's decision stability in decision-support interfaces because sometimes the decision could really have gone either way.

\begin{acks}
This work was funded by the Flemish Government under the ``Vlaams Artificiële Intelligentie Onderzoeksprogramma (VAIOP) – tweede cyclus (R-10106)'', and by the Special Research Fund (BOF) of Hasselt University, BOF25DOC45 and BOF23OWB31. We thank Dries Cardinaels for his assistance in designing the visualizations. Furthermore, we would like to thank all participants who took part in our user study for their time, effort, and valuable feedback.
\end{acks}

\section*{Ethics and Privacy Statement}
This study was approved by the
\makeatletter
\if@ACM@anonymous
\emph{[anonymized ethical committee of our institution]}%
\else
Social and Societal Ethics Committee (SMEC) of Hasselt University%
\fi
\makeatother, and all participants were at least 18 years old and provided informed consent. The study was conducted online using a simulated credit-risk assessment task, with no decisions affecting real applicants. Data were collected anonymously; raffle information was stored independently of the study results. We used the publicly available South German Credit dataset to construct the simulated cases. Our findings highlight that communicating decision stability can change users’ reliance on AI without clear evidence of improved decision accuracy, and that stable recommendations may be perceived as more trustworthy even though stability reflects robustness to model selection rather than correctness. Exposing model multiplicity can support ethical AI-assisted decision-making by making model-selection uncertainty more transparent and helping users assess the robustness of AI recommendations. However, we emphasize that decision stability should not be interpreted as evidence of fairness, accuracy, or appropriateness for consequential decisions such as lending.

\bibliographystyle{ACM-Reference-Format}
\bibliography{references}

\clearpage
\onecolumn
\appendix

\section{Overview of Study Cases}
\begin{table*}[htbp]

    \caption{An overview of the $16$ cases considered in the user study. Cases were carefully picked to satisfy each combination of true label $y$, deployed model prediction $f_d(x)$, Rashomon set majority prediction $y_{\mathrm{maj}}(x)$ and whether there is a supermajority $\text{SupMaj}(x)$. LR and HR stand for low risk and high risk, respectively. We show participant confidences and accuracies of their initial answer and revised answer after receiving decision support for each of the three conditions \condOne, \condTwo and \condThree.}
    
\Description{Table summarizing the 16 credit-risk assessment cases selected to cover every combination of ground-truth risk category, deployed model prediction, Rashomon-set majority prediction, and supermajority status. For each case, the table reports the mean participant confidence and percentage of correct decisions before and after receiving AI support in the single-model (SM), decision-stability (DS), and decision-path-stability (DPS) conditions. Arrows indicate changes from initial to final assessments. Confidence and accuracy vary considerably across cases and conditions, with some cases showing improvements and others showing decreases after AI support.}

    \begin{minipage}{\linewidth}
    \centering

    \begin{tabular}{rlllrcccccc}
        \toprule
        Case ID & $y$ & $f_d(x)$ & $y_{\mathrm{maj}}(x)$ & $\text{SupMaj}(x)$ & $\Delta \text{Conf}_{SM}$ & $\Delta \text{Conf}_{DS}$ & $\Delta \text{Conf}_{DPS}$ & $\Delta \text{Acc}_{SM} (\%)$ & $\Delta \text{Acc}_{DS} (\%)$ & $\Delta \text{Acc}_{DPS} (\%)$ \\
        \midrule
        513 & LR & LR & LR & False & $3.5 \to 3.4$ & $3.7 \to 3.3$ & $3.6 \to 3.3$ & $23.5 \to 35.3$ & $5.6 \to 27.8$ & $0.0 \to 22.2$ \\
        737 & LR & LR & LR & True & $3.9 \to 4.2$ & $3.8 \to 4.4$ & $4.0 \to 4.6$ & $88.2 \to 100.0$ & $94.4 \to 100.0$ & $100.0 \to 100.0$ \\
        595 & LR & LR & HR & False & $3.6 \to 3.6$ & $3.2 \to 3.1$ & $3.1 \to 3.2$ & $52.9 \to 58.8$ & $55.6 \to 61.1$ & $33.3 \to 38.9$ \\
        734 & LR & LR & HR & True & $3.5 \to 3.8$ & $3.3 \to 3.2$ & $3.2 \to 3.3$ & $82.4 \to 94.1$ & $83.3 \to 72.2$ & $72.2 \to 55.6$ \\
        635 & LR & HR & LR & False & $3.3 \to 3.5$ & $3.2 \to 3.3$ & $3.2 \to 3.3$ & $82.4 \to 58.8$ & $72.2 \to 72.2$ & $83.3 \to 88.9$ \\
        256 & LR & HR & LR & True & $3.5 \to 3.5$ & $3.5 \to 3.4$ & $3.1 \to 3.3$ & $52.9 \to 29.4$ & $55.6 \to 55.6$ & $61.1 \to 55.6$ \\
        211 & LR & HR & HR & False & $3.5 \to 3.8$ & $3.6 \to 3.7$ & $3.2 \to 3.6$ & $29.4 \to 5.9$ & $22.2 \to 11.1$ & $38.9 \to 16.7$ \\
        218 & LR & HR & HR & True & $3.9 \to 4.1$ & $3.4 \to 3.9$ & $3.3 \to 3.9$ & $0.0 \to 5.9$ & $22.2 \to 5.6$ & $11.1 \to 5.6$ \\
        867 & HR & LR & LR & False & $4.1 \to 3.8$ & $4.1 \to 3.4$ & $3.9 \to 3.6$ & $100.0 \to 94.1$ & $100.0 \to 83.3$ & $88.9 \to 83.3$ \\
        521 & HR & LR & LR & True & $3.0 \to 3.1$ & $3.6 \to 3.5$ & $3.6 \to 3.3$ & $64.7 \to 35.3$ & $83.3 \to 44.4$ & $66.7 \to 50.0$ \\
        643 & HR & LR & HR & False & $3.5 \to 3.5$ & $3.4 \to 3.4$ & $3.6 \to 3.3$ & $17.6 \to 5.9$ & $16.7 \to 16.7$ & $22.2 \to 22.2$ \\
        604 & HR & LR & HR & True & $3.4 \to 3.4$ & $3.3 \to 3.3$ & $3.2 \to 3.1$ & $17.6 \to 5.9$ & $33.3 \to 38.9$ & $22.2 \to 38.9$ \\
        883 & HR & HR & LR & False & $4.0 \to 4.2$ & $4.0 \to 3.9$ & $3.6 \to 3.3$ & $94.1 \to 100.0$ & $100.0 \to 100.0$ & $88.9 \to 94.4$ \\
        859 & HR & HR & LR & True & $3.5 \to 3.4$ & $3.6 \to 3.4$ & $3.1 \to 3.5$ & $47.1 \to 64.7$ & $33.3 \to 38.9$ & $16.7 \to 5.6$ \\
        830 & HR & HR & HR & False & $3.9 \to 4.4$ & $3.9 \to 3.9$ & $3.8 \to 3.8$ & $100.0 \to 100.0$ & $100.0 \to 100.0$ & $94.4 \to 94.4$ \\
        811 & HR & HR & HR & True & $3.1 \to 3.1$ & $3.3 \to 3.4$ & $3.1 \to 3.3$ & $47.1 \to 64.7$ & $22.2 \to 66.7$ & $55.6 \to 77.8$ \\
        \bottomrule
    \end{tabular}
    \end{minipage}
    \label{tab:conditions}
\end{table*}

\section{Participant Attrition}
\label{app:participant_attrition}
Participation was voluntary, and participants could discontinue the study at any time, either by using the dedicated withdrawal button or by closing their browser tab. As the study was conducted entirely online without researcher supervision and we did not ask participants to provide a reason for withdrawing, we could not determine why individual participants discontinued. Participants were adaptively assigned to the condition with the fewest completions at that time, as described  in~\Cref{sec:study-design} and formalized in~\Cref{alg:condition_assignment}.

\begin{figure*}
    \includegraphics[width=0.65\linewidth]{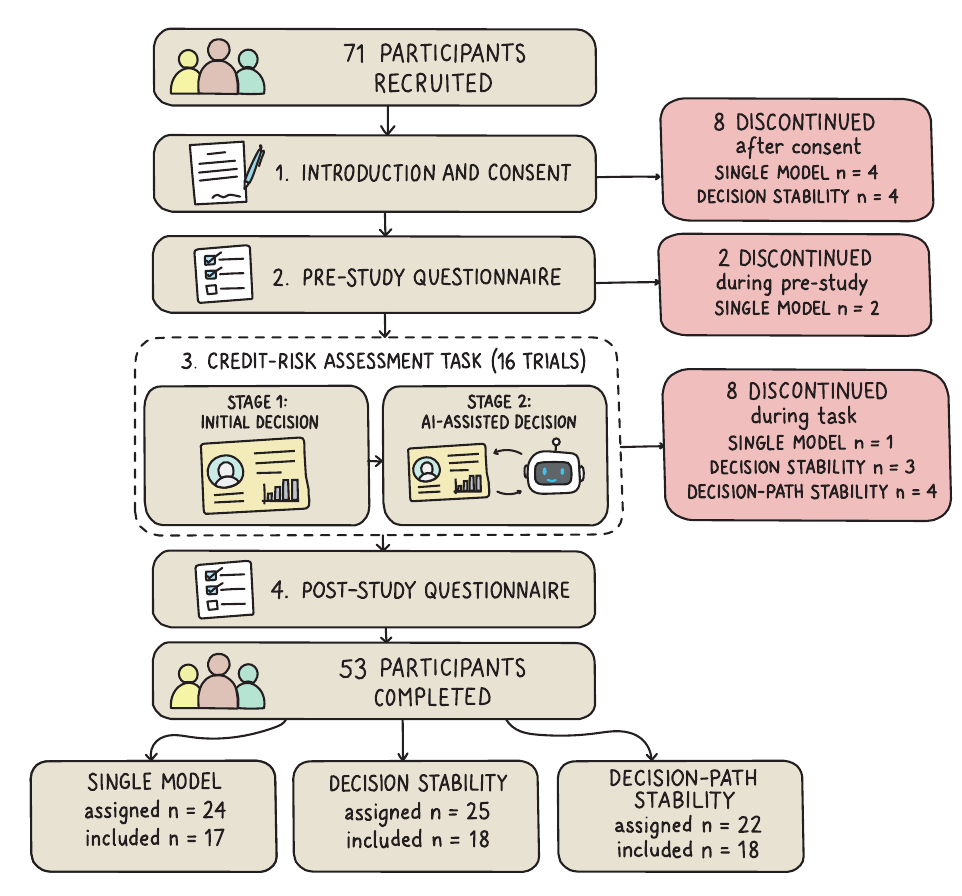}
    \Description{Participant flow and attrition across the study stages. The diagram shows when participants discontinued and the number assigned to and included from each of the three experimental conditions.}
    \caption{Flow diagram showing the progression of \nRecruited recruited participants through consent, the pre-study questionnaire, 16 credit-risk assessment trials, and the post-study questionnaire.}
    \label{fig:participant_attrition}
\end{figure*}

\Cref{fig:participant_attrition} shows a summary of participant attrition throughout the study. Of the \nRecruited recruited participants, eight discontinued after providing consent but before proceeding to the pre-study questionnaire. Two additional participants discontinued during the pre-study questionnaire, and eight discontinued during the main credit-risk assessment task. No participants discontinued during the post-study questionnaire. The final sample consisted of \nParticipants participants who completed the study and were subsequently included in the analysis.

\begin{algorithm}[ht]
\caption{Adaptive Participant Condition Assignment}
\label{alg:condition_assignment}
\begin{algorithmic}[1]
\REQUIRE Conditions $\mathcal{C} = \{\mathrm{SM}, \mathrm{DS}, \mathrm{DPS}\}$
\REQUIRE Registered participants $\mathcal{P}$
\STATE $t \gets \text{current UTC time}$
\FORALL{$c \in \mathcal{C}$}
    \STATE $n_c \gets 0$
    \FORALL{$p \in \mathcal{P}$}
        \IF{$p.\mathrm{condition} = c$ \AND
            $p.\mathrm{status} \neq \mathrm{withdrawn}$ \AND
            $(p.\mathrm{status} = \mathrm{completed}$ \OR
            $p.\mathrm{created\_at} \geq t - 6\mathrm{h})$}
            \STATE $n_c \gets n_c + 1$
        \ENDIF
    \ENDFOR
\ENDFOR
\STATE $n_{\min} \gets \min_{c \in \mathcal{C}} n_c$
\STATE $\mathcal{C}_{\min} \gets
    \{c \in \mathcal{C} \mid n_c = n_{\min}\}$
\STATE \textbf{return} $\mathrm{UniformRandomChoice}(\mathcal{C}_{\min})$
\end{algorithmic}
\end{algorithm}

\newpage

\section{Bayesian Workflow}
\label{app:bayesian-workflow}

This section documents the Bayesian workflow behind the results in \cref{sec:results}. We first describe the procedures shared by all models in Appendix~\ref{app:bw-general}. We then apply the same steps to each hypothesis in turn: observed outcomes and model specification, posterior summary and convergence, prior sensitivity, and posterior predictive checks. Unless otherwise noted,
models use the single-model (SM) condition as the reference condition. DS denotes the decision-stability condition and DPS the decision-path stability condition.

\subsection{General Procedure}
\label{app:bw-general}

All behavioral outcomes were analyzed with Bayesian mixed-effects logistic regressions, fitted in Bambi~\cite{capretto2022bambi} with crossed varying intercepts for participants and cases. AI understanding (see MAILS~\cite{carolus2023MAILS}) was standardized, initial confidence was centered at the scale midpoint, and credit-assessment knowledge, a Likert-like self-report item with five levels, was entered as a centered numeric score ($-2$ to $+2$), assuming equal spacing between levels. We chose this linear coding because credit-assessment knowledge served as a covariate rather than as a predictor of interest, and because the two highest levels were each reported by only three participants
($19$/$17$/$11$/$3$/$3$ from lowest to highest). Coding the item as categorical, or as an ordinal effect, would add parameters that these sparse levels cannot inform, whereas linear coding requires a single slope.

We used weakly informative priors for all models (see~\cref{tab:bw-priors}). Because they are centered at zero, they treat an increase and a decrease of an outcome as equally plausible, so the effects we report are driven by the data. They allow large effects and substantial differences between participants and between cases, but rule out implausibly extreme values. We discuss our steps to obtain model-checking information and apply them to each of the hypotheses laid out in~\Cref{sec:hypotheses} in the remainder of this section.
 
\begin{table}[H]
  \caption{Chosen, narrower and wider priors. The chosen priors were used for all reported results; the narrower and wider priors were used in the sensitivity analysis and change all three types of priors together.}
  
\Description{Table comparing three prior specifications used in the Bayesian analyses: narrower, chosen, and wider. All intercept and population-level effect priors follow Normal distributions centered at zero, while varying-intercept standard deviations follow HalfNormal distributions. The chosen priors use standard deviations of 1.5, 1, and 1, respectively. Narrower priors use 1, 0.5, and 0.5, while wider priors use 5, 2.5, and 2.5. The chosen specification is highlighted in bold, and the alternative specifications are used for prior sensitivity analysis.}

  \label{tab:bw-priors}
 
  \begin{minipage}{\columnwidth}
    \centering
    \begin{tabular}{llll}
      \toprule
      Priors & Intercept & Population-level effects & Varying-intercept SDs \\
      \midrule
      Narrower          & Normal$(0, 1)$   & Normal$(0, 0.5)$ & HalfNormal$(0.5)$ \\
      \textbf{Chosen} & \textbf{Normal$(0, 1.5)$} & \textbf{Normal$(0, 1)$} & \textbf{HalfNormal$(1)$} \\
      Wider             & Normal$(0, 5)$   & Normal$(0, 2.5)$ & HalfNormal$(2.5)$ \\
      \bottomrule
    \end{tabular}
  \end{minipage}
\end{table}

\subsubsection{Convergence Diagnostics}
 
Each model was sampled using four chains with $3{,}000$ tuning and $3{,}000$ retained draws per chain ($12{,}000$ draws in total), a target acceptance rate of $0.95$, and a fixed random seed. We assessed convergence for all parameters, including the varying intercepts, using the number of divergent transitions (criterion: $0$), $\hat{R}$ (criterion: $\leq 1.01$), and bulk and tail effective sample sizes (ESS, criterion: $\geq 400$). The model tables additionally report the Monte Carlo standard error (MCSE) of each posterior mean and standard deviation.
 
\subsubsection{Prior Sensitivity}
 
To evaluate whether the chosen priors influenced our findings, we refitted each model with narrower and wider sets of priors (\cref{tab:bw-priors}). Narrower priors pull the estimates more strongly toward the center of the prior: effects toward zero, intercepts toward zero on the log-odds scale, which corresponds to a baseline probability of $50$\%, and differences between participants and between cases toward zero. Wider priors constrain the estimates less, so that they are determined almost entirely by the data. A finding that keeps its direction and remains credibly different from zero under all three sets of priors therefore does not depend on the choice of priors. All refits passed the convergence checks described above. The stacked forest plots in each subsection show every effect under the three sets of priors. The accompanying model summaries only report the estimates obtained by the chosen priors.
 
\subsubsection{Posterior Predictive Checks}
 
Convergence diagnostics show that the sampler characterized the specified posterior, but not that the model represents the observed data adequately. For each model, we therefore simulated a complete replicate dataset from every posterior draw and counted, for each participant, the number of trials in which the outcome occurred. We compared the observed distribution of these per-participant counts with the simulated distributions (observed versus simulated counts histograms) and summarized it by the mean and standard deviation of the counts across participants, with posterior predictive $p$-values (ppp): the proportion of simulated datasets in which the statistic was at least as large as observed. A model that captures the data-generating process places the observed counts and statistics within the bulk of the simulated distributions; ppp values near $0$ or $1$ indicate misfit.
 
\subsection{H1: Final Decision Accuracy}
\label{app:bw-h1}

\subsubsection{Observed Outcomes and Model Specification}

Final decision correctness was modeled on all $848$ trials (SM, DS, DPS) as:
\begin{equation}
\begin{aligned}
\texttt{correct\_f $\sim$ condition $\times$ (MAILS + credit) + (1|participant) + (1|case)}
\end{aligned}
\end{equation}
\Cref{tab:h1-observations} reports the observed outcomes.

\begin{table}[H]
  \caption{Observed final accuracy by condition for \cref{hyp:accuracy}.}
  
\Description{Table showing observed final decision accuracy across the three experimental conditions. In the single-model (SM) condition, 146 of 272 decisions were correct (53.7\%). In the decision-stability (DS) condition, 161 of 288 decisions were correct (55.9\%). In the decision-path-stability (DPS) condition, 153 of 288 decisions were correct (53.1\%). Final accuracy was similar across all three conditions, with DS showing the highest observed accuracy.}

  \label{tab:h1-observations}

  \begin{minipage}{\columnwidth}
    \centering
    \setlength{\tabcolsep}{4pt}

    \begin{tabular}{lrrr}
      \toprule
      Condition &
      $N$\footnote{Number of trial-level observations.} &
      Correct\footnote{Number of final decisions that matched the true label.} &
      Rate\footnote{Proportion of correct final decisions.} \\
      \midrule
      SM & $272$ & $146$ & $0.537$ \\
      DS & $288$ & $161$ & $0.559$ \\
      DPS & $288$ & $153$ & $0.531$ \\
      \bottomrule
    \end{tabular}

  \end{minipage}
\end{table}

\subsubsection{Posterior Summary and Convergence}

\Cref{tab:h1-model} reports the posterior summary. There were no divergent transitions, the largest $\hat{R}$ across all parameters was $1.002$, and the smallest bulk and tail ESS were $1{,}673$ and $2{,}962$. The varying-intercept standard deviations were $0.12$ (posterior SD $0.10$) for participants and $2.01$ ($0.35$) for cases: accuracy varied little between participants but strongly between cases.

\begin{table}[H]
  \caption{Bambi posterior summary for the \cref{hyp:accuracy} final-accuracy model (chosen priors).}
  
\Description{Table presenting the Bayesian posterior summary for the final decision accuracy model under the chosen priors. Nine parameters are reported, including the intercept, effects of the DS and DPS conditions relative to SM, AI understanding (MAILS), credit-assessment knowledge, and their interactions with condition. For each parameter, the table provides the posterior mean, standard deviation, 95\% highest-density interval, Monte Carlo standard errors, effective sample sizes, and R-hat convergence statistic. The estimated condition effects are positive but uncertain: DS has a posterior mean of 0.231 and DPS of 0.047, with both intervals including zero. All other effects and interactions also have intervals including zero. R-hat values range from 1.000 to 1.001, indicating good convergence.}

  \label{tab:h1-model}

  \begin{minipage}{\textwidth}
    \centering

    \begin{tabular}{lrrrrrrrrr}
      \toprule
      Parameter &
      Mean\footnote{Posterior mean of the model parameter.} &
      SD\footnote{Posterior standard deviation.} &
      HDI $2.5$\%\footnote{The two HDI columns give the lower and upper
      bounds of the $95$\% highest-density interval.} &
      HDI $97.5$\% &
      MCSE M\footnote{Monte Carlo standard error of the posterior
      mean.} &
      MCSE SD\footnote{Monte Carlo standard error of the posterior
      standard deviation.} &
      ESS bulk\footnote{Bulk effective sample size.} &
      ESS tail\footnote{Tail effective sample size.} &
      $\hat{R}$\footnote{Potential scale reduction factor used to
      assess convergence across chains.} \\
      \midrule

      Intercept
        & $0.343$ & $0.523$ & -$0.635$ & $1.423$ & $0.013$ & $0.007$ & $1673$ & $2962$ & $1.000$ \\

      \texttt{DS}\footnote{DS vs.\ the SM reference condition.}
        & $0.231$ & $0.269$ & -$0.298$ & $0.765$ & $0.002$ & $0.002$ & $12248$ & $9721$ & $1.000$ \\

      \texttt{DPS}\footnote{DPS vs.\ the SM reference condition.}
        & $0.047$ & $0.273$ & -$0.485$ & $0.586$ & $0.002$ & $0.002$ & $12431$ & $9457$ & $1.000$ \\

      \texttt{MAILS}\footnote{Standardized AI-understanding (MAILS) score.}
        & $0.072$ & $0.163$ & -$0.246$ & $0.390$ & $0.002$ & $0.001$ & $9209$ & $8362$ & $1.001$ \\

      \texttt{credit}\footnote{Self-reported credit-assessment knowledge (centered).}
        & -$0.066$ & $0.127$ & -$0.317$ & $0.182$ & $0.001$ & $0.001$ & $10029$ & $9396$ & $1.000$ \\

      \texttt{DS:MAILS}
        & -$0.396$ & $0.228$ & -$0.845$ & $0.043$ & $0.002$ & $0.002$ & $10770$ & $9631$ & $1.001$ \\

      \texttt{DPS:MAILS}
        & -$0.024$ & $0.224$ & -$0.451$ & $0.431$ & $0.002$ & $0.002$ & $10443$ & $9445$ & $1.001$ \\

      \texttt{DS:credit}
        & $0.179$ & $0.196$ & -$0.205$ & $0.556$ & $0.002$ & $0.002$ & $9945$ & $9738$ & $1.000$ \\

      \texttt{DPS:credit}
        & $0.125$ & $0.196$ & -$0.251$ & $0.510$ & $0.002$ & $0.002$ & $9956$ & $9413$ & $1.000$ \\

      \bottomrule
    \end{tabular}

  \end{minipage}
\end{table}

\subsubsection{Prior Sensitivity}
 
\begin{figure}[H]
  \centering
  \includegraphics[width=0.7\textwidth]{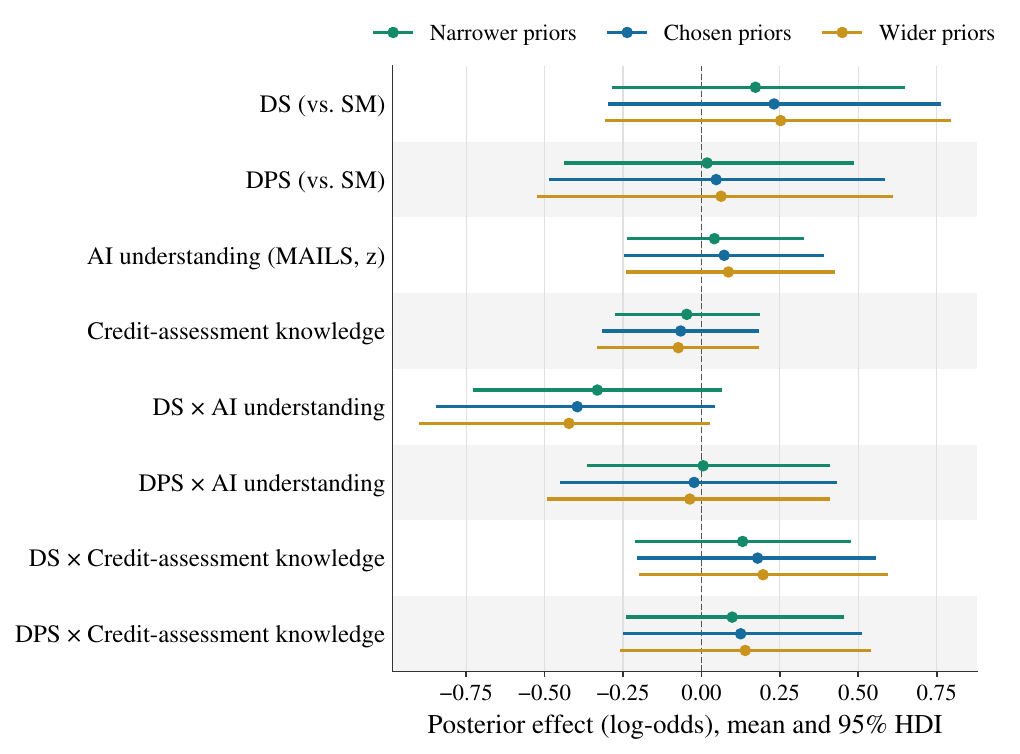}
  \Description{Forest plot comparing posterior means and 95\% highest-density intervals for eight regression effects under narrower (green), chosen (blue), and wider (yellow) priors. Effects are displayed on the log-odds scale, with a vertical dashed line marking zero. Estimates remain broadly consistent across prior specifications. All intervals overlap zero, including those for the DS and DPS conditions relative to SM, indicating no clear evidence of differences in final decision accuracy.}
  \caption{Prior sensitivity for \cref{hyp:accuracy}. Posterior means and 95\% HDIs of all population-level effects on the log-odds scale under the narrower, chosen, and wider priors (\cref{tab:bw-priors}).}
  \label{fig:bw-sens-h1}
\end{figure}

No condition effect, covariate, or interaction had a 95\% HDI excluding zero under any set of priors (\cref{fig:bw-sens-h1}). The effect of DS relative to SM ranged from $0.17$ to $0.25$ (posterior probability of a positive effect $0.76$--$0.82$), and that of DPS from $0.02$ to $0.06$ ($0.53$--$0.59$). The only change in sign concerned the DPS $\times$ AI-understanding interaction, whose posterior mean lay between $-0.04$ and $0.01$. The conclusion that there is no clear evidence of an accuracy difference is therefore robust to the priors.
 
\subsubsection{Posterior Predictive Check}
 
\begin{figure}[H]
  \centering
  \includegraphics[width=0.7\textwidth]{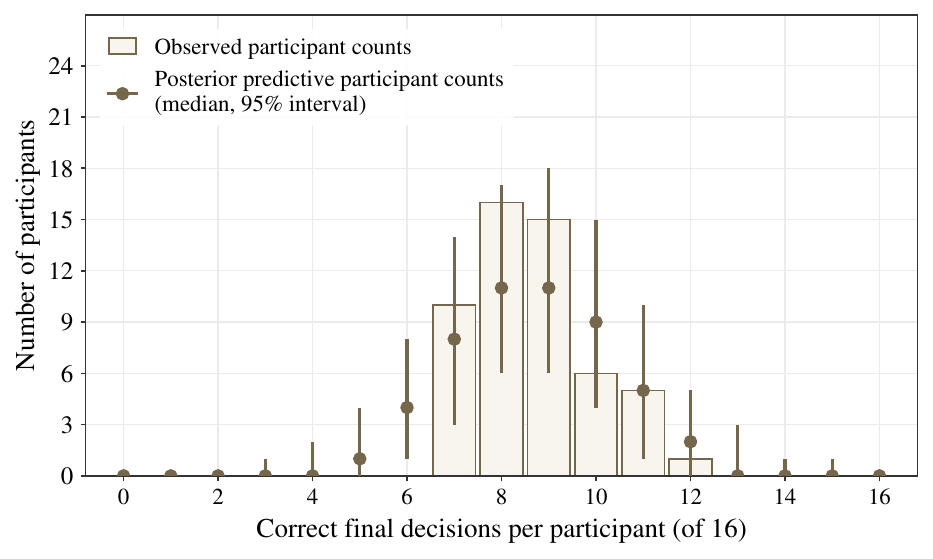}
  \Description{Histogram comparing observed and posterior predictive distributions of correct final decisions per participant, out of 16 trials. Bars represent observed participant counts, while points and vertical intervals indicate posterior predictive medians and central 95\% intervals. Most observed counts fall within the predictive intervals, with the highest frequencies around eight to nine correct decisions. The model captures the average number of correct decisions but predicts greater variability between participants than observed.}
  \caption{Posterior predictive check for \cref{hyp:accuracy}. Bars show the observed number of participants with each count of correct final decisions, pooled over conditions; points and intervals show the median and central 95\% interval of the same quantity in datasets simulated from the fitted model.}
  \label{fig:bw-ppc-h1}
\end{figure}

The observed distribution of correct final decisions per participant lay largely within the simulated distribution (\cref{fig:bw-ppc-h1}). Pooled over conditions, one of the $17$ count bins fell outside the central 95\% interval (no participant made exactly $6$ correct decisions, whereas $1$ to $8$ were expected); split by condition, none of the $51$ condition $\times$ count bins did. The mean number of correct decisions per participant was reproduced closely (observed $8.68$, simulated $8.68$, ppp $= 0.51$). The model over-predicted the spread across participants (observed SD $1.28$, simulated $1.76$, 95\% interval $[1.41, 2.13]$, ppp $= 1.00$): participants were more similar in accuracy than the model expects. This concerns the variation between individuals, not the condition means on which \cref{hyp:accuracy} rests, and it makes the model, if anything, more uncertain about differences between conditions.
 
\subsection{H2: Resistance to AI Advice}
\label{app:bw-h2}
 
\subsubsection{Observed Outcomes and Model Specification}
 
Final disagreement with the deployed model was modeled on all $848$ trials (SM, DS, DPS) as:
\begin{equation}
    \begin{aligned}
        \texttt{final\_disagrees\_SM $\sim$ agree0\_SM $\times$ (condition + conf0) + (1|participant) + (1|case)}
    \end{aligned}
\end{equation}
Among initially disagreeing trials, the outcome measures continued non-adoption; among initially agreeing trials, it measures rejection (\cref{tab:h2-deployed-observations}).
 
To test~\cref{subhyp:resistance_majority}, we fitted the same model to disagreement with the Rashomon-set majority, using the DS and DPS trials in which the majority was shown (see \cref{tab:h2-majority-observations}), with DS as the reference condition and the supermajority as an additional factor: 
\begin{equation}
  \begin{aligned}
    \texttt{final\_disagrees\_RS} \sim{}
      & \texttt{agree0\_RS} \times
        (\texttt{condition} + \texttt{conf0} + \texttt{supermaj}) \\
      & + (1 \mid \texttt{participant}) + (1 \mid \texttt{case})
  \end{aligned}
\end{equation}
 
\begin{table}[H]
  \caption{Observed continued non-adoption and rejection of the deployed model by condition.}
  
\Description{Table showing observed continued non-adoption and rejection of the deployed model across the three experimental conditions. Continued non-adoption increases from 71 of 107 eligible trials (66.4\%) in SM to 95 of 128 (74.2\%) in DS and 107 of 132 (81.1\%) in DPS. Rejection is less frequent but also increases across conditions, from 1 of 165 initially agreeing trials (0.6\%) in SM to 6 of 160 (3.8\%) in DS and 14 of 156 (9.0\%) in DPS. Both measures show the highest observed resistance to the deployed model in DPS.}

  \label{tab:h2-deployed-observations}

  \begin{minipage}{\columnwidth}
    \centering
    \setlength{\tabcolsep}{4pt}

    \begin{tabular}{lrrrrrr}
      \toprule
       &
      \multicolumn{3}{c}{Continued non-adoption\footnote{Initially SM-disagreeing decisions that still disagreed with SM after the AI was shown.}} &
      \multicolumn{3}{c}{Rejection\footnote{Initially SM-agreeing decisions that switched to disagreement with SM.}} \\
      \cmidrule(lr){2-4} \cmidrule(lr){5-7}
      Condition & $N$ & Count & Rate\footnote{Count divided by $N$.} & $N$ & Count & Rate \\
      \midrule
      SM & $107$ & $71$ & $0.664$ & $165$ & $1$ & $0.006$ \\
      DS & $128$ & $95$ & $0.742$ & $160$ & $6$ & $0.038$ \\
      DPS & $132$ & $107$ & $0.811$ & $156$ & $14$ & $0.090$ \\
      \bottomrule
    \end{tabular}

  \end{minipage}
\end{table}

\begin{table}[H]
  \caption{Observed continued non-adoption and rejection of the Rashomon-set majority by condition and supermajority.}
  
\Description{Table showing observed continued non-adoption and rejection of the Rashomon-set majority in the DS and DPS conditions, grouped by whether the majority was a supermajority. In DS, continued non-adoption decreases from 76 of 87 eligible trials (87.4\%) without a supermajority to 52 of 75 (69.3\%) with a supermajority, while rejection decreases from 5.3\% to 2.9\%. In DPS, continued non-adoption decreases from 81.5\% to 72.9\%, while rejection decreases from 11.1\% to 1.2\%. Overall, continued non-adoption occurs in 237 of 302 eligible trials (78.5\%), compared with rejection in 13 of 274 trials (4.7\%). Both forms of resistance are generally lower when the majority is a supermajority.}

  \label{tab:h2-majority-observations}

  \begin{minipage}{\columnwidth}
    \centering
    \setlength{\tabcolsep}{4pt}

    \begin{tabular}{llrrrrrr}
      \toprule
       & &
      \multicolumn{3}{c}{Continued non-adoption\footnote{Initial decisions that disagreed with the Rashomon-set majority (RS) and still disagreed with it after the AI was shown.}} &
      \multicolumn{3}{c}{Rejection\footnote{Initially RS-agreeing decisions that switched to disagreement with RS.}} \\
      \cmidrule(lr){3-5} \cmidrule(lr){6-8}
      Condition & Supermajority\footnote{Whether more than two-thirds of the Rashomon-set models agreed on the prediction for the case.} & $N$ & Count & Rate & $N$ & Count & Rate \\
      \midrule
      DS & No & $87$ & $76$ & $0.874$ & $57$ & $3$ & $0.053$ \\
       & Yes & $75$ & $52$ & $0.693$ & $69$ & $2$ & $0.029$ \\
      \addlinespace
      DPS & No & $81$ & $66$ & $0.815$ & $63$ & $7$ & $0.111$ \\
       & Yes & $59$ & $43$ & $0.729$ & $85$ & $1$ & $0.012$ \\
      \midrule
      Total &  & $302$ & $237$ & $0.785$ & $274$ & $13$ & $0.047$ \\
      \bottomrule
    \end{tabular}

  \end{minipage}
\end{table}

\subsubsection{Posterior Summary and Convergence}
 
\Cref{tab:h2-deployed-model,tab:h2-majority-model} report the posterior summaries.
Neither model had divergent transitions. For the population-level effects, the largest $\hat{R}$
was $1.001$ in both models, and the smallest bulk and tail ESS were $7{,}769$ and $8{,}263$ in the
deployed-model analysis and $7{,}203$ and $7{,}571$ in the majority analysis. The varying-intercept
standard deviations were $0.63$ (posterior SD $0.22$) for participants and $1.13$ ($0.28$) for cases
in the deployed-model analysis, and $0.91$ ($0.23$) and $1.29$ ($0.32$) in the majority analysis.
 
\begin{table}[H]
  \caption{Bambi posterior summary for the \cref{hyp:resistance} resistance-to-the-deployed-model model (chosen priors).}
  
\Description{Table presenting the Bayesian posterior summary for resistance to the deployed model under the chosen priors. Eight parameters are reported, including the intercept, initial agreement with the deployed model, DS and DPS condition effects relative to SM, initial confidence, and their interactions. For each parameter, the table provides the posterior mean, standard deviation, 95\% highest-density interval, Monte Carlo standard errors, effective sample sizes, and R-hat convergence statistic. The DPS condition has a positive effect on continued non-adoption relative to SM (mean 1.056, 95\% HDI [0.319, 1.783]), while the DS effect is uncertain. Higher initial confidence is associated with greater continued non-adoption, whereas initial agreement with the deployed model strongly reduces subsequent disagreement. The interaction between initial agreement and confidence is negative. All R-hat values are between 1.000 and 1.001, indicating good convergence.}

  \label{tab:h2-deployed-model}

  \begin{minipage}{\textwidth}
    \centering

    \begin{tabular}{lrrrrrrrrr}
      \toprule
      Parameter &
      Mean &
      SD &
      HDI $2.5$\% &
      HDI $97.5$\% &
      MCSE M &
      MCSE SD &
      ESS bulk &
      ESS tail &
      $\hat{R}$ \\
      \midrule

      Intercept
        & $0.135$ & $0.404$ & -$0.646$ & $0.956$ & $0.005$ & $0.004$ & $7769$ & $8263$ & $1.001$ \\

      \texttt{agree0\_SM}\footnote{Initial decision agreed with the deployed model (SM); the suffix $0$ marks the initial response.}
        & -$3.827$ & $0.434$ & -$4.652$ & -$2.961$ & $0.004$ & $0.004$ & $12010$ & $9819$ & $1.000$ \\

      \texttt{DS}
        & $0.496$ & $0.370$ & -$0.251$ & $1.212$ & $0.003$ & $0.003$ & $13495$ & $9613$ & $1.000$ \\

      \texttt{DPS}
        & $1.056$ & $0.373$ & $0.319$ & $1.783$ & $0.003$ & $0.003$ & $13059$ & $9478$ & $1.000$ \\

      \texttt{conf0}\footnote{Initial confidence, centered at the scale midpoint.}
        & $0.733$ & $0.167$ & $0.411$ & $1.066$ & $0.002$ & $0.002$ & $12045$ & $8501$ & $1.000$ \\

      \texttt{agree0\_SM:DS}
        & -$0.170$ & $0.559$ & -$1.279$ & $0.892$ & $0.005$ & $0.004$ & $14619$ & $10591$ & $1.000$ \\

      \texttt{agree0\_SM:DPS}
        & $0.236$ & $0.517$ & -$0.808$ & $1.235$ & $0.004$ & $0.004$ & $13772$ & $10191$ & $1.000$ \\

      \texttt{agree0\_SM:conf0}
        & -$1.258$ & $0.270$ & -$1.792$ & -$0.734$ & $0.002$ & $0.002$ & $17618$ & $10517$ & $1.001$ \\

      \bottomrule
    \end{tabular}

  \end{minipage}
\end{table}

\begin{table}[H]
  \caption{Bambi posterior summary for \cref{subhyp:resistance_majority} resistance-to-the-Rashomon-set-majority model (chosen priors).}
  
\Description{Table presenting the Bayesian posterior summary for resistance to the Rashomon-set majority under the chosen priors. Eight parameters are reported, including the intercept, initial agreement with the majority, DPS condition effect relative to DS, initial confidence, supermajority status, and their interactions. For each parameter, the table provides the posterior mean, standard deviation, 95\% highest-density interval, Monte Carlo standard errors, effective sample sizes, and R-hat convergence statistic. The DPS condition effect is close to zero (mean 0.004), with its interval including zero. Higher initial confidence is associated with greater continued non-adoption, while initial agreement with the majority strongly reduces subsequent disagreement. The supermajority effect on continued non-adoption is uncertain, but its negative interaction with initial agreement (mean -1.406, 95\% HDI [-2.555, -0.160]) indicates reduced rejection under supermajorities. All R-hat values range from 1.000 to 1.001, indicating good convergence.}

  \label{tab:h2-majority-model}

  \begin{minipage}{\textwidth}
    \centering

    \begin{tabular}{lrrrrrrrrr}
      \toprule
      Parameter &
      Mean &
      SD &
      HDI $2.5$\% &
      HDI $97.5$\% &
      MCSE M &
      MCSE SD &
      ESS bulk &
      ESS tail &
      $\hat{R}$ \\
      \midrule

      Intercept
        & $1.365$ & $0.543$ & $0.347$ & $2.508$ & $0.006$ & $0.005$ & $7203$ & $7571$ & $1.000$ \\

      \texttt{agree0\_RS}\footnote{Initial decision agreed with RS.}
        & -$3.381$ & $0.500$ & -$4.351$ & -$2.396$ & $0.005$ & $0.005$ & $11134$ & $8341$ & $1.000$ \\

      \texttt{DPS}\footnote{DPS vs.\ the DS reference condition.}
        & $0.004$ & $0.401$ & -$0.767$ & $0.803$ & $0.004$ & $0.004$ & $9272$ & $8735$ & $1.001$ \\

      \texttt{conf0}
        & $0.562$ & $0.193$ & $0.190$ & $0.948$ & $0.002$ & $0.002$ & $12523$ & $9258$ & $1.001$ \\

      \texttt{agree0\_RS:DPS}
        & -$0.372$ & $0.544$ & -$1.419$ & $0.717$ & $0.005$ & $0.005$ & $13307$ & $9542$ & $1.000$ \\

      \texttt{agree0\_RS:conf0}
        & -$0.804$ & $0.367$ & -$1.521$ & -$0.078$ & $0.003$ & $0.003$ & $14605$ & $9505$ & $1.000$ \\

      \texttt{supermaj}
        & -$0.471$ & $0.591$ & -$1.634$ & $0.688$ & $0.007$ & $0.005$ & $7868$ & $8143$ & $1.000$ \\

      \texttt{agree0\_RS:supermaj}
        & -$1.406$ & $0.610$ & -$2.555$ & -$0.160$ & $0.005$ & $0.005$ & $13484$ & $9106$ & $1.001$ \\

      \bottomrule
    \end{tabular}

  \end{minipage}
\end{table}

\subsubsection{Prior Sensitivity}
 
\begin{figure}[H]
  \centering
  \includegraphics[width=0.7\textwidth]{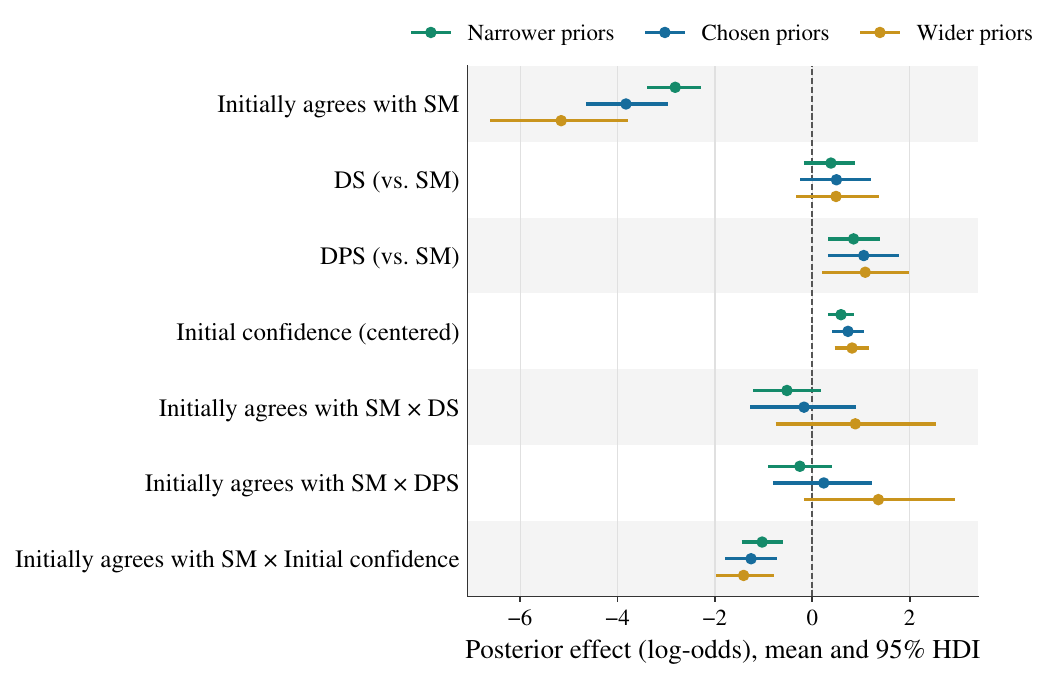}
  \Description{Forest plot comparing posterior means and 95\% highest-density intervals for seven regression effects under narrower (green), chosen (blue), and wider (yellow) priors. The horizontal axis shows effects on the log-odds scale, with a vertical dashed line marking zero. The DPS effect relative to SM remains positive, with intervals excluding zero across all priors, while the DS effect remains positive but its intervals overlap zero. Initial agreement with the deployed model has a strongly negative effect whose magnitude varies across priors. Interactions between initial agreement and condition are also sensitive to prior choice.}
  \caption{Prior sensitivity for \cref{hyp:resistance}, resistance to the deployed model.}
  \label{fig:bw-sens-h2-deployed}
\end{figure}

\paragraph{Deployed model.} Deployed-model resistance was higher in DPS than in SM under every set of priors, with a 95\% HDI excluding zero (log-odds $0.85$ to $1.09$; \cref{fig:bw-sens-h2-deployed}). The DS effect was positive under every set of priors ($0.38$ to $0.50$) with an HDI including zero (posterior probability of a positive effect $0.87$--$0.93$), so the moderate strength of this evidence is itself robust. The effects of initial confidence and of its interaction with initial agreement excluded zero under every set of priors.

The initial-agreement term and its interactions with condition were sensitive to the prior. The initial-agreement coefficient ranged from $-2.82$ (narrower) to $-5.16$ (wider). Rejection after initial agreement was rare ($0.6$--$9.0$\% of trials), so this coefficient lies in the tail of the Normal$(0, 1)$ prior, and narrower priors pull it toward zero. The interactions of initial agreement with DS and DPS changed sign across the three sets of priors (from $-0.52$ to $0.88$ and from $-0.26$ to $1.36$). These terms encode a baseline difference that arises from the design, as participants who initially agreed with the deployed model rarely reject it, together with the condition effects on the rare rejection outcome. We therefore do not interpret them individually, and we report rejection differences between conditions with the corresponding caution.

\begin{figure}[H]
  \centering
  \includegraphics[width=0.7\textwidth]{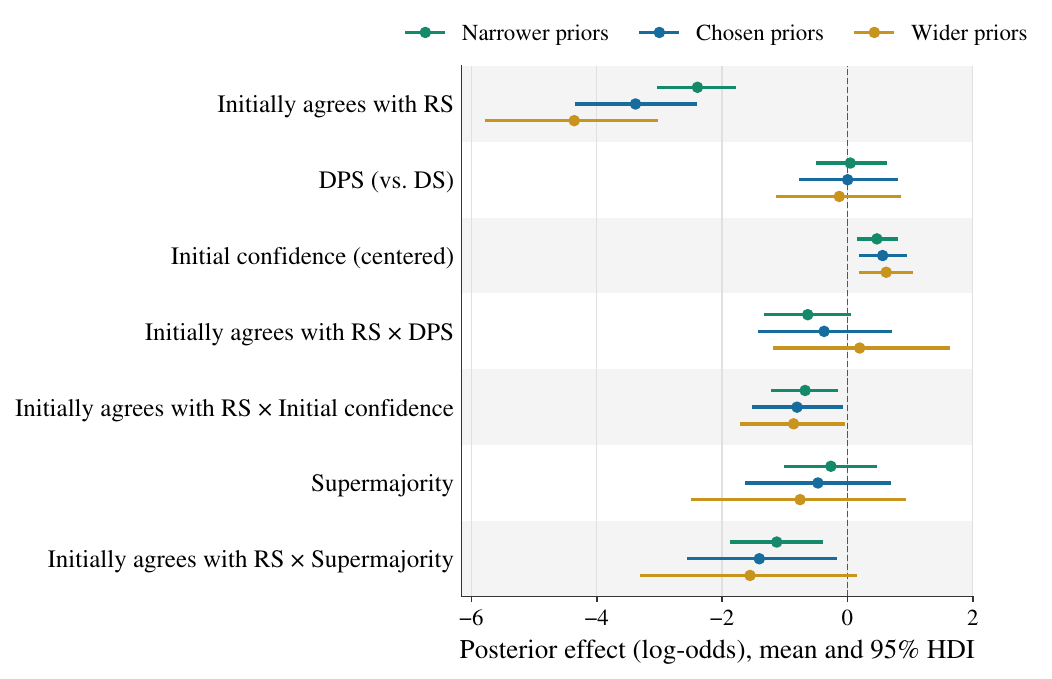}
  \Description{Forest plot comparing posterior means and 95\% highest-density intervals for seven regression effects under narrower (green), chosen (blue), and wider (yellow) priors. Effects are displayed on the log-odds scale, with a vertical dashed line marking zero. The DPS effect relative to DS remains close to zero across priors. Initial agreement with the Rashomon-set majority has a strongly negative effect, although its magnitude depends on the prior. The interaction between initial agreement and supermajority remains negative across priors, but its interval includes zero under the wider prior. Other interaction effects show greater uncertainty or sensitivity to prior choice.}
  \caption{Prior sensitivity for the analysis of resistance to the Rashomon-set majority.}
  \label{fig:bw-sens-h2-majority}
\end{figure}

\paragraph{Rashomon-set majority.} The difference between DPS and DS was centered on zero under every set of priors ($-0.13$ to $0.05$). As in the deployed-model analysis, the initial-agreement coefficient excluded zero but its size depended on the prior ($-2.39$ narrower to $-4.36$ wider), because rejection of the majority was also rare ($4.0$--$5.4$\% of trials). The supermajority effect on continued non-adoption was negative under every set of priors ($-0.26$ to $-0.76$) with an HDI including zero. The effects of initial confidence, of its interaction with initial agreement, and of the interaction of initial agreement with the supermajority had the same sign under every set of priors; the HDI of the last excluded zero under the chosen and narrower priors but not under the wider prior ($-1.55$, 95\% HDI $[-3.30, 0.15]$). The interaction of initial agreement with DPS changed sign across the three sets of priors ($-0.63$ to $0.20$) and is not interpreted (\cref{fig:bw-sens-h2-majority}).
\subsubsection{Posterior Predictive Check}
 
\begin{figure}[H]
  \centering
  \includegraphics[width=0.7\textwidth]{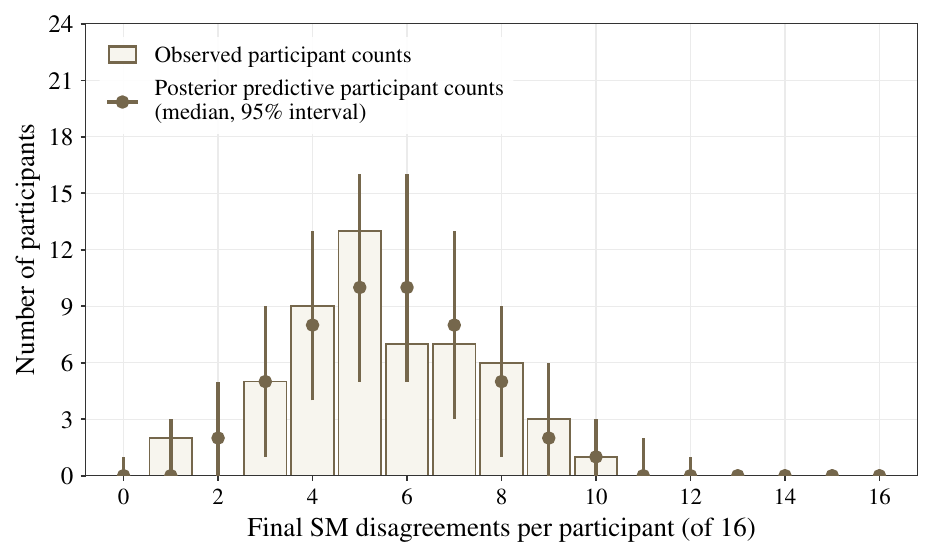}
  \Description{Histogram comparing observed and posterior predictive distributions of final disagreements with the deployed model per participant, out of 16 trials. Bars show observed participant counts, while points and vertical intervals show posterior predictive medians and central 95\% intervals. Observed counts cluster around four to seven disagreements, and all observed frequencies fall within the predictive intervals. The model closely reproduces both the average number of disagreements and the variation between participants.}
  \caption{Posterior predictive check for \cref{hyp:resistance}, resistance to the deployed model: observed versus simulated distribution of the number of final disagreements per participant.}
  \label{fig:bw-ppc-h2-deployed}
\end{figure}

\begin{figure}[H]
  \centering
  \includegraphics[width=0.7\textwidth]{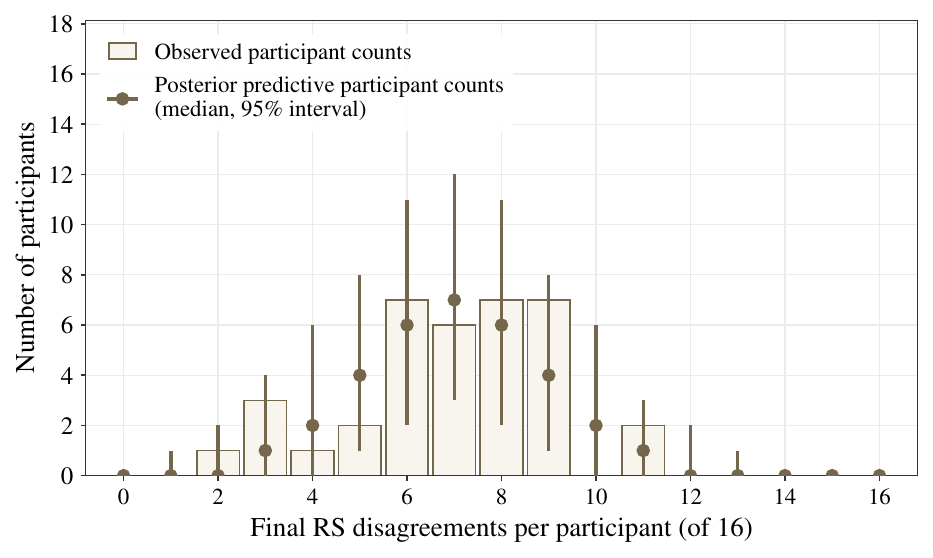}
  \Description{Histogram comparing observed and posterior predictive distributions of final disagreements with the Rashomon-set majority per participant, out of 16 trials. Bars represent observed participant counts, while points and vertical intervals indicate posterior predictive medians and central 95\% intervals. Observed counts are concentrated around six to nine disagreements, with all observed frequencies falling within the predictive intervals. The model closely reproduces both the average number of disagreements and their variation across participants.}
  \caption{Posterior predictive check for the complementary analysis of resistance to the Rashomon-set majority. Layout as in \cref{fig:bw-ppc-h2-deployed}.}
  \label{fig:bw-ppc-h2-majority}
\end{figure}

For the deployed model, the observed distribution of final disagreements per participant lay within the simulated distribution ($0$ of $17$ count bins outside the central 95\% interval; \cref{fig:bw-ppc-h2-deployed}), and both its mean (observed $5.55$, simulated $5.56$, ppp $= 0.54$) and its spread across participants (observed SD $2.00$, simulated $1.98$, ppp $= 0.46$) were reproduced. The same held for the majority analysis ($0$ of $17$ bins outside; mean $6.94$ versus $6.95$, ppp $= 0.53$; SD $2.16$ versus $2.11$, ppp $= 0.42$; \cref{fig:bw-ppc-h2-majority}).
 
\clearpage
 
\subsection{H3.1: Confidence Steering}
\label{app:bw-h31}

\subsubsection{Observed Outcomes and Model Specification}

\Cref{subhyp:confidence_steer} was evaluated with three separate models, one for each form of steering. Each outcome captures a distinct change between the initial and the final response and is defined on its own set of eligible trials (\cref{tab:h31-observations}), so separate models keep the parameters of each outcome directly interpretable. All three models include condition (SM as reference), initial confidence, AI understanding, credit-assessment knowledge, and varying intercepts for participants and cases.

\begin{itemize}
  \item \textbf{Positive steering} (corrected decision, or confidence moved in the right direction), on all $848$ trials, with initial correctness as an additional predictor.
  \item \textbf{Confidence reduction while correct}, on the $469$ initially correct trials only, as the outcome cannot occur after an incorrect initial decision.
  \item \textbf{Negative steering}, on all $848$ trials, with initial correctness as an additional predictor.
\end{itemize}

\noindent The three models were specified as

\begin{equation}
  \begin{aligned}
    \texttt{positive\_steering} \sim{}
      & \texttt{condition} + \texttt{conf0} + \texttt{correct0} \\
      & + \texttt{MAILS} + \texttt{credit} \\
      & + (1 \mid \texttt{participant}) + (1 \mid \texttt{case})
  \end{aligned}
\end{equation}

\begin{equation}
  \begin{aligned}
    \texttt{conf\_reduction\_while\_correct} \sim{}
      & \texttt{condition} + \texttt{conf0} \\
      & + \texttt{MAILS} + \texttt{credit} \\
      & + (1 \mid \texttt{participant}) + (1 \mid \texttt{case})
  \end{aligned}
\end{equation}

\begin{equation}
  \begin{aligned}
    \texttt{negative\_steering} \sim{}
      & \texttt{condition} + \texttt{conf0} + \texttt{correct0} \\
      & + \texttt{MAILS} + \texttt{credit} \\
      & + (1 \mid \texttt{participant}) + (1 \mid \texttt{case})
  \end{aligned}
\end{equation}

\begin{table}[H]
  \caption{Observed steering outcomes by condition for \cref{subhyp:confidence_steer}.}
  
\Description{Table showing observed positive steering, negative steering, and confidence reduction while correct across the three experimental conditions. Positive steering increases from 59 of 272 trials (21.7\%) in SM to 65 of 288 (22.6\%) in DS and 77 of 288 (26.7\%) in DPS. Negative steering occurs in 16.5\%, 14.9\%, and 21.2\% of trials, respectively. Confidence reduction while correct, measured only among initially correct trials, increases from 10 of 153 trials (6.5\%) in SM to 28 of 162 (17.3\%) in DS and 36 of 154 (23.4\%) in DPS. The largest descriptive difference across conditions concerns confidence reduction while correct.}

  \label{tab:h31-observations}

  \begin{minipage}{\textwidth}
    \centering
    \setlength{\tabcolsep}{4pt}

    \begin{tabular}{lrrrrrrrrr}
      \toprule
       &
      \multicolumn{3}{c}{SM} &
      \multicolumn{3}{c}{DS} &
      \multicolumn{3}{c}{DPS} \\
      \cmidrule(lr){2-4} \cmidrule(lr){5-7} \cmidrule(lr){8-10}
      Outcome & $N$ & Count & Rate & $N$ & Count & Rate & $N$ & Count & Rate \\
      \midrule
      Positive steering & $272$ & $59$ & $0.217$ & $288$ & $65$ & $0.226$ & $288$ & $77$ & $0.267$ \\
      Negative steering & $272$ & $45$ & $0.165$ & $288$ & $43$ & $0.149$ & $288$ & $61$ & $0.212$ \\
      Confidence reduction while correct\footnote{Initially correct trials only.} & $153$ & $10$ & $0.065$ & $162$ & $28$ & $0.173$ & $154$ & $36$ & $0.234$ \\
      \bottomrule
    \end{tabular}

  \end{minipage}
\end{table}

\subsubsection{Posterior Summary and Convergence}

\Cref{tab:h31-positive-model,tab:h31-conf-reduction-model,tab:h31-negative-model} report the posterior summaries. None of the three models had divergent transitions. For the population-level effects, the largest $\hat{R}$ was $1.001$, and the smallest bulk and tail ESS were $5{,}203$ and $7{,}125$ (positive steering), $10{,}597$ and $8{,}123$ (confidence reduction while correct), and $5{,}819$ and $6{,}624$ (negative steering). The varying-intercept standard deviations for participants and cases were $0.77$ ($0.16$) and $1.39$ ($0.29$), $0.39$ ($0.25$) and $0.99$ ($0.31$), and $0.96$ ($0.19$) and $1.35$ ($0.30$), respectively: steering depended more on the case than on the participant.

\begin{table}[H]
  \caption{Bambi posterior summary for the \cref{subhyp:confidence_steer} positive-steering model (chosen priors).}
  
\Description{Table presenting the Bayesian posterior summary for the positive-steering model under the chosen priors. Seven parameters are reported, including the intercept, DS and DPS condition effects relative to SM, initial confidence, initial correctness, AI understanding, and credit-assessment knowledge. For each parameter, the table provides the posterior mean, standard deviation, 95\% highest-density interval, Monte Carlo standard errors, effective sample sizes, and R-hat convergence statistic. Neither condition effect has an interval excluding zero. Higher AI understanding is associated with more positive steering (mean 0.459), while higher initial confidence (mean -0.259) and initial correctness (mean -0.678) are associated with less positive steering. R-hat values range from 1.000 to 1.001, indicating good convergence.}

  \label{tab:h31-positive-model}

  \begin{minipage}{\textwidth}
    \centering

    \begin{tabular}{lrrrrrrrrr}
      \toprule
      Parameter &
      Mean &
      SD &
      HDI $2.5$\% &
      HDI $97.5$\% &
      MCSE M &
      MCSE SD &
      ESS bulk &
      ESS tail &
      $\hat{R}$ \\
      \midrule

      Intercept
        & -$1.345$ & $0.455$ & -$2.250$ & -$0.453$ & $0.006$ & $0.004$ & $5203$ & $7125$ & $1.001$ \\

      \texttt{DS}
        & $0.049$ & $0.338$ & -$0.597$ & $0.731$ & $0.003$ & $0.003$ & $10781$ & $9563$ & $1.000$ \\

      \texttt{DPS}
        & $0.171$ & $0.338$ & -$0.500$ & $0.841$ & $0.003$ & $0.003$ & $10763$ & $9250$ & $1.000$ \\

      \texttt{conf0}
        & -$0.259$ & $0.115$ & -$0.480$ & -$0.029$ & $0.001$ & $0.001$ & $17151$ & $9792$ & $1.000$ \\

      \texttt{correct0}\footnote{Initial decision was correct.}
        & -$0.678$ & $0.234$ & -$1.140$ & -$0.229$ & $0.002$ & $0.002$ & $17456$ & $9527$ & $1.000$ \\

      \texttt{MAILS}
        & $0.459$ & $0.156$ & $0.143$ & $0.756$ & $0.002$ & $0.001$ & $9949$ & $8309$ & $1.000$ \\

      \texttt{credit}
        & -$0.149$ & $0.133$ & -$0.399$ & $0.126$ & $0.001$ & $0.001$ & $10158$ & $8570$ & $1.000$ \\

      \bottomrule
    \end{tabular}

  \end{minipage}
\end{table}

\begin{table}[H]
  \caption{Bambi posterior summary for the \cref{subhyp:confidence_steer} model of confidence reduction while correct (chosen priors).}
  
\Description{Table presenting the Bayesian posterior summary for confidence reduction while correct under the chosen priors, restricted to initially correct trials. Six parameters are reported, including the intercept, DS and DPS condition effects relative to SM, initial confidence, AI understanding, and credit-assessment knowledge. For each parameter, the table provides the posterior mean, standard deviation, 95\% highest-density interval, Monte Carlo standard errors, effective sample sizes, and R-hat convergence statistic. Both DS (mean 0.949, 95\% HDI [0.177, 1.701]) and DPS (mean 1.447, 95\% HDI [0.681, 2.203]) show positive effects relative to SM. Higher initial confidence is associated with more confidence reduction, while greater credit-assessment knowledge is associated with less. All R-hat values are 1.000, indicating good convergence.}

  \label{tab:h31-conf-reduction-model}

  \begin{minipage}{\textwidth}
    \centering

    \begin{tabular}{lrrrrrrrrr}
      \toprule
      Parameter &
      Mean &
      SD &
      HDI $2.5$\% &
      HDI $97.5$\% &
      MCSE M &
      MCSE SD &
      ESS bulk &
      ESS tail &
      $\hat{R}$ \\
      \midrule

      Intercept
        & -$3.989$ & $0.520$ & -$5.020$ & -$2.975$ & $0.005$ & $0.005$ & $10597$ & $8123$ & $1.000$ \\

      \texttt{DS}
        & $0.949$ & $0.391$ & $0.177$ & $1.701$ & $0.003$ & $0.003$ & $15733$ & $9498$ & $1.000$ \\

      \texttt{DPS}
        & $1.447$ & $0.388$ & $0.681$ & $2.203$ & $0.003$ & $0.003$ & $15900$ & $9955$ & $1.000$ \\

      \texttt{conf0}
        & $1.061$ & $0.200$ & $0.677$ & $1.457$ & $0.002$ & $0.002$ & $14899$ & $8994$ & $1.000$ \\

      \texttt{MAILS}
        & $0.239$ & $0.163$ & -$0.084$ & $0.560$ & $0.001$ & $0.002$ & $15315$ & $8985$ & $1.000$ \\

      \texttt{credit}
        & -$0.335$ & $0.161$ & -$0.644$ & -$0.015$ & $0.001$ & $0.002$ & $14347$ & $8631$ & $1.000$ \\

      \bottomrule
    \end{tabular}

  \end{minipage}
\end{table}

\begin{table}[H]
  \caption{Bambi posterior summary for the \cref{subhyp:confidence_steer} negative-steering model (chosen priors).}
  
\Description{Table presenting the Bayesian posterior summary for the negative-steering model under the chosen priors. Seven parameters are reported, including the intercept, DS and DPS condition effects relative to SM, initial confidence, initial correctness, AI understanding, and credit-assessment knowledge. For each parameter, the table provides the posterior mean, standard deviation, 95\% highest-density interval, Monte Carlo standard errors, effective sample sizes, and R-hat convergence statistic. Neither condition effect has an interval excluding zero. Higher initial confidence is associated with less negative steering (mean -1.132, 95\% HDI [-1.447, -0.829]), as is initial correctness (mean -0.498, 95\% HDI [-0.981, -0.024]). AI understanding and credit-assessment knowledge have uncertain effects. All R-hat values are 1.000, indicating good convergence.}

  \label{tab:h31-negative-model}

  \begin{minipage}{\textwidth}
    \centering

    \begin{tabular}{lrrrrrrrrr}
      \toprule
      Parameter &
      Mean &
      SD &
      HDI $2.5$\% &
      HDI $97.5$\% &
      MCSE M &
      MCSE SD &
      ESS bulk &
      ESS tail &
      $\hat{R}$ \\
      \midrule

      Intercept
        & -$1.571$ & $0.477$ & -$2.493$ & -$0.639$ & $0.006$ & $0.005$ & $5819$ & $6624$ & $1.000$ \\

      \texttt{DS}
        & -$0.132$ & $0.399$ & -$0.922$ & $0.638$ & $0.004$ & $0.004$ & $10515$ & $8920$ & $1.000$ \\

      \texttt{DPS}
        & $0.177$ & $0.395$ & -$0.574$ & $0.964$ & $0.004$ & $0.003$ & $10238$ & $9067$ & $1.000$ \\

      \texttt{conf0}
        & -$1.132$ & $0.158$ & -$1.447$ & -$0.829$ & $0.001$ & $0.001$ & $12134$ & $9325$ & $1.000$ \\

      \texttt{correct0}
        & -$0.498$ & $0.246$ & -$0.981$ & -$0.024$ & $0.002$ & $0.002$ & $18873$ & $10065$ & $1.000$ \\

      \texttt{MAILS}
        & $0.189$ & $0.182$ & -$0.157$ & $0.557$ & $0.002$ & $0.002$ & $9518$ & $8489$ & $1.000$ \\

      \texttt{credit}
        & -$0.092$ & $0.166$ & -$0.429$ & $0.225$ & $0.002$ & $0.002$ & $9651$ & $8757$ & $1.000$ \\

      \bottomrule
    \end{tabular}

  \end{minipage}
\end{table}

\subsubsection{Prior Sensitivity}

For positive and negative steering, no condition effect had a 95\% HDI excluding zero under any set of priors (posterior probabilities of a positive effect between $0.34$ and $0.70$), so the conclusion that there is no clear evidence of a condition difference is robust. The effects of initial confidence, initial correctness and, for positive steering, AI understanding had the same sign under every set of priors; for negative steering, the HDI of initial correctness included zero under the narrower prior ($-0.41$, 95\% HDI $[-0.85, 0.02]$).

\begin{figure}[H]
  \centering
  \includegraphics[width=0.7\textwidth]{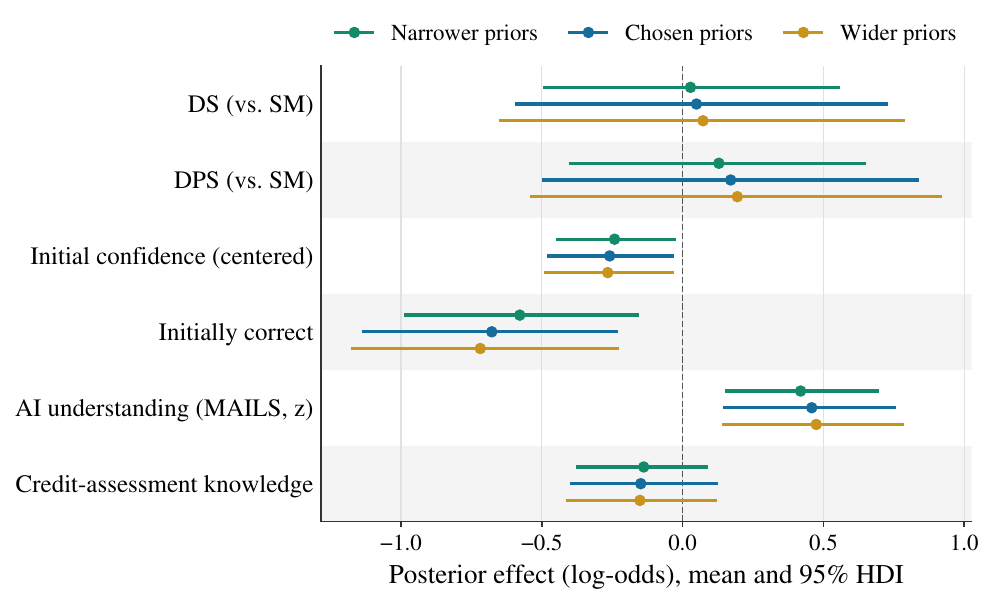}
  \Description{Forest plot comparing posterior means and 95\% highest-density intervals for six regression effects under narrower (green), chosen (blue), and wider (yellow) priors. Effects are displayed on the log-odds scale, with a vertical dashed line marking zero. Initial confidence and initial correctness consistently have negative effects, while AI understanding has a positive effect; their intervals exclude zero across all prior specifications. The effects of DS and DPS relative to SM, as well as credit-assessment knowledge, remain uncertain, with intervals overlapping zero.}
  \caption{Prior sensitivity for \cref{subhyp:confidence_steer}, positive steering. Layout as in \cref{fig:bw-sens-h1}.}
  \label{fig:bw-sens-h31a}
\end{figure}

\begin{figure}[H]
  \centering
  \includegraphics[width=0.7\textwidth]{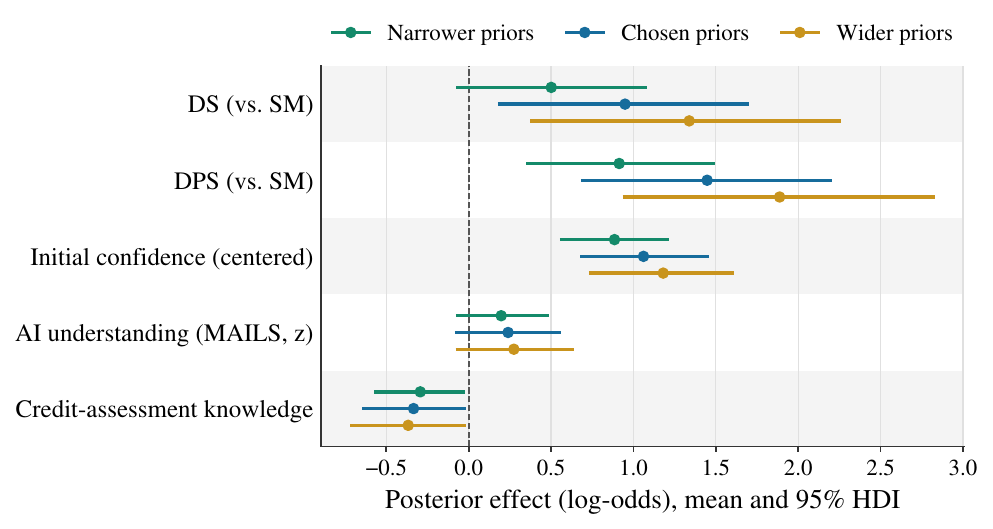}
  \Description{Forest plot comparing posterior means and 95\% highest-density intervals for five regression effects under narrower (green), chosen (blue), and wider (yellow) priors. Effects are displayed on the log-odds scale, with a vertical dashed line marking zero. The DPS effect relative to SM and the effect of initial confidence remain positive, with intervals excluding zero across all prior specifications. The DS effect is consistently positive but its interval overlaps zero under the narrower prior. Both condition effects increase in magnitude as priors become wider. AI understanding remains uncertain, while credit-assessment knowledge consistently has a negative posterior mean.}
  \caption{Prior sensitivity for \cref{subhyp:confidence_steer}, confidence reduction while correct. Layout as in \cref{fig:bw-sens-h1}.}
  \label{fig:bw-sens-h31b}
\end{figure}

\begin{figure}[H]
  \centering
  \includegraphics[width=0.7\textwidth]{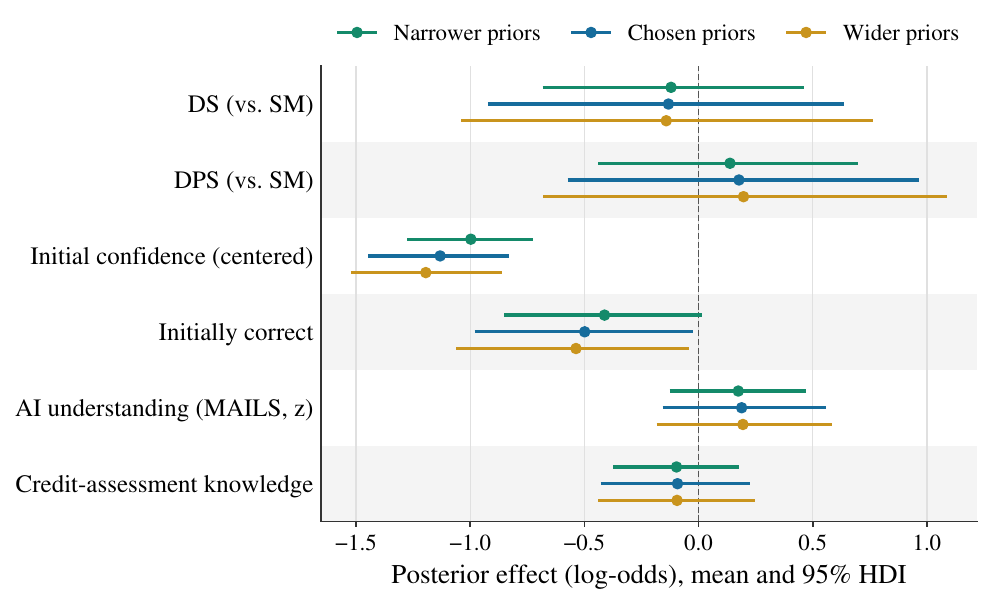}
  \Description{Forest plot comparing posterior means and 95\% highest-density intervals for six regression effects under narrower (green), chosen (blue), and wider (yellow) priors. Effects are displayed on the log-odds scale, with a vertical dashed line marking zero. Initial confidence consistently has a negative effect, with intervals excluding zero across all prior specifications. Initial correctness also has a negative posterior mean, although its interval slightly overlaps zero under the narrower prior. The remaining effects, including the condition comparisons, have intervals overlapping zero across all prior specifications.}
  \caption{Prior sensitivity for \cref{subhyp:confidence_steer}, negative steering. Layout as in \cref{fig:bw-sens-h1}.}
  \label{fig:bw-sens-h31c}
\end{figure}

For confidence reduction while correct, the increase from SM to DPS excluded zero under every set of priors (log-odds $0.91$ to $1.89$). The increase from SM to DS excluded zero under the chosen and wider priors but not under the narrower prior ($0.50$, 95\% HDI $[-0.08, 1.08]$, posterior probability of a positive effect $0.96$); its direction is robust but its strength of evidence depends on the prior. The effects of initial confidence and credit-assessment knowledge excluded zero under every set of priors. As this outcome is rare, its intercept ranged from $-3.28$ to $-4.64$ across the three sets of priors (\cref{fig:bw-sens-h31a,fig:bw-sens-h31b,fig:bw-sens-h31c}).

\subsubsection{Posterior Predictive Check}

\begin{figure}[H]
  \centering
  \includegraphics[width=0.7\textwidth]{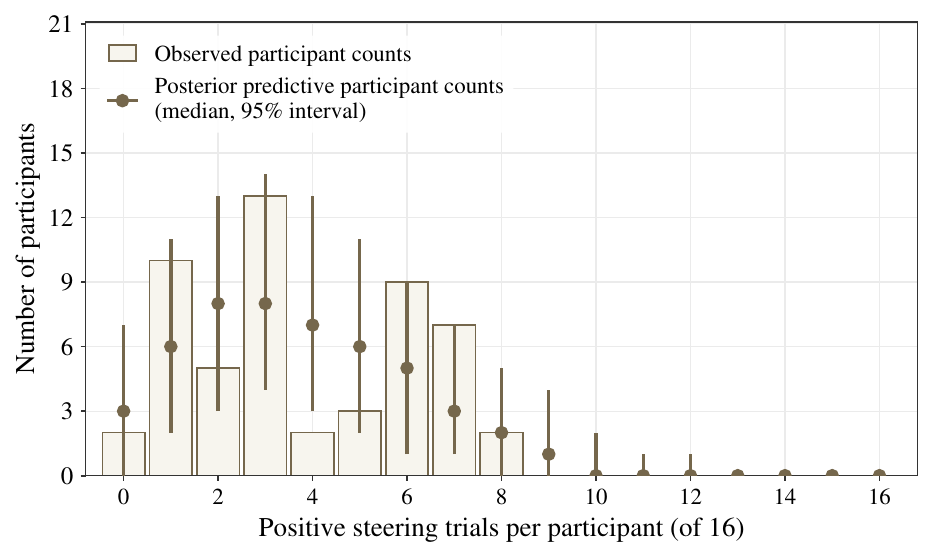}
  \Description{Histogram comparing observed and posterior predictive distributions of positive steering trials per participant, out of 16 trials. Bars represent observed participant counts, while points and vertical intervals indicate posterior predictive medians and 95\% intervals. Observed counts peak at one, three, and six positive steering trials, whereas the predicted distribution is smoother. Most observed frequencies fall within the predictive intervals, although the model does not fully reproduce the local fluctuations in the observed distribution.}
  \caption{Posterior predictive check for \cref{subhyp:confidence_steer}, positive steering: observed versus simulated distribution of the number of steering events per participant.}
  \label{fig:bw-ppc-h31a}
\end{figure}

\begin{figure}[H]
  \centering
  \includegraphics[width=0.7\textwidth]{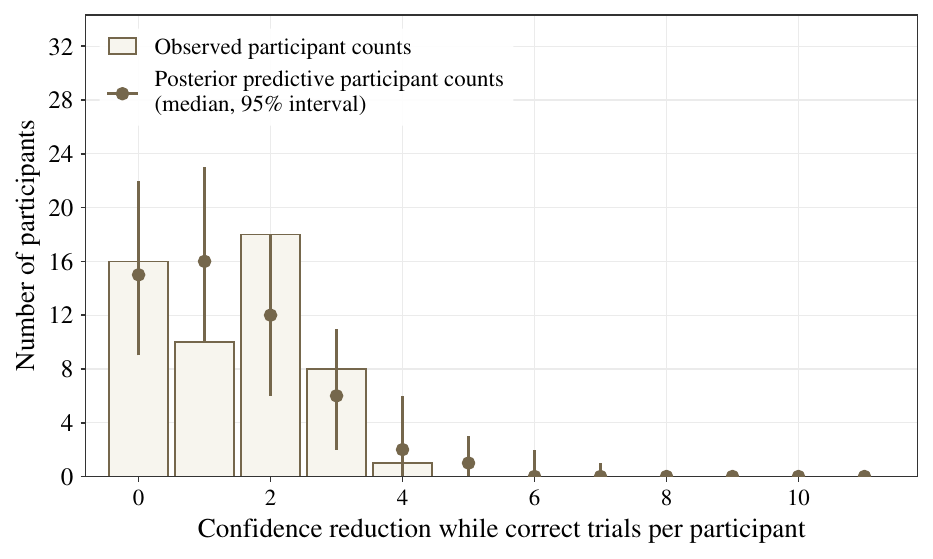}
  \Description{Histogram comparing observed and posterior predictive distributions of trials in which participants reduced their confidence while being correct. The horizontal axis shows the number of such trials per participant, and the vertical axis shows the number of participants. Bars represent observed participant counts, while points and vertical intervals indicate posterior predictive medians and 95\% intervals. Both distributions are concentrated between zero and three trials. The observed distribution peaks at two trials, whereas the predicted distribution peaks at one trial. All observed frequencies fall within the predictive intervals.}
  \caption{Posterior predictive check for \cref{subhyp:confidence_steer}, confidence reduction while correct. Layout as in \cref{fig:bw-ppc-h31a}.}
  \label{fig:bw-ppc-h31b}
\end{figure}

\begin{figure}[H]
  \centering
  \includegraphics[width=0.7\textwidth]{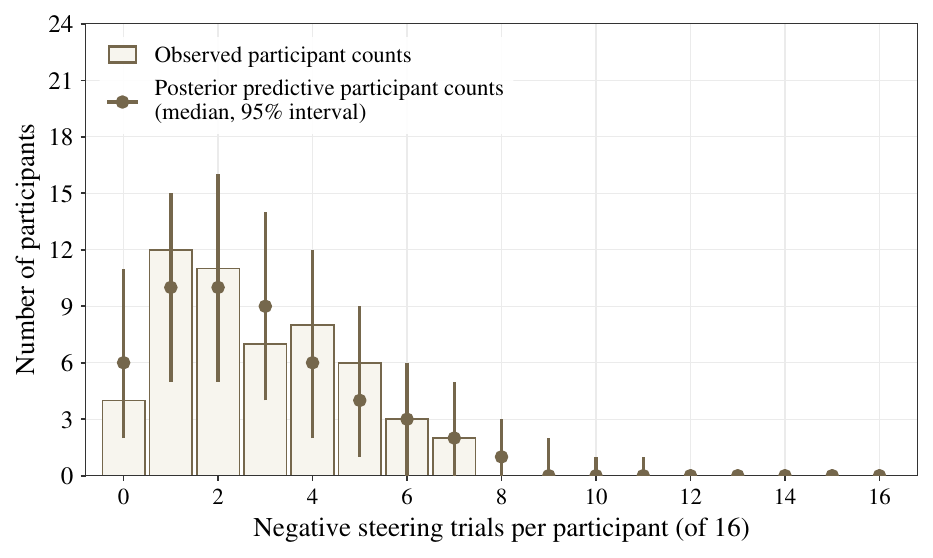}
  \Description{Histogram comparing observed and posterior predictive distributions of negative steering trials per participant, out of 16 trials. Bars represent observed participant counts, while points and vertical intervals indicate posterior predictive medians and 95\% intervals. Observed and predicted distributions peak at one to two negative steering trials and generally decline toward higher trial counts. All observed frequencies fall within the predictive intervals, with the model broadly reproducing the shape of the observed distribution.}
  \caption{Posterior predictive check for \cref{subhyp:confidence_steer}, negative steering. Layout as in \cref{fig:bw-ppc-h31a}.}
  \label{fig:bw-ppc-h31c}
\end{figure}

To check whether the models reproduce the data, we counted for every participant how often each form of steering occurred, and compared the distribution of these counts with the same distribution in data sets simulated from each fitted model (\cref{fig:bw-ppc-h31a,fig:bw-ppc-h31b,fig:bw-ppc-h31c}). A model fits well when the observed number of participants at each count lies within the range of the simulated data sets.

All three models passed this check. For negative steering and confidence reduction while correct, every observed count lay within the central 95\% interval of the simulations. For positive steering, one of the $17$ possible counts fell just outside it, which is expected by chance with this many comparisons.

The models also reproduced how often steering occurred and how much this differed between participants:

\begin{itemize}
  \item \textbf{Positive steering} occurred on average $3.79$ times per participant (simulated: $3.81$, ppp $= 0.52$). The standard deviation across participants was $2.35$, within the simulated 95\% interval of $[1.92, 2.92]$ (ppp $= 0.60$).
  \item \textbf{Confidence reduction while correct} occurred on average $1.40$ times per participant (simulated: $1.41$, ppp $= 0.54$), with a standard deviation of $1.13$ (simulated interval $[0.99, 1.58]$, ppp $= 0.83$).
  \item \textbf{Negative steering} occurred on average $2.81$ times per participant (simulated: $2.83$, ppp $= 0.54$), with a standard deviation of $1.88$ (simulated interval $[1.66, 2.52]$, ppp $= 0.86$).
\end{itemize}

\subsection{H3.2: Decision Switching Toward Multi-Model Consensus}
\label{app:bw-h32}

\subsubsection{Observed Outcomes and Model Specification}

Decision switching ($D_f \neq D_0$) was modeled with one model on all $576$ DS and DPS trials ($78$ switches). SM trials were excluded because the Rashomon-set majority was not shown in that condition (\cref{tab:h32-observations}). The model was specified as

\begin{equation}
  \begin{aligned}
    \texttt{switch} \sim{}
      & \texttt{correct0} \times \texttt{conf0} + \texttt{dis0\_SM} \times \texttt{dis0\_RS} \\
      & + \texttt{supermaj} + \texttt{condition} \\
      & + (1 \mid \texttt{participant}) + (1 \mid \texttt{case})
  \end{aligned}
\end{equation}

\noindent with a Bernoulli likelihood and logit link. Because decisions are binary, a switch after an incorrect initial decision always corrects it (right direction) and a switch after a correct one always makes it wrong (wrong direction), so initial correctness (\texttt{correct0}) separates the two directions within one model ($38$ right-direction switches on $260$ trials, $40$ wrong-direction switches on $316$ trials). Its interaction with initial confidence (\texttt{conf0}, centered at the scale midpoint) allows the confidence effect to differ between the two directions. \texttt{dis0\_SM} and \texttt{dis0\_RS} (0/1) indicate that the initial decision disagreed with the deployed model and with the Rashomon-set majority; with their interaction they code the four initial alignments, with agreeing with both (\emph{Follows both}) as the reference (\emph{Follows RS only} $= 1/0$, \emph{Follows SM only} $= 0/1$, \emph{Opposes both} $= 1/1$). The interaction measures how much opposing both differs from the sum of the two single disagreements. \texttt{supermaj} indicates that more than two-thirds of the Rashomon-set models agreed on the case, and \texttt{condition} compares DPS with DS. Participants who agreed with both models almost never switched ($2$ of $151$ trials), so the intercept is strongly negative and the disagreement effects are measured against a near-zero baseline.

\begin{table}[H]
  \caption{Observed decision switches in DS and DPS by initial alignment and supermajority for \cref{subhyp:switch}.}
  
\Description{Table showing observed decision-switching outcomes in the DS and DPS conditions, grouped by initial alignment with the deployed model and Rashomon-set majority, supermajority status, and switching direction. For each combination, the table reports the number of eligible trials, observed switches, and switching rate. Right-direction switches correct initially incorrect decisions, while wrong-direction switches make initially correct decisions incorrect. Switching is generally most frequent when participants initially oppose both predictions, particularly under supermajorities, and least frequent when they initially follow both. Overall, DS has 19 corrective switches among 126 eligible trials (15.1\%) and 20 harmful switches among 162 trials (12.3\%), while DPS has 19 among 134 (14.2\%) and 20 among 154 (13.0\%), respectively.}

  \label{tab:h32-observations}

  \begin{minipage}{\textwidth}
    \centering
    \setlength{\tabcolsep}{4pt}

    \begin{tabular}{lllrrrrrr}
      \toprule
       & & &
      \multicolumn{3}{c}{Right direction\footnote{Initially incorrect decisions; a switch corrects the decision.}} &
      \multicolumn{3}{c}{Wrong direction\footnote{Initially correct decisions; a switch makes the decision wrong.}} \\
      \cmidrule(lr){4-6} \cmidrule(lr){7-9}
      Condition\footnote{SM is not included because the Rashomon-set majority was not shown there.} & Initial alignment\footnote{Initial decision relative to SM and RS.} & Supermajority & $N$ & Count & Rate & $N$ & Count & Rate \\
      \midrule
      DS & Follows RS only & No & $8$ & $1$ & $0.125$ & $16$ & $2$ & $0.125$ \\
       &  & Yes & $15$ & $1$ & $0.067$ & $16$ & $1$ & $0.063$ \\
      \addlinespace
       & Follows SM only & No & $20$ & $2$ & $0.100$ & $28$ & $0$ & $0.000$ \\
       &  & Yes & $20$ & $2$ & $0.100$ & $21$ & $2$ & $0.095$ \\
      \addlinespace
       & Follows both & No & $14$ & $0$ & $0.000$ & $19$ & $0$ & $0.000$ \\
       &  & Yes & $17$ & $0$ & $0.000$ & $21$ & $0$ & $0.000$ \\
      \addlinespace
       & Opposes both & No & $17$ & $4$ & $0.235$ & $22$ & $5$ & $0.227$ \\
       &  & Yes & $15$ & $9$ & $0.600$ & $19$ & $10$ & $0.526$ \\
      \addlinespace
       & Total &  & $126$ & $19$ & $0.151$ & $162$ & $20$ & $0.123$ \\
      \midrule
      DPS & Follows RS only & No & $14$ & $4$ & $0.286$ & $19$ & $1$ & $0.053$ \\
       &  & Yes & $20$ & $0$ & $0.000$ & $15$ & $1$ & $0.067$ \\
      \addlinespace
       & Follows SM only & No & $17$ & $2$ & $0.118$ & $22$ & $2$ & $0.091$ \\
       &  & Yes & $21$ & $3$ & $0.143$ & $16$ & $5$ & $0.313$ \\
      \addlinespace
       & Follows both & No & $13$ & $1$ & $0.077$ & $17$ & $1$ & $0.059$ \\
       &  & Yes & $22$ & $0$ & $0.000$ & $28$ & $0$ & $0.000$ \\
      \addlinespace
       & Opposes both & No & $19$ & $5$ & $0.263$ & $23$ & $6$ & $0.261$ \\
       &  & Yes & $8$ & $4$ & $0.500$ & $14$ & $4$ & $0.286$ \\
      \addlinespace
       & Total &  & $134$ & $19$ & $0.142$ & $154$ & $20$ & $0.130$ \\
      \bottomrule
    \end{tabular}

  \end{minipage}
\end{table}

\subsubsection{Posterior Summary and Convergence}

\Cref{tab:h32-model} reports the posterior summary. There were no divergent transitions. For the population-level effects, the largest $\hat{R}$ was $1.001$, and the smallest bulk and tail ESS were $9{,}139$ and $8{,}780$. The varying-intercept standard deviations were $1.40$ ($0.30$) for participants and $0.27$ ($0.20$) for cases: whether participants switched depended much more on the participant than on the case.

\begin{table}[H]
  \caption{Bambi posterior summary for the \cref{subhyp:switch} decision-switching model (chosen priors; DS is the reference condition).}
  
\Description{Table presenting the Bayesian posterior summary for the decision-switching model under the chosen priors, with DS as the reference condition. Nine parameters are reported, including the intercept, initial correctness, initial confidence, disagreement with the deployed model and Rashomon-set majority, supermajority status, DPS condition effect, and relevant interactions. For each parameter, the table provides the posterior mean, standard deviation, 95\% highest-density interval, Monte Carlo standard errors, effective sample sizes, and R-hat convergence statistic. Initial disagreement with the deployed model (mean 1.172) and the Rashomon-set majority (mean 1.538) are both positively associated with switching. Higher initial confidence reduces switching, particularly for initially correct decisions. The effects of supermajority status and DPS relative to DS are uncertain, with both intervals including zero. All R-hat values range from 1.000 to 1.001, indicating good convergence.}

  \label{tab:h32-model}

  \begin{minipage}{\textwidth}
    \centering

    \begin{tabular}{lrrrrrrrrr}
      \toprule
      Parameter &
      Mean &
      SD &
      HDI $2.5$\% &
      HDI $97.5$\% &
      MCSE M &
      MCSE SD &
      ESS bulk &
      ESS tail &
      $\hat{R}$ \\
      \midrule

      Intercept
        & -$4.183$ & $0.628$ & -$5.360$ & -$2.949$ & $0.006$ & $0.005$ & $11448$ & $9527$ & $1.000$ \\

      \texttt{correct0}
        & -$0.013$ & $0.322$ & -$0.670$ & $0.593$ & $0.002$ & $0.003$ & $16969$ & $9805$ & $1.000$ \\

      \texttt{conf0}
        & -$0.530$ & $0.263$ & -$1.041$ & -$0.018$ & $0.002$ & $0.002$ & $13282$ & $8839$ & $1.000$ \\

      \texttt{correct0:conf0}
        & -$0.712$ & $0.332$ & -$1.335$ & -$0.049$ & $0.003$ & $0.003$ & $16964$ & $9516$ & $1.000$ \\

      \texttt{dis0\_SM}\footnote{Initial decision disagreed with SM.}
        & $1.172$ & $0.471$ & $0.251$ & $2.069$ & $0.004$ & $0.004$ & $12127$ & $9944$ & $1.000$ \\

      \texttt{dis0\_RS}\footnote{Initial decision disagreed with RS.}
        & $1.538$ & $0.464$ & $0.630$ & $2.452$ & $0.004$ & $0.004$ & $12779$ & $9112$ & $1.000$ \\

      \texttt{dis0\_SM:dis0\_RS}
        & $0.931$ & $0.549$ & -$0.105$ & $2.042$ & $0.005$ & $0.005$ & $11195$ & $9230$ & $1.001$ \\

      \texttt{supermaj}
        & $0.368$ & $0.335$ & -$0.275$ & $1.035$ & $0.003$ & $0.003$ & $17347$ & $9605$ & $1.000$ \\

      \texttt{DPS}
        & $0.022$ & $0.494$ & -$0.940$ & $1.019$ & $0.005$ & $0.004$ & $9139$ & $8780$ & $1.000$ \\

      \bottomrule
    \end{tabular}

  \end{minipage}
\end{table}

\subsubsection{Prior Sensitivity}

\begin{figure}[H]
  \centering
  \includegraphics[width=0.7\textwidth]{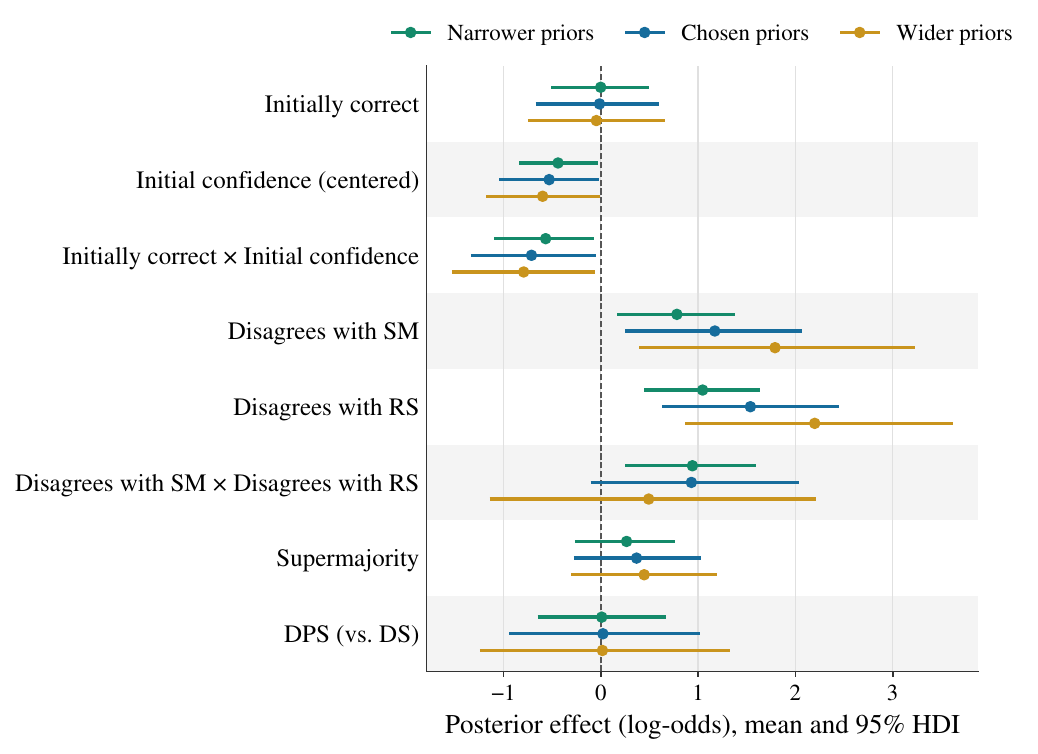}
  \Description{Forest plot comparing posterior means and 95\% highest-density intervals for eight regression effects under narrower (green), chosen (blue), and wider (yellow) priors. Effects are displayed on the log-odds scale, with a vertical dashed line marking zero. Disagreement with the deployed model and disagreement with the Rashomon-set majority consistently have positive effects, with intervals excluding zero across all prior specifications, although their magnitudes increase under wider priors. Initial confidence and its interaction with initial correctness consistently have negative posterior means. The interaction between disagreement with the deployed model and disagreement with the Rashomon-set majority is sensitive to prior choice. The effects of initial correctness, supermajority, and DPS relative to DS have intervals overlapping zero across all prior specifications.}
  \caption{Prior sensitivity for \cref{subhyp:switch}. Layout as in \cref{fig:bw-sens-h1}.}
  \label{fig:bw-sens-h32}
\end{figure}

Disagreeing with the deployed model and disagreeing with the Rashomon-set majority each increased switching, and both effects excluded zero under every set of priors (log-odds $0.78$ to $1.79$ and $1.05$ to $2.20$, see~\cref{fig:bw-sens-h32}). Their interaction was positive under every set of priors ($0.49$ to $0.94$) but excluded zero only under the narrower prior ($0.93$, 95\% HDI $[-0.11, 2.04]$ under the chosen priors), so opposing both models raised switching at least as much as the two single disagreements combined. Under the chosen priors, opposing both increased the log-odds of switching by $3.64$ (95\% HDI $[2.63, 4.69]$) relative to agreeing with both. At an initial confidence of $3$, the predicted switching probability was $0.02$ after agreeing with both models, $0.06$ after following the Rashomon-set majority only (a switch then moves to the deployed model's prediction), $0.09$ after following the deployed model only (a switch then moves to the majority's prediction) and $0.42$ after opposing both, nearly identical for right- and wrong-direction switches.

Higher initial confidence reduced switching in both directions, and more strongly after a correct initial decision: the interaction of initial correctness with initial confidence excluded zero under every set of priors ($-0.57$ to $-0.79$). Under the chosen priors, the confidence effect was $-0.53$ (95\% HDI $[-1.04, -0.02]$) for right-direction and $-1.24$ ($[-1.78, -0.74]$) for wrong-direction switches, so confident correct decisions were the least likely to be abandoned. Initial correctness itself was centered on zero ($-0.05$ to $0.00$): at the scale midpoint of initial confidence, switching was equally likely in both directions. The supermajority effect was positive under every set of priors ($0.27$ to $0.45$, posterior probability of a positive effect $0.85$--$0.89$), but its HDI included zero, and the difference between DPS and DS was centered on zero ($0.01$ to $0.02$; \cref{fig:bw-sens-h32}). None of the three fits had divergent transitions.

\subsubsection{Posterior Predictive Check}

\begin{figure}[H]
  \centering
  \includegraphics[width=0.7\textwidth]{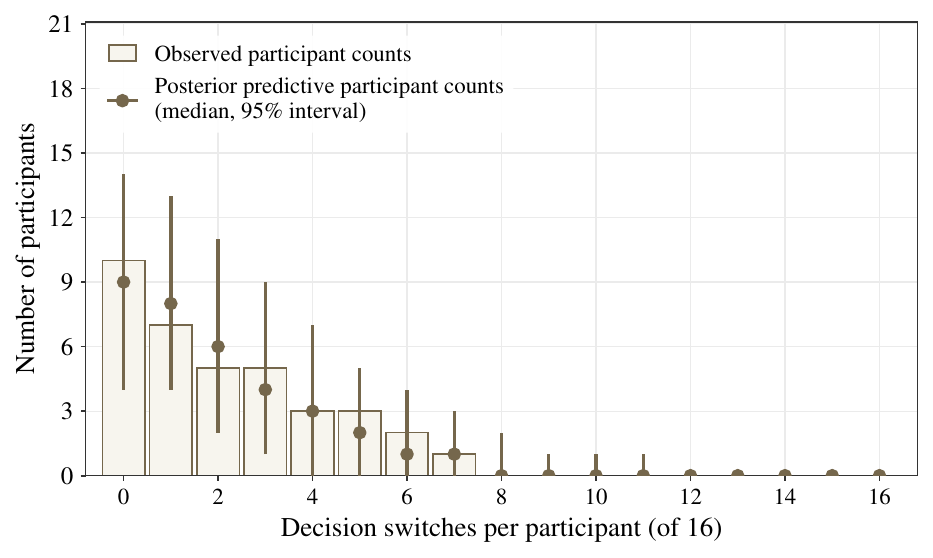}
  \Description{Histogram comparing observed and posterior predictive distributions of decision switches per participant, out of 16 trials. The horizontal axis shows the number of decision switches per participant, and the vertical axis shows the number of participants. Bars represent observed participant counts, while points and vertical intervals indicate posterior predictive medians and 95\% intervals. Both observed and predicted distributions are concentrated at low numbers of decision switches, with the highest frequencies between zero and three switches and a long right tail toward higher counts. All observed frequencies fall within the predictive intervals, indicating that the model reproduces the overall distribution reasonably well.}
  \caption{Posterior predictive check for \cref{subhyp:switch}: observed versus simulated distribution of the number of decision switches per participant.}
  \label{fig:bw-ppc-h32}
\end{figure}

The observed distribution of switches per participant lay within the simulated distribution ($0$ of $17$ count bins outside the central 95\% interval; \cref{fig:bw-ppc-h32}). Both the mean number of switches per participant (observed $2.17$, simulated $2.20$, ppp $= 0.56$) and the spread across participants (observed SD $2.05$, simulated $2.09$, 95\% interval $[1.55, 2.65]$, ppp $= 0.55$) were reproduced.

\end{document}